\documentclass[aps, pra, reprint, tightenlines, amsmath, amssymb, preprintnumbers, floatfix, longbibliography, nofootinbib,superscriptaddress,twocolumn]{revtex4-2}
\usepackage{tabularx}
\usepackage{dsfont}
\usepackage{extarrows}
\usepackage{amsmath}
\usepackage{amsthm}
\usepackage{amssymb}
\usepackage{physics}
\usepackage{tabu}
\usepackage{tabularx}
\usepackage{bm}
\usepackage{graphicx}
\usepackage{placeins}
\usepackage{textgreek}
\usepackage{multirow}
\usepackage{makecell}
\usepackage{soul}
\usepackage{diagbox}
\usepackage{multirow}
\usepackage{listings}
\usepackage{bbm}
\usepackage{bm}

\usepackage[normalem]{ulem}
\newtheorem{theorem}{Theorem}[section]
\newtheorem{lemma}[theorem]{Lemma}

\usepackage[hypertexnames=false]{hyperref}
\hypersetup{
    colorlinks=true,       
    linkcolor=blue,          
    citecolor=blue,        
    filecolor=blue,      
    urlcolor=blue           
}

\renewcommand{\vec}[1]{\bm{#1}}
\newcommand{\1}{\mathbbm{1}}

\newcolumntype{Y}{>{\centering\arraybackslash}X}

\usepackage{orcidlink}

\usepackage{tikz}
\usepackage{minitoc}
\usepackage{tocloft}

\makeatletter
\renewcommand\onecolumngrid{
  \do@columngrid{one}{\@ne}
  \def\set@footnotewidth{\onecolumngrid}
  \def\footnoterule{\kern-6pt\hrule width 1.5in\kern6pt}
}
\renewcommand\twocolumngrid{
  \def\footnoterule{
    \dimen@\skip\footins\divide\dimen@\thr@@
    \kern-\dimen@\hrule width.5in\kern\dimen@}
  \do@columngrid{mlt}{\tw@}
}
\makeatother

\begin{document}

\title{Classically trained IQP ensembles for Gibbs state preparation on a quantum computer}

\author{Marlene Funck\,\orcidlink{0009-0001-2694-7783}}
\thanks{The first two authors contributed equally to this work.}
\affiliation{Institut f\"{u}r Theoretische Physik, Leibniz Universit\"{a}t Hannover, Germany}

\author{Carla Sophie Rieger\,\orcidlink{0000-0002-9263-8604}}
\thanks{The first two authors contributed equally to this work.}
\affiliation{Peter Grünberg Institut — Quantum Computing Analytics (PGI 12), Forschungszentrum Jülich, 52425 Jülich, Germany}
\affiliation{Department of Engineering and Design, Technical University of Munich, Munich, Germany}

\author{Ricard Puig}
\affiliation{Institute of Physics, \'Ecole Polytechnique F\'ed\'erale de Lausanne (EPFL), CH-1015 Lausanne, Switzerland}
\affiliation{Centre for Quantum Science and Engineering, \'Ecole Polytechnique F\'ed\'erale de Lausanne (EPFL), CH-1015 Lausanne, Switzerland}

\author{Rebecca Chang}
\affiliation{Department of Computer Science, University of Warwick}

\author{Quoc Chuong Nguyen\,\orcidlink{0000-0002-3260-9967}}
\affiliation{Institute of Fundamental and Applied Sciences, Duy Tan University, Ho Chi Minh City, 700000, Vietnam}
\affiliation{Faculty of Natural Sciences, Duy Tan University, Da Nang 550000, Vietnam}

\author{Sergi Ramos-Calderer}
\affiliation{Centre for Quantum Technologies, National University of Singapore, Singapore}

\author{Supanut Thanasilp}
\affiliation{Chula Intelligent and Complex Systems Center of Excellence, Department of Physics, Faculty of Science, Chulalongkorn University, Bangkok, Thailand, 10330}
\affiliation{Siam Quantum Square, Faculty of Science, Chulalongkorn University, Bangkok, Thailand}

\author{Roland C. Farrell\,\orcidlink{0000-0001-7189-0424}}
\email{rolandf@caltech.edu}
\affiliation{Institute for Quantum Information and Matter, California Institute of Technology}

\date{\today}

\begin{abstract}
\noindent
Preparing Gibbs states on quantum computers offers a route to exploring equilibrium phases and finite-temperature dynamics. 
Here, we introduce a classically trainable variational ansatz for preparing approximate Gibbs states and use it to study a quantum spin glass on Quantinuum’s trapped-ion quantum computer. 
The ansatz requires no ancillas and consists of an ensemble of generalized IQP circuits controlled by an autoregressive belief network. 
Its structure permits efficient classical evaluation of the free energy, enabling training via free-energy minimization. 
Despite this, we present arguments that sampling measurement outcomes from subfamilies of the ansatz can be classically hard. 
We apply our ansatz to the transverse-field Ising model with random couplings and deploy the trained circuit ensembles on up to 96 qubits of the quantum processor. 
As the target temperature is lowered, we observe a transition from a paramagnet to a quantum spin glass that is consistent with quantum Monte Carlo calculations. 
The onset of glassy order is detected through both long-range spin-spin correlations and statistics of the measured bitstrings. 
Our ansatz can be applied to a broad range of systems and provides a NISQ-friendly starting point for quantum simulations at finite temperature.
\end{abstract}

\maketitle

\section{Introduction}
\noindent
Thermal fluctuations can qualitatively alter the equilibrium phases and real-time dynamics of quantum many-body systems. 
Accurate classical calculations at thermal equilibrium remain challenging in many physical systems, including dense fermionic matter~\cite{Nagata:2021ugx,PhysRevB.41.9301} and quantum magnets on geometrically frustrated lattices~\cite{frustrated_boook}.
Simulating finite-temperature dynamics, including heat and charge transport~\cite{Bertini:2020orw}, is challenging for an even broader class of systems~\cite{Calabrese:2005in,PhysRevLett.100.176403}.
Digital quantum computers offer an alternative route to exploring such systems, but require practical methods for preparing thermal (Gibbs) states. 
Existing strategies with performance guarantees~\cite{Ding:2025ulc, Hahn:2025via,chen2025efficient, Chen:2023cuc,Lloyd:2025cvp,Sun:2020dzq,Chen:2023zpu,wright2026double} require deep circuits and/or additional ancillas, limiting near-term applications to small system sizes or high temperatures.

In general, the complexity of state preparation grows with inverse-temperature.
Despite this, many works use heuristic methods to prepare approximate (zero-temperature) ground states on current quantum computers.
These works deploy parameterized quantum circuits that have been optimized to minimize the energy using classical state-vector~\cite{Zemlevskiy:2024vxt,Farrell:2023fgd,Farrell:2024fit}, tensor network~\cite{Lee:2026wes,Yu:2022ivm,Jaderberg:2025iei,Farrell:2025nkx} or Pauli-path~\cite{Lin:2026hnz,Lin:2025sjp} methods.
The power of this classical-quantum approach comes from its flexibility: the ansatz can be tailored to the device connectivity, and the circuit depth can be tuned to balance noise accumulation against the quality of the prepared state.
At the same time, it avoids the pitfalls that come with parameter optimization on a noisy quantum device~\cite{Larocca:2024plh,Wang:2020yjh,Scriva:2023sgz}.
These ground state preparation circuits can then be used in a larger quantum simulation of dynamics~\cite{Farrell:2024fit,Lee:2026wes,Cochran:2024rwe,Chernyshev:2025lil,Zemlevskiy:2024vxt}.

A parallel line of work in quantum generative modeling aims to prepare a quantum state whose measurement outcomes follow a target classical distribution. 
This task shares similarities with thermal state preparation, particularly when the target is the Boltzmann distribution of a classical Hamiltonian. 
Recent work in this area also follows the paradigm of classical training and quantum deployment~\cite{kasture_2023_classicallytrain, Recio-Armengol:2025dpz}.
The underlying observation is that certain classes of circuits, including the Instantaneous Quantum Polynomial-time (IQP) circuits~\cite{Shepherd:2009vwb,bremner2011classical} discussed below, admit efficient estimation of local observables using a classical computer and can be trained entirely classically~\cite{VandenNest:2010oxj,Recio-Armengol:2025dpz, kasture_2023_classicallytrain,armengol2025iqpopt}.
At the same time, sampling from the output distributions of the trained circuit can be classically hard~\cite{Shepherd:2009vwb,bremner2011classical,coyle2020born}, motivating the need for a quantum computer.
Several aspects of this paradigm and IQP circuits have been explored, ranging from universality~\cite{kurkin2025universality} and scalability~\cite{lerch2026iqp, shen2026characterizing, rudolph2024trainability}, to classical simulability and spoofing~\cite{crognaletti2026train, kurkin2026towards,ponce2026raising,xu2026trained}.
Additional work has explored variants of IQP circuits~\cite{bako2026power,huang2026spectral}, including with bosons and fermions~\cite{kolarovszki2026generative, kurkin2026universality_boson, bako2025fermionic}, as well as applications to thermometry~\cite{kyriienko2026trained} and ground states~\cite{herrero2026classically}.

A central goal of the present work is to extend the \emph{train classical, deploy quantum} workflow to the Gibbs state of a quantum Hamiltonian.
A variational principle follows from the fact that the Gibbs state at inverse-temperature $\beta=1/T$ minimizes the free energy $F=E-S/\beta$
where $E$ is the energy and $S$ is the von Neumann entropy.
Unlike for ground states, a variational ansatz for thermal states must represent mixed states.
One way to achieve this is with ancillas, used either to embed the mixed state in a larger pure state~\cite{Li:2025rik,Consiglio:2023mev,Tuysuz:2026ojt,Sun:2020dzq} or to implement non-unitary operations using mid-circuit measurements~\cite{Farrell:2026uac,Song:2025pwd,Mi:2023evq}.
Another way is to sample from a pure-state decomposition of the density matrix~\cite{Liu:2019nxg,Verdon:2019hpy,Martyn:2018wli,cervera2018exact} 
\begin{align}
    \rho  \ = \  \sum_i p_i\,|\psi_i\rangle\langle\psi_i|\ ,
    \label{eq:rho_decomp}
\end{align}
where $p_i$ are positive probabilities.
The mixed state is prepared by initializing $|\psi_i\rangle$ with probability $p_i$ for each shot.
We adopt this strategy, which requires no ancillas. 
Independently sampling the pure states reproduces all measurement statistics of $\rho$ and therefore incurs no shot overhead relative to direct preparation.

Another challenge when minimizing the free energy is that the entropy $S=-\text{Tr}(\rho\log{\rho})$ is a nonlinear function of the density matrix that in general cannot be estimated efficiently, even with a quantum computer~\cite{9163139,Wang:2026xff}.
As noted in Refs.~\cite{Liu:2019nxg,Verdon:2019hpy,Martyn:2018wli}, this can be overcome by restricting the ansatz to orthogonal ensembles with $\langle \psi_i|\psi_j\rangle=\delta_{ij}$ in Eq.~\eqref{eq:rho_decomp}, which are obtained by applying a fixed unitary to an ensemble of orthogonal input states.
Under this restriction, the von Neumann entropy reduces to the Shannon entropy~\cite{6773024} of the classical distribution, which can be efficient to compute classically.

\begin{figure*}
    \centering
    \includegraphics[width=\linewidth]{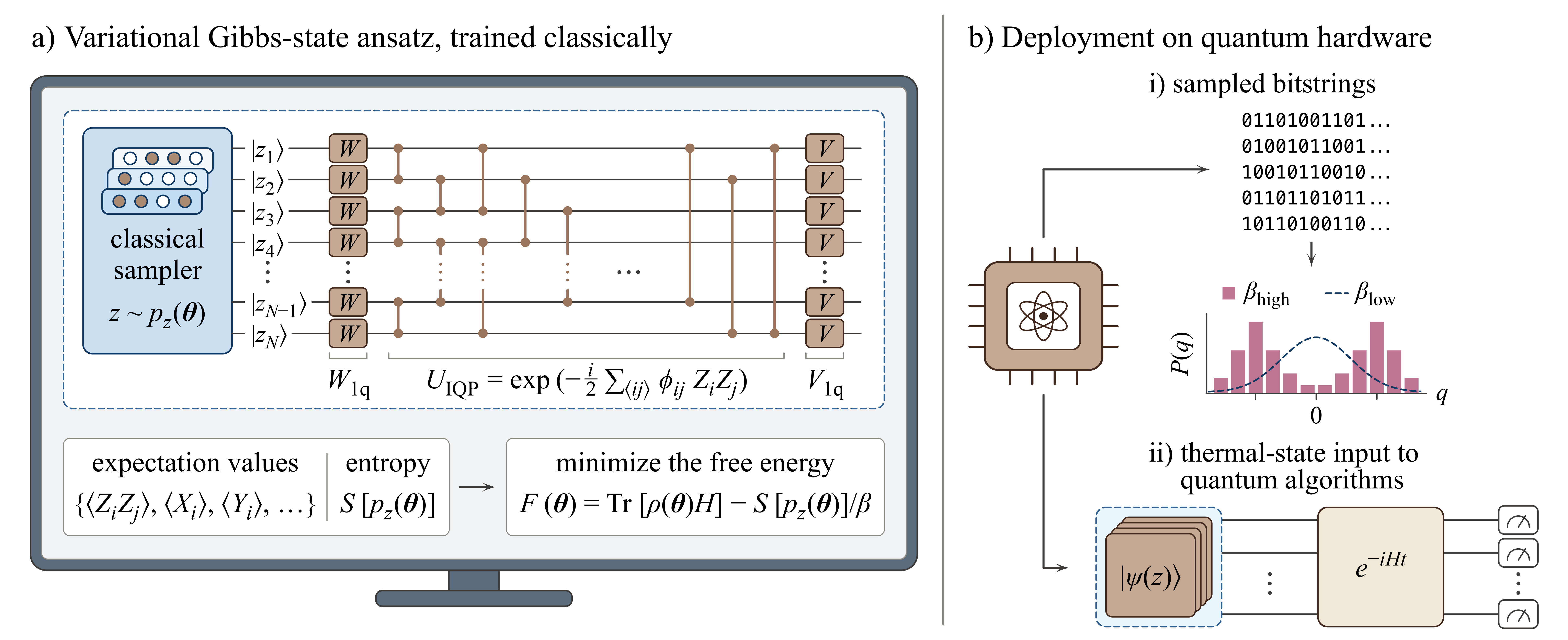}
    \caption{\textbf{Classical training and quantum deployment of the IQP+1q ansatz for Gibbs states.} a) A classical sampler draws bitstrings $z\sim p_z(\vec{\theta})$ that are input to a parameterized IQP circuit dressed by single-qubit rotations. 
    Both the energy and the entropy of the mixed state can be estimated efficiently on a classical computer.
    Thus, the parameters ${\bm \theta}$ can be optimized to minimize the free energy $F(\vec{\theta})$ without using a quantum device. b) The trained ansatz is executed on quantum hardware, with a fresh bitstring $z$ initialized for each shot. 
    The output can be used (i) to study the statistics of measured bitstrings, such as the overlap distribution $P(q)$ across the glass transition, or (ii) as a thermal-state input to a larger quantum computation such as a simulation of real-time dynamics.}
    \label{fig:overview_fig}
\end{figure*}

In this work, we introduce an ansatz of this type whose structure and workflow is depicted in Fig.~\ref{fig:overview_fig}.
It is an ensemble of orthogonal pure states whose free energy can be evaluated efficiently at scale using a classical computer.
It consists of a parameterized circuit acting on computational basis states that are sampled from a classical probability distribution.
The classical distribution is an autoregressive belief network whose Shannon entropy is estimated by Monte Carlo sampling.
The unitary is an IQP circuit dressed on both sides by arbitrary single-qubit rotations. 
We refer to this combination as the IQP+1q ansatz.
The IQP structure allows Pauli operators to be evaluated in closed form making the energy and its gradients easy to compute classically~\cite{schindler2022variational,Recio-Armengol:2025dpz}. 
In principle, another circuit family that admits an efficient classical evaluation of the energy could also be used.
Compared to Ref.~\cite{Liu:2019nxg}, which combines an autoregressive distribution for $p_i$ with a general circuit, our primary innovation is the restriction to IQP+1q circuits, enabling the ansatz to be trained classically at scale.

We use this ansatz to study the finite-temperature spin-glass transition of the transverse-field Ising spin glass on random $k$-regular graphs~\cite{Laumann_2008,Mossi:2016gim}, which in the all-to-all limit is the quantum Sherrington Kirkpatrick model~\cite{PhysRevLett.35.1792,PhysRevB.39.11828,H_Ishii_1985}.
This system becomes a strongly-correlated quantum spin glass (QSG) at low temperatures and small transverse fields, and similar models have been studied with a quantum annealer~\cite{doi:10.1126/science.aat2025,King:2022okf}.
We assess the quality of our ansatz by comparing the optimized free energy to the free energy obtained from quantum Monte Carlo with parallel tempering (PT-QMC)~\cite{Hukushima_1996}.
The structure of the IQP+1q ansatz allows us to study aspects of mixed state entanglement in the approximate Gibbs states.
In particular, we investigate the regimes where the negativity~\cite{Vidal:2002zz} is nonzero, which implies mixed state entanglement. 
Our ansatz gives access to this quantity in the random Ising model throughout the paramagnet-QSG phase diagram even for large system sizes. Additionally, we compare these findings to a conservative perturbative threshold for detecting non-zero negativity in a restricted class of exact thermal states.

The classical training of the IQP+1q ansatz uses a warm-start initialization strategy~\cite{lerch2026iqp,mhiri2025unifying,puig2025variational,puig2026warmstartscoldstates,vzunkovivc2026trainable}.
The parameters are first optimized at high temperature, 
which is then lowered in steps, with the optimized parameters at each temperature used to initialize the next.
This strategy is designed to avoid the exponentially flat loss landscape~\cite{Larocca:2024plh,mcclean2018barren,arrasmith2022equivalence,aghaei2026pitfalls} that IQP circuits exhibit on average under random initialization~\cite{lerch2026iqp,shen2026characterizing}.  We prove that the landscape has inverse-polynomial local variance, provided that the previous optimization at higher temperature has reached a sufficient accuracy and the temperature step is sufficiently small.

To demonstrate near-term utility, we deploy the trained ansatz on Quantinuum's Helios-1 trapped-ion quantum computer~\cite{ransford2026helios} to prepare thermal states in the random transverse-field Ising model with up to $N=96$ spins.
Measurements of low-weight observables agree with the noiseless ansatz within statistical errors at every system size and temperature, 
and the finite-size scaling of the spin-glass susceptibility locates the quantum spin-glass transition at $\beta_c=1.35^{+0.22}_{-0.11}$, compared with $\beta_c=1.48^{+0.26}_{-0.17}$ from PT-QMC.
The onset of glassiness is also directly visible in the statistics of the measured bitstrings.
A projection of the shots onto the principal components of the spin-spin correlation matrix shows them splitting into $1\to2\to4$ clusters as the temperature is lowered across $\beta_c$.
This clustering reflects the splitting of the Gibbs ensemble into groups of configurations that are far apart in Hamming distance.

We show that sampling from output distributions of the IQP+1q ansatz inherits the worst-case classical hardness attached to standard IQP circuits~\cite{fujii2016computational}.
That is, there exist subfamilies of the ansatz from which exact sampling is classically intractable 
under standard complexity-theoretic assumptions.
Additionally, for certain spin-glass models, it has been shown that sampling from a Gibbs state in a glassy phase is generally computationally hard for any stable algorithm, classical or quantum~\cite{alaoui2022sampling, alaoui_2025_sampling, huang2024hardness,naghdi2026almost}.
These asymptotic results suggest that maintaining accurate Gibbs-state preparation with the IQP+1q ansatz may become more challenging at larger system sizes.
We emphasize that we do not claim
classical sampling hardness or a quantum advantage 
for the circuits trained here.
The primary utility of our trained ansatz will likely come as a subroutine in a larger quantum simulation, like in finite-temperature dynamics.
This is illustrated in Fig.~\ref{fig:overview_fig}b).

This paper is organized as follows.
The structure of the ansatz and the trainability under warm-start initialization is presented in Sec.~\ref{sec:ansatz}.
The performance of the ansatz in the random Ising model is benchmarked in Sec.~\ref{sec:csim}, and its mixed state negativity is quantified.
Results from preparing thermal states on a trapped-ion processor are presented in Sec.~\ref{sec:qsim} and an outlook is provided in Sec.~\ref{sec:outlook}.

\section{Ansatz design}
\label{sec:ansatz}
\noindent
To approximately prepare a Gibbs state, we optimize the parameters ${\bm \theta}$ in a variational ansatz $\rho({\bm \theta})$ to minimize the free energy 
\begin{align}
    F(\rho(\vec{\theta})) \ = \  \text{Tr}\left ( \rho(\vec{\theta}) H \right ) \ + \ \frac{1}{\beta}\text{Tr}\left (\rho(\vec{\theta}) \log{ \rho(\vec{\theta})} \right ) \ ,
    \label{eq:free_energy}
\end{align}
where $H$ is the Hamiltonian.
For a fixed temperature, the exact Gibbs state $\rho_\beta=e^{-\beta H}/Z_{\beta}$ is the minimum of the free energy where $Z_{\beta} = \text{Tr}(e^{-\beta H})$.

Our IQP+1q ansatz parameterizes an orthogonal ensemble and takes the form~\cite{Verdon:2019hpy,Liu:2019nxg},
\begin{align}
    \rho(\vec{\theta})
 \ = \ \sum_{z=0}^{2^N-1} p_z(\vec{\theta})  \left [ U(\vec{\theta})|z\rangle\langle z|U^{\dagger}(\vec{\theta}) \right ]
 \label{eq:ansatz}
\end{align}
where the $|z\rangle$ are computational basis states over $N$ qubits.
All variational parameters, those of the classical distribution $p_z$ and those of the circuit $U$, are collected in a single vector $\vec{\theta}$. Every component of $\vec{\theta}$ is an independent parameter and we write $p_z(\vec{\theta})$ and $U(\vec{\theta})$ with the understanding that each depends only on its own subset of the components.
Under orthogonality, the von Neumann entropy reduces to the Shannon entropy,
\begin{align}
    \text{Tr}\left (\rho(\vec{\theta})\log{\rho(\vec{\theta})} \right ) \ = \  \sum_{z=0}^{2^N-1} p_z(\vec{\theta})\log{(p_z(\vec{\theta}))}
\end{align}
which, for certain classes of probability distribution, can be efficiently estimated with Monte Carlo sampling.
Measurement statistics of the density matrix, e.g. observables, are obtained by preparing the pure state $U(\vec{\theta})|z\rangle$ with probability $p_z(\vec{\theta})$.
In the ideal case, this ensemble would match a pure state decomposition of the Gibbs state as in Eq.~\eqref{eq:rho_decomp}.
This decomposition is not unique; a familiar one is the spectral ensemble of energy eigenstates, $|\psi_i\rangle=|E_i\rangle$, with Boltzmann weights $p_i=e^{-\beta E_i}/Z_{\beta}$ where the $E_i$ are energies.
By optimizing the variational parameters, the distribution of pure states is steered to minimize the free energy and produce a mixed state that approximates $\rho_{\beta}$.\footnote{The ansatz is restricted to orthogonal ensembles and therefore, for finite $\beta$, can only exactly reproduce the Gibbs state if the $U|z\rangle$ in Eq.~\eqref{eq:ansatz} are energy eigenstates with $p_z$ the corresponding Boltzmann weight.
This is because the spectral ensemble is the unique orthogonal ensemble~\cite{Hughston:1993wha}.
}

The ansatz in Eq.~\eqref{eq:ansatz} has two parameterized components.
We use a Fully Visible Sigmoid Belief Network (FVSBN) for the classical probability distribution,
\begin{align}
p(z) \ = \ \prod_{i=1}^{N}p(z_i|z_1,\ldots z_{i-1})
\label{eq: FVSBN}
\end{align}
where,
\begin{align}
p(z_i=1|z_1,\ldots z_{i-1}) \ = \ \sigma(b_i \ + \ \sum_{j<i} W_{ij} z_j)
\label{eq: FVSBN paramteres}
\end{align}
with $\sigma(x) = 1/(1+e^{-x})$ the sigmoid function. 
Here, $p(z)\equiv p_z(\vec{\theta})$ with the parameter dependence suppressed, $\vec{b}$ is a bias vector and $W_{i j}$ is a lower triangular matrix that encodes correlations between bit $z_i$ and the earlier bits $z_{j<i}$.
The biases $b_i$ and the weights $W_{ij}$ are independent components of $\vec{\theta}$.
The FVSBN builds the single-qubit conditional distributions in a chain from left to right, and sampling a bitstring has a computational cost that scales as $\mathcal{O}(N^2)$.
The Shannon entropy is therefore efficient to estimate with Monte Carlo sampling.

The unitary quantum circuit in the ansatz is
\begin{align}
U(\vec{\theta}) \ = \ V_{1q}(\vec{\theta}_V)U_{\text{IQP}}(\vec{\phi})W_{1q}(\vec{\theta}_W) \label{eq:unitary}
\end{align}
where $V_{1q}$ and $W_{1q}$ are arbitrary single qubit rotations on each qubit. Here $\vec{\theta}_V$, $\vec{\phi}$ and $\vec{\theta}_W$ label the components of $\vec{\theta}$ that enter the output rotation layer, the IQP circuit and the input rotation layer, respectively. 
The family of IQP unitaries are generated by a commuting Hamiltonian of the form,
\begin{align}
    H_{\text{IQP}}  =  \sum_i \frac{\phi_i}{2} X_i  +  \sum_{ij}\frac{\phi_{ij}}{4} X_i X_j  +  \sum_{ijk}\frac{\phi_{ijk}}{12}X_iX_jX_k  +  \ldots
\end{align}
We constrain the IQP unitary to only act on nearest neighbors, $\langle ij\rangle$, defined by connectivity of the Hamiltonian that defines the Gibbs state, and absorb the single-qubit terms and a Hadamard into the surrounding single-qubit rotation layers giving
\begin{align}
    U_{\text{IQP}} \ = \ \exp{-\frac{i}{2}\sum_{\langle i j\rangle }\phi_{ij}Z_iZ_j} \, . \label{eqn:u_iqp}
\end{align}
The restriction to two-body terms supported on nearest neighbor edges only slightly degrades performance and the ansatz has a total of $kN/2$ two-qubit gates.
The structure of the IQP+1q ansatz is shown in Fig.~\ref{fig:overview_fig}a).

In this work, we study the random Ising model whose Hamiltonian is,
\begin{align}
    H \ = \ \sum_{\langle ij\rangle } J_{ij}Z_i Z_j \ - \ h \sum_i X_i
    \label{eq:Hamiltonian}
\end{align}
where $\langle ij\rangle$ represents nearest neighbor on a random $k$-regular graph (each site has $k$ nearest-neighbors).
The couplings are drawn from a normal distribution $J_{ij}\sim \text{Norm}(0,1)/\sqrt{k}$.
This is a paradigmatic model of a QSG where spins are strongly correlated but point in random directions.
The expectation value of the Hamiltonian can be efficiently computed in the IQP+1q circuit defined by Eq.~\eqref{eq:unitary}, see Appendix~\ref{app:IQP_V_formula}. 
Combined with the Shannon entropy, this makes the free energy efficient to calculate classically at scale.
A similar IQP+1q ansatz, without the classical probability distribution, was used in Ref.~\cite{schindler2022variational} to study the ground state of this Hamiltonian with $k=N-1$.
 
\subsection{Classical training procedure}
\noindent
Training the ansatz is nontrivial because the loss landscape of IQP circuits is exponentially flat on average under random initialization~\cite{lerch2026iqp,shen2026characterizing,Larocca:2024plh}.
To avoid this problem, we use a warm-start initialization strategy that has been shown to be effective in other settings~\cite{mhiri2025unifying,puig2025variational,puig2026warmstartscoldstates,vzunkovivc2026trainable,lerch2026iqp,park2024hamiltonian,wang2024trainability}. 
Training starts at high temperature, where the maximally mixed state is a good approximation to the Gibbs state and can serve as a starting point. 
The temperature is then lowered in small steps, and the parameters optimized at each temperature are used to initialize the training at the next.
More precisely, the protocol is as follows:
\begin{enumerate}
    \item Specify a range of temperatures from high to low with small spacing, $\{\beta_1, \beta_2, \dots , \beta_{N_\beta} \}$ such that $\beta_1 < \beta_2 <\dots<\beta_{N_\beta}$ and $\beta_{\ell+1} - \beta_\ell < \delta\beta$.   
    \item Start training the ansatz at the highest temperature $\beta_1$ with parameters initialized so that $\rho(\vec{\theta})\propto \1$ starts at infinite temperature.
    Minimizing the free energy in Eq.~\eqref{eq:free_energy} until convergence gives the parameters $\vec{\theta}_1^{\star}$.
    \item Use the optimized parameters obtained at $\beta_\ell$ as the starting point for training at $\beta_{\ell+1}$.
    This procedure is repeated. That is, in general $\vec{\theta}_\ell^{\star}$ (obtained at $\beta_\ell$) is used as the initial parameters for training at $\beta_{\ell+1}$. 
\end{enumerate}
This warm-start strategy is similar in spirit to iterative and adiabatic approaches~\cite{puig2025variational,puig2026warmstartscoldstates,vzunkovivc2026trainable}, but with a more complicated loss. 
For sufficiently small steps in $\beta$, the previous solution is expected to remain close to the new Gibbs state and is a good starting point for the next step, at least away from phase transitions.
This is formalized in the following theorem:
\begin{theorem}[Warm-start guarantee (informal)]
\label{th:thermal-warm-start-informal}
Consider the step from $\beta_\ell$ to $\beta_{\ell+1}=\beta_\ell+\delta\beta$.
Suppose that the state $\sigma_\ell=\rho(\vec{\theta}_\ell^{\star})$ trained at $\beta_\ell$ satisfies $\|\sigma_\ell-\rho_{\beta_\ell}\|_1\le\epsilon_\ell$ for a sufficiently small $\epsilon_\ell$, where $\|\cdot\|_1$ is the trace norm.
Sample each component $\theta_m$ of $\vec{\theta}$ independently and uniformly within a half-width $r$ of its trained value, i.e., $\theta_m \sim {\rm Unif}[\theta_{\ell,m}^{\star} -r, \theta_{\ell,m}^{\star}+r]$.
If the step satisfies, 
\begin{align}
    \delta\beta \in \mathcal{O}\left(\frac{1}{\|H\|_\infty^3}\right) \ ,
\end{align}
with $\|\cdot\|_\infty$ the operator norm,
then there exists a half-width $r\in\Theta\left(1/{\rm poly}(N)\right)$ such that the variance of the free energy over the sampled region satisfies
\begin{align}
    {\rm Var}_{\vec{\theta}}\left[F_{\beta_{\ell+1}}\right] \in \Omega\left(\frac{1}{{\rm poly}(N)}\right) \ .
\end{align}
Moreover, the inherited state remains close to the new Gibbs state,
\begin{align}
    \|\sigma_\ell-\rho_{\beta_{\ell+1}}\|_1 \le \epsilon_\ell+\delta\beta\,\|H\|_\infty \ .
\end{align}
\end{theorem}
\noindent The formal statement and its proof are given in Appendix~\ref{app:warmstart}.

Theorem~\ref{th:thermal-warm-start-informal} shows that the loss landscape around the warm start is not exponentially flat, so the training at each new temperature starts in a region with at worst polynomially small loss variations. The small change in $\beta$ justifies that the previous and new minima are close.
However, the guarantee is conditional.
It assumes that the previous optimization reached a state close to the Gibbs state, which the theorem does not itself guarantee.

\section{Ansatz fidelity and mixed state entanglement}
\label{sec:csim}
\noindent
In this section, the optimized ansatz is benchmarked against the exact Gibbs state for small $N\leq 20$ and against PT-QMC for $N\leq96$.
The trained ansatz is used to explore the mixed-state entanglement present in thermal states throughout the $(h,1/\beta)$ plane.
In Appendix~\ref{app:clean_ising}, the ansatz is extended to encode lattice and $Z_2$ symmetries and is benchmarked in the 1D and 2D Ising models.

\subsection{Ansatz fidelity}
\begin{figure*}
    \centering
    \includegraphics[width=\linewidth]{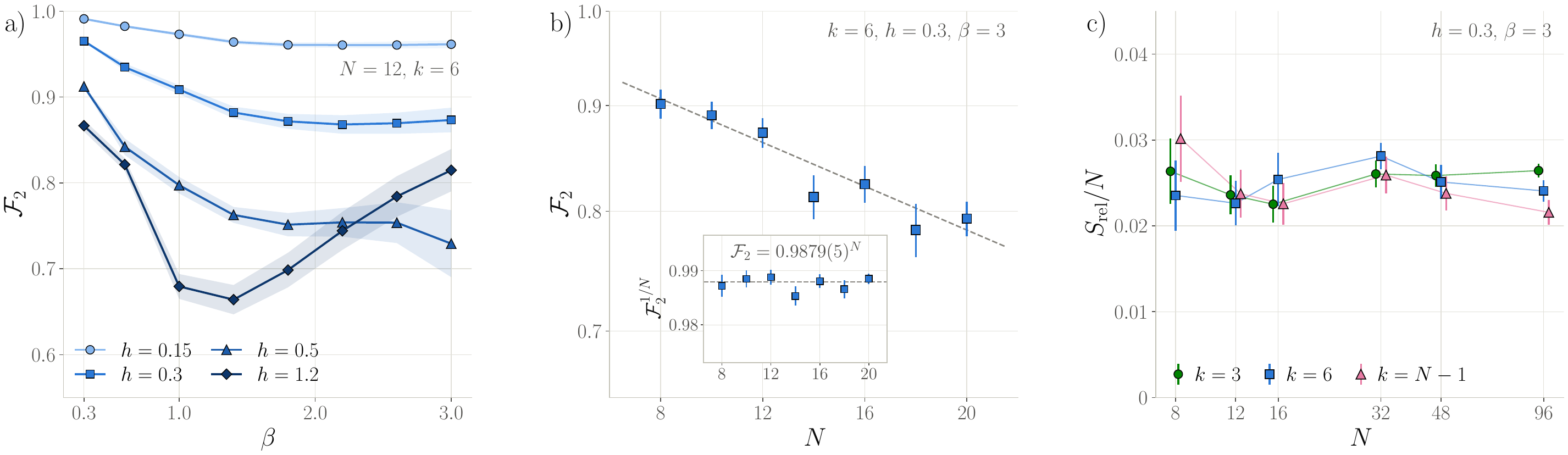}
    \caption{{\bf Benchmarking the IQP+1q ansatz for Gibbs states of the random transverse field Ising model}.
    a) The fidelity ${\cal F}_2$ between the ansatz and the exact Gibbs state versus $\beta$ for $N=12$, $k=6$ and a variety of $h$.
    b) ${\cal F}_2$ versus $N$ for $k=6$, $h=0.3$ and $\beta=3$, with the inset showing the fidelity density, ${\cal F}_2^{1/N}$.
    c) The relative entropy per spin $S_{\text{rel}}/N$ between the ansatz and the Gibbs state for $h=0.3$, $\beta=3$ and a variety of $k$.
    The error bars are standard errors over 24 disorder instances.}
    \label{fig:benchmark}
\end{figure*}

\noindent
We first consider $N=12$, where the ansatz can be compared to the exact Gibbs state.
Figure~\ref{fig:benchmark}a) shows the fidelity~\cite{Liang:2018yey} of the optimized ansatz state $\rho(\vec{\theta}^{\star})$,
\begin{align}
    {\cal F}_2 \ = \ \frac{\text{Tr}\left[\rho_{\beta}\,\rho(\vec{\theta}^{\star})\right]}{\max\left[\text{Tr}\,\rho_{\beta}^2,\,\text{Tr}\,\rho(\vec{\theta}^{\star})^2\right]}\ .
\end{align}
The fidelity approaches $1$ as $\beta\to0$ and $h\to0$.
This is expected, as the Gibbs states at infinite temperature and at $h=0$ are ensembles of computational basis states which can be well described by the FVSBN alone.
For $h\le0.5$, the fidelity saturates for $\beta\gtrsim2$.
In this regime the spins are frozen into a few low-energy configurations, and further cooling only changes their relative weights, which the ansatz can achieve by adjusting $p_z$.
The remaining error comes from quantum fluctuations around these configurations, whose importance grows with $h$, and which a single shallow circuit struggles to capture.
This changes for $h=1.2$, which is paramagnetic at all temperatures, and the fidelity has a minimum at $\beta\approx1.4$.
High temperatures are captured well without the entangling gates, while the ground state has short-range paramagnetic correlations that can also be reproduced well by the ansatz.
The fidelity minimum occurs at a crossover, where both the ground state and many excited states are thermally occupied and cannot all be produced by a single shallow unitary acting on computational basis states.

Figure~\ref{fig:benchmark}b) gives the scaling of ${\cal F}_2$ with $N$ at $k=6$, $h=0.3$ and $\beta=3$.
These are the parameters used in the experiments of Sec.~\ref{sec:qsim} and $\beta=3$ is in the QSG phase.
The low-temperature Gibbs state is well approximated by an ensemble formed from energy eigenstates below an energy cutoff $E_\text{cut}$, as high-energy states are suppressed by the Boltzmann factor $\exp (-\beta (E-E_0))$, where $E_0$ is the ground state energy~\cite{Farrell:2026uac}.
We therefore use a low-rank approximation of the Gibbs state with $\beta(E_{\text{cut}}-E_0)\geq11$ to compute fidelities for $14\leq N\leq20$.
Over this range the fidelity is well described by ${\cal F}_2 = f^N$ with a fidelity per spin of $f=0.9879(5)$, see the inset of Fig.~\ref{fig:benchmark}b).

At larger $N$ the fidelity can no longer be computed.
Instead, we compare the free energy of the optimized ansatz $F_{\text{IQP}}$
with the free energy of the Gibbs state $F_\beta$, which we obtain from PT-QMC and treat as exact, see Appendix~\ref{app:QMC_PT}.
Using $\log\rho_\beta=-\beta(H-F_\beta)$, it is straightforward to show
\begin{align}
    \beta \left (F_{\text{IQP}}-F_\beta\right ) \ &= \ 
    \text{Tr}\big(\rho(\vec{\theta}^{\star})\log\rho(\vec{\theta}^{\star})\big)-\text{Tr}\big(\rho(\vec{\theta}^{\star})\log\rho_\beta\big)\nonumber\\
    &= \ \,S_{\text{rel}}\big(\rho(\vec{\theta}^{\star})\,\|\,\rho_\beta\big)\ ,
\end{align}
where $S_{\text{rel}}(\rho\|\sigma)$ is the quantum relative entropy between two mixed states~\cite{Vedral:2002zz}.
It measures the distinguishability between two mixed states and provides a lower bound~\cite{Khatri:2020dfc} on the Uhlmann-Jozsa mixed state fidelity~\cite{Jozsa:1994qja},
\begin{align}
    {\cal F}_1\geq e^{-S_{\text{rel}}(\rho\|\sigma)} \ , \quad{\cal F}_1 =  \left [\text{Tr}\left (\sqrt{\sqrt{\rho}\sigma\sqrt{\rho}}\right )\right ]^2 \ .
    \label{eq:F1}
\end{align}

The relative entropy per spin is shown in Fig.~\ref{fig:benchmark}c) up to $N=96$ for $h=0.3$, $\beta=3$ and several values of $k$.
This is the analogous quantity to the fidelity per spin in the inset of Fig.~\ref{fig:benchmark}b).
The relative entropy per spin is approximately constant, $S_{\text{rel}}/N\approx0.02\text{-}0.03$, for all $N$ and $k$, indicating that ${\cal F}_1^{1/N}> 0.97$ and the local quality of the ansatz does not degrade with system size or connectivity.
This is non-trivial because the Gibbs state is a QSG for $\beta=3, h=0.3$ and has strong correlations at all length scales.

\subsection{Negativity}
\noindent
An unentangled mixed state admits a convex decomposition as in Eq.~\eqref{eq:rho_decomp} where all the pure states $|\psi_i\rangle$ are fully separable, i.e. product states.
In a Gibbs state for $h=0$ this is satisfied for all $\beta$ by the ensemble of energy eigenstates, which contains only computational basis states. 
For $h\neq0$ there also exist rigorous bounds that establish separability for Gibbs states at very high temperatures~\cite{Bakshi:2024cqr,Kiani:2026ttw,Putterman:2026ofj}. 
However, these bounds are loose and cannot determine separability at lower temperatures. 
\begin{figure}
    \centering
    \includegraphics[width=\linewidth]{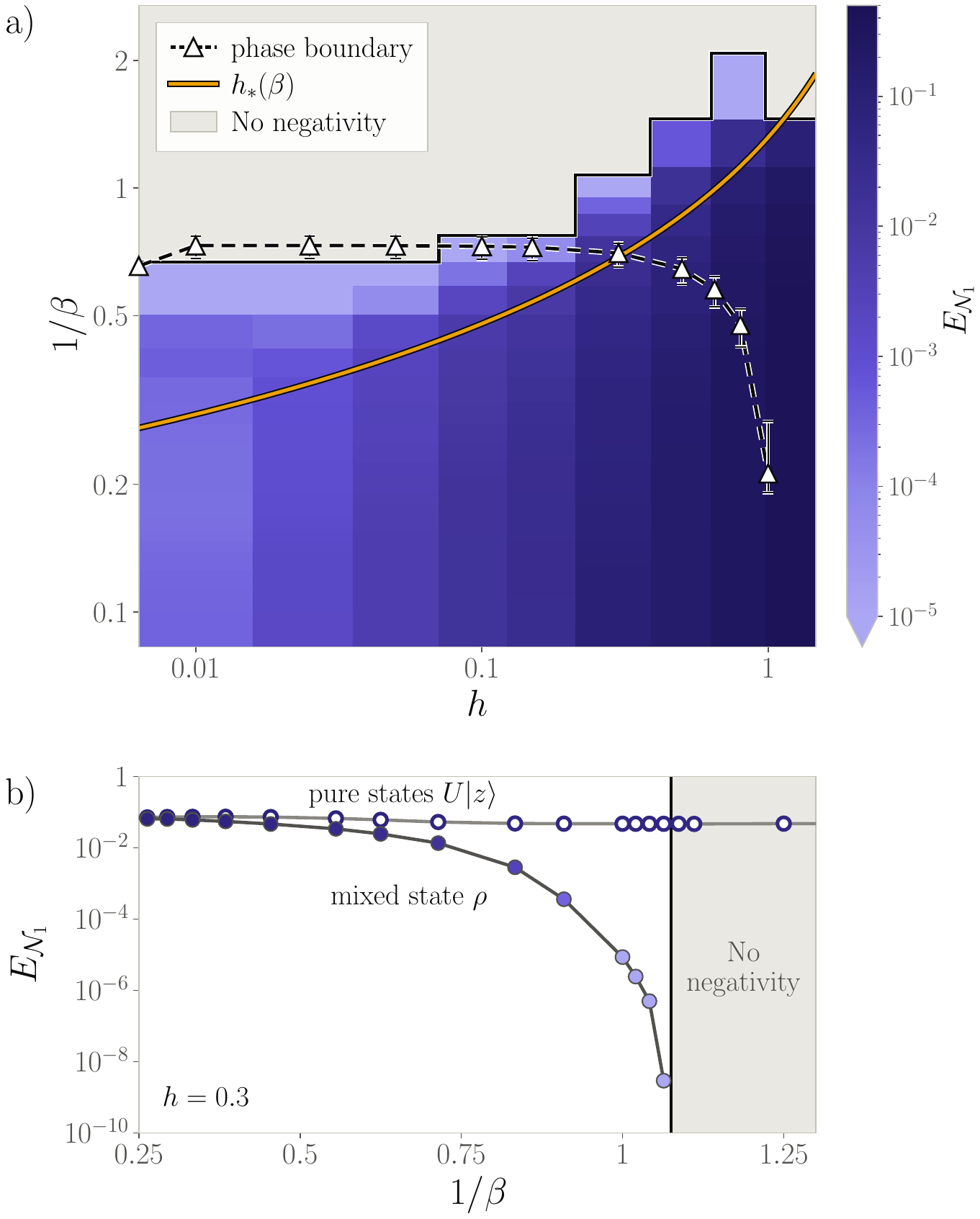}
    \caption{{\bf The average log-negativity of a single spin with the rest of the system, $E_{{\cal N}_1}$, in the 
    approximate
    Gibbs state.} a) The log-negativity throughout the $(h,1/\beta)$ plane is computed from the trained IQP circuit for $k=3,N=96$, and colored by the hue of purple. No single-spin negativity is detected in the gray region.
    It is compared to an approximate single-spin negativity 
    detection threshold
    $h_*(\beta)$ of the ideal Gibbs state computed for small $h$ (orange line).
    Overlaid is the QSG phase boundary line obtained from PT-QMC (white triangles).
    b) A cut at $h=0.3$ comparing the log-negativity of the mixed state (filled circles) to that of each pure state in the ensemble (open circles).
    The PT-QMC and log-negativity are averaged over 48 and 6 disorder instances respectively.
    }
    \label{fig:negativity}
\end{figure}

Establishing separability of a given mixed state is generally complicated as it requires certifying the existence of a convex decomposition into product states.
Here, we instead look at the negativity~\cite{Vidal:2002zz,ouyang2026logarithmic}, a witness for mixed state entanglement.
The negativity of a state $\rho$ with respect to a bipartition of the lattice into a subset $A$ and its complement is 
\begin{align}
    \mathcal{N}_{A}(\rho) \ = \frac{\|\rho^{\Gamma_{A}}\|_1-1}{2} \ = \ -\sum_{\lambda_i<0} \lambda_i\ ,
\end{align}
where ${\Gamma_{A}}$ is the partial transpose with respect to subsystem $A$, $\|\cdot\|_1$ is the trace norm and $\lambda_i<0$ are the negative eigenvalues of $\rho^{\Gamma_A}$.
A nonzero negativity certifies that the mixed state is entangled~\cite{Vidal:2002zz}.
However, a vanishing negativity does not guarantee separability because bound entanglement can be present~\cite{Horodecki:1997vt}.

We consider the average log-negativity between site $i$ and the rest of the lattice,
\[
E_{{\cal N}_1} \ = \ \frac{1}{N}\sum_{i=1}^N\log_2{(1 + 2{\cal N}_i(\rho))} \ . 
\]
This quantity vanishes in a mixed state with zero negativity, but $E_{{\cal N}_1}=0$ does not rule out negativity that is supported on larger patches of spins.
The negativity is usually not accessible beyond small systems but, as explained in Appendix~\ref{app:negativity}, the structure of the IQP+1q circuits makes this quantity easy to compute in our trained ansatz. 
We examine the negativity throughout the $(h,1/\beta)$ plane for a random Ising model with a bimodal coupling distribution $J_{ij}=\pm 1/\sqrt{k}$ and $k=3$.
Compared to a gaussian, the bimodal distribution simplifies the analysis because the coupling strength is bounded, and the onset of negativity is not set by rare, strongly coupled spins.
    
Figure~\ref{fig:negativity}a) shows $E_{{\cal N}_1}$ computed in the trained ansatz at $N=96$, with the shade of purple denoting its magnitude.
For a fixed transverse field strength, the negativity gradually decreases in magnitude as the temperature increases before rapidly going to zero above a threshold temperature.
No negativity is detected in the ansatz state above the threshold temperature indicating a ``sudden death" of negativity at finite-temperature. 
Similar phenomena have also been observed in one~\cite{Cavalcanti:2008kzj,Sherman:2015bjw} and two~\cite{Wang:2024fbt} dimensional spin systems.

The Gibbs state with no transverse field is separable. By expanding the thermal state around $h=0$ and making additional assumptions on the couplings we can compute a sufficient criterion for detecting single-spin negativity at weak field strength and low temperatures. The perturbative prediction of this detection threshold $h_*(\beta)$ is derived in Appendix~\ref{app:perturbative_negativity} where it is shown that,
\begin{align}
    h_*(\beta) \ \simeq \ 2 k^{1/4}\sqrt{k-1} \; e^{-\beta \sqrt{k}} \ .
    \label{eq:hstar}
\end{align}
This boundary is the orange curve in Fig.~\ref{fig:negativity}a) and its regime of validity is discussed in Appendix~\ref{app:perturbative_negativity}.
Below the boundary is a region in which single-spin negativity is detected. 
Our construction does not detect negativity above the boundary, however it could still be non-zero due to the approximations and assumptions made in our analysis.
The predicted negativity boundary occurs at lower temperature compared to the IQP+1q ansatz. 
This discrepancy could be caused by the conservativeness of the analytical threshold but it could also suggest that the ansatz retains mixed state entanglement to higher temperatures than the true Gibbs state.
Overlaid on Fig.~\ref{fig:negativity}a) is the paramagnet-QSG boundary (dashed black line) determined from PT-QMC, see Appendix~\ref{app:QMC_PT} for details.
The triangle at $h=0$ is the exact classical transition $1/\beta_c=0.655$, given by $(k-1)\tanh^2(\beta_c|J|)=1$~\cite{Thouless1986,MezardParisi2001}.
Between the perturbative estimate and the QSG boundary is a sizable region in which the Gibbs state is a QSG but our perturbative criterion does not detect negativity.
This leaves open the possibility of a separable QSG: 
a strongly correlated state with quantum fluctuations, $\langle X_i\rangle\neq0$, but no mixed-state entanglement.
This is not reproduced by the IQP+1q ansatz which, for small $h$, has negativity detected up to approximately the QSG phase boundary.

Figure~\ref{fig:negativity}b) shows a cut of a) at $h=0.3$, comparing $E_{{\cal N}_1}$ of the mixed state with that of the pure states $U|z\rangle$ in its ensemble decomposition.
For a pure state, the logarithmic negativity equals the R\'enyi-$1/2$
entropy of the reduced state~\cite{Vidal:2002zz}.
In our ansatz, this quantity is independent
of the input bitstring, so all pure states in the ensemble have
the same single-spin logarithmic negativity.
Although no negativity is detected in the mixed state above
$1/\beta\approx1.1$, its constituent pure states remain entangled
throughout the temperature range shown.
The negativity of each pure state is therefore washed out by the classical mixture over input states.

This examination of the negativity highlights that long-range correlations are generally  
unrelated to entanglement in mixed states.
At weak fields, we found evidence that there is long-range glassy order without single-spin negativity, and at strong fields there is negativity without glassy order.
This indicates that, at finite-temperature, the long-range order of the glass is carried by classical correlations, without strong entanglement.
This division is what allows the structure of our ansatz --a shallow quantum circuit acting on a correlated classical distribution-- to accurately capture the properties of a QSG.

\section{Quantum spin glass phase transition at finite temperature}
\label{sec:qsim}
\noindent
In this section, thermal states of the random transverse-field Ising model are prepared on a trapped-ion quantum computer~\cite{ransford2026helios} using the classically trained IQP+1q ansatz.
Details on the experimental implementation and error mitigation techniques are provided in Appendix~\ref{app:exp}.
Our primary goal is to observe the emergence of glassy order when cooled below the critical temperature.
All results are on a random 6-regular graph ($k=6$) with transverse field $h=0.3$ and six inverse temperatures $\beta\in\{0.6,1.0,1.4,1.8,2.2,3.0\}$.
For $N=8$, $16$, $32$ and $48$ we run six disorder instances, while for $N=96$ we run a single disorder instance.
The measured observables are compared to noiseless IQP+1q predictions (Appendix~\ref{app:IQP_V_formula}), and to PT-QMC (Appendix~\ref{app:QMC_PT}).
Differences from the exact IQP+1q ansatz isolate the effect of device and shot noise, while differences from PT-QMC, which is treated as exact, diagnose the limitations of the ansatz.
\begin{figure*}
    \centering
    \includegraphics[width=\linewidth]{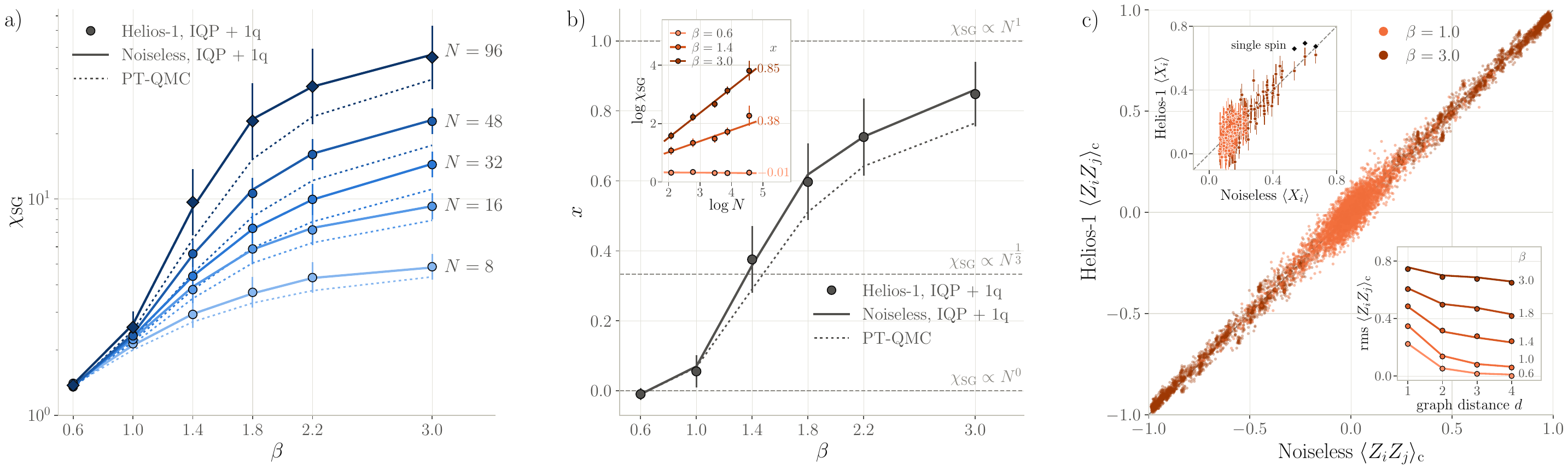}
    \caption{{\bf The build up of correlations when cooling across a quantum spin-glass transition}.
    Markers show the IQP+1q ansatz executed on the Helios-1 quantum device, solid lines the noiseless IQP+1q ansatz and dotted lines PT-QMC.
    a) Spin-glass susceptibility $\chi_{\text{SG}}$ in Eq.~\eqref{eq:chi_SG} against inverse temperature $\beta$ for $N=8$ to $96$.
    b) Scaling exponent $x$, defined in Eq.~\eqref{eq:size_exponent}, from a fit over all $N$.
    Dashed lines mark its expected values in the thermodynamic limit, $x=0$ in the paramagnet, $x=1/3$ at the QSG transition and $x=1$ in the glass.
    The inset shows the slope of $\log \chi_{\text{SG}}$ against $\log N$ which determines $x$.
    c) Observables measured on the Helios-1 quantum computer compared to noiseless IQP+1q for all connected correlators $\langle Z_iZ_j\rangle_{c}$ of the $N=96$ instance at $\beta=1.0$ and $3.0$ averaged over 400 shots.
    Points that lie on the diagonal agree exactly.
    The upper inset shows the same for $\langle X_i\rangle$ from 200 $x$-basis shots with the black diamonds being mean-field predictions (see text).
    The lower inset gives the rms $\langle Z_iZ_j\rangle_{c}$ over all pairs at graph distance $d$. 
    Error bars in a) and b) are the disorder standard error, see Appendix~\ref{app:QMC_PT}.
    The error bars in c) represent shot-noise obtained by bootstrap resampling over the measured bitstrings.}
    \label{fig:spin_glass_expt}
\end{figure*}

Spin-glass order is difficult to detect because of the inherent randomness of the model.
Below the spin-glass transition temperature, the Gibbs state splits into clusters of states, separated by free energy barriers that grow with system size.
Within a cluster, each spin is magnetized, but in a direction that is random from site to site.
Because the model is invariant under the $Z_2$ spin-flip symmetry, each cluster of states appears in the Gibbs state together with its flipped partner and the expectation value of the local magnetization vanishes, $\langle Z_i\rangle=0$.
Glassy order therefore appears only in how the spins are correlated with each other.

\subsection{Observables}
\noindent
One way to identify glassy order is with the spin-glass susceptibility,
\begin{align}
    \chi_{\text{SG}}(\beta) \ = \ \frac{1}{N} \,\mathbb{E} \left [  \sum_{i,j}\langle Z_i Z_j\rangle_c^2\right ]
    \label{eq:chi_SG}
\end{align}
where $\mathbb{E}$ denotes the average over Hamiltonian instances and the connected correlator is $\langle Z_i Z_j\rangle_c = \langle Z_i Z_j\rangle-\langle Z_i\rangle\langle Z_j\rangle$.
Squaring removes the random signs of the glassy order and the scaling of $\chi_{\text{SG}}$ with system size distinguishes the phases.
In a paramagnet, correlations decay exponentially with graph distance and spins are only strongly correlated if they are near to each other.
Hence, the spin-glass susceptibility is a constant and $\chi_{\text{SG}}\propto N^0$.
In the glassy phase, the clusters of states in the Gibbs state are characterized by a rigid, but seemingly random, configuration.
This leads to strong correlations between pairs of spins no matter how far apart they are and $\chi_{\text{SG}}\propto N$.
At the transition, mean-field theory predicts $\chi_{\text{SG}}\propto N^{1/3}$ at zero transverse field~\cite{Takahashi2010,Aspelmeier2016}.
This scaling is expected to hold with a transverse field because the finite-temperature transition is in the same universality class as the classical spin-glass transition~\cite{Vojta2003,Read1995}.
Hence, for a given $\beta$, the system-size dependence of $\chi_{\text{SG}}(\beta)$ defines a scaling exponent
\begin{align}
    x = \frac{d\log\chi_{\text{SG}}(\beta)}{d\log N} \ ,
    \label{eq:size_exponent}
\end{align}
which we estimate as the slope of a linear fit of $\log\chi_{\text{SG}}$ against $\log N$.
We use $x$ to distinguish the different phases and locate the critical inverse temperature $\beta_c$ where $x=1/3$.

Figure~\ref{fig:spin_glass_expt}a) shows the spin-glass susceptibility for several temperatures.
At $\beta=0.6$, $\chi_{\text{SG}}$ is approximately constant for all $N$ and grows as the temperature is lowered, with the rate of growth increasing for larger systems.
The quantum computer reproduces the noiseless ansatz at each system size but predicts a larger $\chi_{\text{SG}}$ compared to PT-QMC.
This indicates that the ansatz exhibits stronger correlations compared to the true Gibbs state.
Figure~\ref{fig:spin_glass_expt}b) shows the scaling exponent $x$ in Eq.~\eqref{eq:size_exponent}, obtained at each temperature from a linear fit (inset).
The exponent stays near zero at high temperature, rises through the critical scaling $x=1/3$ and approaches $x=1$ at the lowest temperature.
A linear interpolation gives the critical inverse temperature, where $x=1/3$, as $\beta_c=1.35^{+0.22}_{-0.11}$ on the quantum device, in agreement with the noiseless IQP+1q value of $1.37^{+0.20}_{-0.12}$, and $\beta_c=1.48^{+0.26}_{-0.17}$ for PT-QMC.
The uncertainties are 68\% bootstrap intervals over disorder instances, and do not include finite-size corrections.

Figure~\ref{fig:spin_glass_expt}c) compares the hardware results with the $N=96$ noiseless ansatz for every connected correlator at $\beta=1.0$ and $3.0$.
The points scatter about the diagonal at the level expected from shot noise, with little indication of additional device noise.
At $\beta=1.0$ the correlators cluster near zero, as expected in a paramagnet, while at $\beta=3.0$ most pairs are strongly correlated due to the glassy order.
The strong correlations are long-range as illustrated in the lower inset which gives the root-mean-square (rms) correlation as a function of the graph distance between the two spins.
In the paramagnetic regime, the correlations rapidly decay beyond nearest neighbor, whereas at $\beta=3.0$ the correlations are nearly constant for all distances.

The upper inset of Fig.~\ref{fig:spin_glass_expt}c) shows the transverse magnetization $\langle X_i\rangle$ of every qubit.
This tests the off-diagonal, coherent part of the prepared state, which is absent in a classical spin glass with $h=0$.
Hardware results track the noiseless expectations and the spread of $\langle X_i\rangle$ is significantly larger in the glassy ($\beta=3.0$) phase compared to the paramagnetic ($\beta=1.0$) phase.
The largest values of $\langle X_i\rangle$ belong to weakly pinned spins, whose effective longitudinal field $\ell_i=\langle Z_i\sum_jJ_{ij}Z_j\rangle$ happens to be small, and are therefore more susceptible to being polarized in the $x$-direction by the transverse field.
In the glass, the configuration of spins is rigid, and the measured $\langle X_i\rangle$ is reproduced well by treating each spin as having its own longitudinal field $\ell_i$ and transverse field strength $h$ which gives $\langle X_i\rangle=h\tanh\big(\beta\sqrt{h^2+\ell_i^2}\big)/\sqrt{h^2+\ell_i^2}$.
This mean-field prediction is shown as black diamonds for the three largest values of $\langle X_i\rangle$ in Fig.~\ref{fig:spin_glass_expt}c).
Quantum fluctuations in the glass are therefore concentrated on a minority of weakly-pinned spins.

\subsection{Sampled bitstrings}
\begin{figure*}
    \centering
    \includegraphics[width=0.8\linewidth]{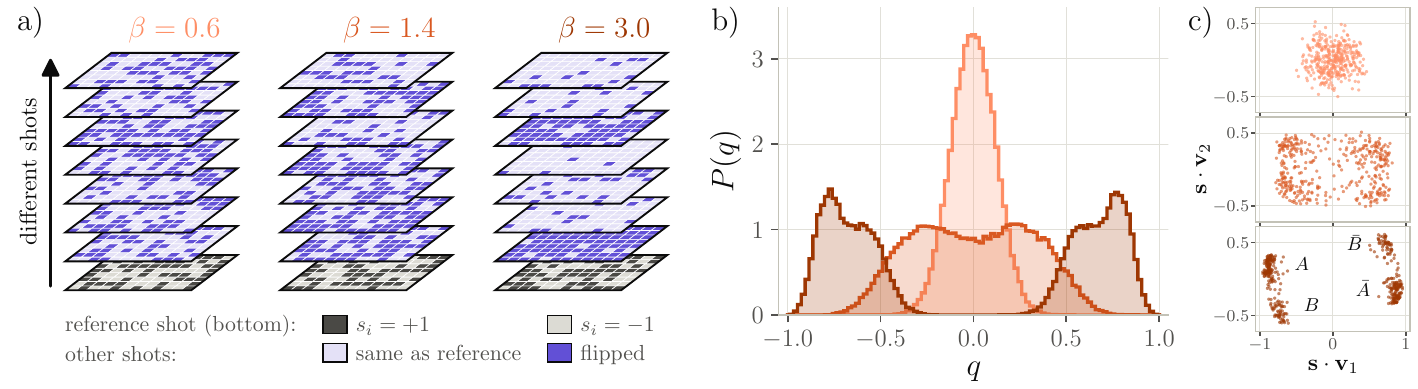}
    \caption{{\bf Glassy order in the bitstrings measured on the Helios-1 ion-trap quantum computer}.
    a) Each plane is one shot, with the $N=96$ qubits arranged on a $12\times8$ grid.
    The bottom plane is a randomly chosen reference shot with dark gray being $s_i=+1$ and light gray being $s_i=-1$.
    Above it are seven other random shots colored by whether each spin is the same as in the reference (light blue) or flipped (dark blue).
    b) The probability distribution $P(q)$ of the overlaps $q$ between all pairs of shots defined in Eq.~\eqref{eq:bitstring_overlap}.
    c) Every shot projected onto the two leading eigenvectors $\mathbf{v}_1$, $\mathbf{v}_2$ of the measured covariance matrix $C_{ij}=\langle Z_iZ_j\rangle_c$.
    The colors in b) and c) correspond to the temperatures in a).}
    \label{fig:bitstrings}
\end{figure*}

\noindent
The onset of glassy order is also visible in properties of the sampled $z$-basis bitstrings.
In the glassy phase, the thermally occupied states in the Gibbs ensemble form clusters.
The different clusters have similar free energies, and configurations within a cluster are close in Hamming distance, while configurations in different clusters are far.
This is illustrated in Fig.~\ref{fig:bitstrings}.
Panel a) shows, at three temperatures, a random reference shot at the bottom where the bits have been arranged on a $12\times 8$ grid with a square being dark (light) gray if the measured bit has $Z$ eigenvalue $s_i=+1$ ($-1$).
Above it are seven different shots that are colored light (dark) blue if the spin is the same (flipped) relative to the reference shot.
At high temperatures, each sample looks random with respect to the reference shot.
Clusters start to form as the system cools to a glass, which leads to correlations in the samples.
The clusters form in pairs due to the $Z_2$ spin-flip symmetry and, at $\beta=3.0$, the shots are either mostly similar to the reference or mostly flipped. 

The clustering can be identified more quantitatively by looking at the overlap $q$ between two measured bitstrings ($a$ and $b$) defined as,
\begin{align}
    q \ = \  \frac{1}{N}\sum_{i=1}^{N} s^a_i s^b_i  \ = \ 1-\frac{2}{N}d_H(a,b)\ ,
    \label{eq:bitstring_overlap}
\end{align}
The overlap is $+1$ for identical shots, $-1$ if every bit is flipped, and close to zero for unrelated ones. 
The second equality has re-expressed this quantity in terms of the Hamming distance $d_H$ between $a$ and $b$.
Figure~\ref{fig:bitstrings}b) shows the probability distribution $P(q)$ of the overlaps between all pairs of 400 shots.
In the paramagnet ($\beta=0.6$), $P(q)$ is a narrow Gaussian centered at zero, as expected if the two shots are unrelated, and $q$ is a sum of $N$ independent terms.
Near the glass transition ($\beta=1.4$), $P(q)$ broadens into a flat-topped distribution as bimodality begins to emerge.
In the glass ($\beta=3.0$), the probability distribution becomes bimodal because each shot lands either in a cluster or its spin-flip partner.
Note that the spin flip symmetry is not manifest in the ansatz and emerges during training because it lowers the free energy by increasing the entropy, see Appendix~\ref{app:spin_flip_sym}.

As the temperature is lowered below the transition, the thermally occupied configurations split into more and more clusters.
The first splitting is into two clusters related by spin-flip symmetry.
At $\beta=3.0$, each peak of $P(q)$ in Fig.~\ref{fig:bitstrings}b) also has an inner shoulder at $|q|\approx0.6$, which indicates a further splitting.
The structure of the clusters can be analyzed through the eigenvectors of the covariance matrix $C_{ij}=\langle Z_iZ_j\rangle_c$.
The $N$-dimensional eigenvectors ${\bf v}_{n}$ are ordered by the magnitude of their eigenvalue and normalized so that the projection $\mathbf{s}\cdot\mathbf{v}_{n}$ of a shot lies between $-1$ and $1$.

We perform a principal component analysis (see Appendix~\ref{app:pca}) by projecting each shot onto the two eigenvectors with largest eigenvalue, ${\bf v}_1$ and ${\bf v}_2$, as shown in Fig.~\ref{fig:bitstrings}c).
In the paramagnet ($\beta=0.6$), the shots form a single cluster with no preferred direction, at $\beta=1.4$ they gather into four loose groups, and at $\beta=3.0$ they condense into four separate clusters.
The four clusters are denoted $\{A,B,\bar{A},\bar{B}\}$, where a bar represents a global spin flip. 
To uncover the ordering underlying the clustering, we examine the magnetization averaged over shots within a cluster e.g., ${\bf m}_{A}$ for cluster $A$.
Taking the sign of the magnetization gives a representative spin configuration $\mathbf{s}_A=\mathrm{sign}(\mathbf{m}_A)$.
We find that $\mathbf{s}_A=-\mathbf{s}_{\bar{A}}$ on every site and $\mathbf{s}_B=-\mathbf{s}_{\bar{B}}$ on 92 of the 96 sites.
Thus, the leading eigenvector, ${\bf v}_1$, is identified with global spin flips.

The second clustering is identified by looking at the differences between $\mathbf{s}_A$ and $\mathbf{s}_B$.
We merge each cluster with its spin-flipped partner for higher statistics and find that the two clusters differ on 9 spins.
The 9 spins form a connected patch on the graph whose internal bonds are all satisfied ($J_{ij}s_{i}s_{j}<0$), while the boundary bonds connecting the patch to the rest of the system contain nearly an equal number of satisfied (18) and unsatisfied (14) bonds.
Flipping the spins within the patch thus costs little energy and the splitting between $A$ and $B$ represents a low-energy ``patch" excitation that collectively flips the 9 spins.

In Appendix~\ref{app:pca}, we use the density-based clustering algorithm HDBSCAN~\cite{mcinnes2017hdbscan} to identify clusters without relying on visual inspection of the projections.
At $\beta=3.0$ this method splits each of $A$ and $\bar{A}$ into two sub-clusters, which are visible in the ${\bf v}_2$-${\bf v}_3$ plane.
We also compare the measured bitstrings to samples drawn from the trained FVSBN, and find that the clustering is already present in the classical sampler.

The statistical properties of sampled bitstrings analyzed in this section
are often more challenging for classical simulation methods than local observables.
Our ansatz is an ensemble of dressed IQP circuits and,
for specific choices of the ansatz parameters, this is effectively a noisy IQP circuit (see Appendix~\ref{app:IQP_hardness}). 
Whether such a circuit is classically easy or hard to sample from depends both on the noise model and the noise strength~\cite{bremner2011classical, Bremner2017achievingquantum,  bremner2016average, RajakumarPolytime2024, fujii2016computational}. 
The existing results cannot be directly applied to our ansatz as the FVSBN is more expressive than a typical noise model. 
In Appendix~\ref{app:IQP_hardness} we show that existing worst-case hardness proofs for IQP circuits extend to subfamilies of mixed states generated by our ansatz, even in the presence of weak local Pauli noise coming from the device.

On the other hand, because our ansatz is trained on a loss built from low-weight Pauli operators, there is a possibility of classical \emph{spoofing}.
Spoofing has been demonstrated in quantum generative modeling, where IQP circuits are trained on a local maximum mean discrepancy loss that consists of few-body Pauli-$Z$ operators.
In that setting, a classical sampler can be constructed that is close to the trained IQP circuit with respect to this local loss, even though the two output distributions differ in total variation distance~\cite{crognaletti2026train, kurkin2026towards,ponce2026raising,xu2026trained}.
Our ansatz is more general, and thermal state preparation makes sampling in more than one measurement basis of interest, so this analysis does not directly apply.
An extension to our setting may nevertheless be possible, and our results should be read with this caveat in mind.
Finally, we note that the practical implications of spoofing remain to be understood.

\section{Outlook}
\label{sec:outlook}
\noindent
In this work, we have introduced a variational circuit ansatz for Gibbs states that can be trained classically at scale.
The ansatz applies a shared quantum circuit to computational-basis states sampled from a classical probability distribution.
Its structure permits efficient classical estimation of the free energy, which serves as the loss function, and the mixed state is prepared without ancillas.
We applied the ansatz to the random transverse-field Ising model and implemented the circuit ensemble on up to 96 qubits of Quantinuum's Helios-1 trapped-ion quantum computer at six temperatures that crossed the glass phase boundary.
The effects of device noise were negligible due to the circuit ansatz being shallow and we were able to resolve glassy features in observables and the statistics of measured bitstrings.

By design, our ansatz allows low-weight Pauli observables to be estimated efficiently with a classical computer.
However, there are still two potential routes to quantum advantage.
The first is in sampling from the prepared state.
Because the ansatz family contains IQP circuits, exact sampling from this family is classically hard in the worst case~\cite{bremner2011classical}.
As discussed in Appendix~\ref{app:IQP_hardness}, our ansatz inherits this worst-case hardness for certain parameter subfamilies.
However, the trained ansatz ideally approximates the exact Gibbs state which, for Ising models, admits a $z$-basis sampler through PT-QMC, see Appendix~\ref{app:QMC_PT}. 
Therefore, a sampling advantage requires other measurement bases and/or systems for which QMC is inefficient, for example those with a sign problem.
In addition, recent work in quantum generative modeling has given a construction of a classical sampler in the $z$-basis that is close to a trained IQP circuit with respect to a local loss~\cite{crognaletti2026train, kurkin2026towards,ponce2026raising,xu2026trained}.
Thus, the extension of classical spoofing, and other classical simulation methods~\cite{rudolph2026thermal, rudolph2026exploiting, minervini2026sampling}, to our setting must be kept in mind.
Another path toward advantage is to use the prepared thermal states to initialize a larger quantum computation.
Downstream applications include finite-temperature dynamics, trial states for quantum phase estimation~\cite{kitaev1995quantum, cleve1998quantum, abrams1999quantum, fomichev2024initial, halder2023iterative}, or as initial states for quantum imaginary-time evolution~\cite{gluza2026double} and autonomous coherent training~\cite{srimahajariyapong2026autonomous,burato2026fully,acedo2026quantum, catli2026efficient,wanjura2025quantum}.

Our results also bear on the study of warm starts in variational quantum algorithms.
The loss landscape of IQP circuits with a local cost is exponentially flat on average under random initialization~\cite{lerch2026iqp,shen2026characterizing}, and warm-start initialization offers a way around this problem~\cite{mhiri2025unifying,puig2025variational,puig2026warmstartscoldstates,vzunkovivc2026trainable,lerch2026iqp,park2024hamiltonian,wang2024trainability}.
However, a variance bound by itself only guarantees a non-vanishing loss variance within a region around the initialization whose size shrinks polynomially with the system size, so the required precision still grows with $N$~\cite{lerch2026iqp,mhiri2025unifying,puig2025variational,puig2026warmstartscoldstates}.
In addition, selecting a suitable initialization point can itself be challenging~\cite{kulshrestha2026exponentially}, which puts the practicality of warm starts further in question.
Despite these challenges, there is early empirical evidence that warm starts may work at scale~\cite{lerch2026iqp,Recio-Armengol:2025dpz}.
Here we add to this evidence and also validate the trained states on quantum hardware.
In particular, we find that training which starts at infinite temperature and cools in steps succeeds at system sizes up to $N=96$ and gives states that approximate the target Gibbs states well.
On the theoretical side, our analysis extends warm-start guarantees to the minimization of the free energy $F_\beta$ of mixed states, which may be of independent interest.

Several extensions could improve the accuracy and broaden the applicability of the ansatz.
Expanding to non-orthogonal pure-state ensembles would increase expressivity, at the cost of losing an efficiently computable entropy.
As explored in Appendix~\ref{app:clean_ising}, this can be circumvented by instead using an efficiently computable entropy lower bound.
The IQP circuits could also be replaced by another circuit family that permits efficient classical evaluation of $\langle z|U^{\dagger}HU|z\rangle$ for arbitrary computational-basis states $|z\rangle$.
This could include circuit families for which $U^{\dagger}HU$ has a low-bond-dimension matrix-product-operator representation or a sparse representation in the Pauli basis.

The success of the IQP+1q ansatz in a QSG highlights that long-range correlations in thermal states can coexist with shallow quantum circuits.
This is consistent with results showing that bipartite entanglement can remain short-ranged even when the correlation length diverges at a finite-temperature phase transition~\cite{Kuwahara:2021mkh,Wu:2019qvm}.
An intriguing future direction is to determine the class of thermal states that can be accurately represented by a shallow circuit acting on a classical ensemble.
The circuit depth will necessarily be larger for systems with long-range entanglement, one example being a zero-temperature quantum critical point.

\vspace{1em}

\begin{acknowledgments}
\noindent
The authors gratefully acknowledge Quantum Hackamonth at the Centre for Quantum Technologies in Singapore which brought us together to work on this project.
The authors also acknowledge Eric R. Anschuetz, Joseph Bowles, Dominik Hangleiter and Nikita Zemlevskiy for helpful discussions.
Code for training the IQP+1q ansatz can be found at
\url{https://github.com/Roland-Farrell/iqp-thermal}.

M.F. acknowledges support from the Klaus Tschira Foundation, Quantum Frontiers and Quantum Valley Lower Saxony.
This project is supported by the National Research Foundation, Singapore through the National Quantum Office, hosted in A*STAR, under its Advanced Quantum Computing Infrastructure Funding Initiative (S25Q8D9001).
R.P. acknowledges the support of the SNF Quantum Flagship Replacement Scheme (Grant No.~215933). S.T. acknowledges Exchange Faculty Travel Grant: TG168033 from Chulalongkorn University, as well as funding from National Research Council of Thailand (NRCT) [grant number N42A680126]. S.T. further acknowledges Thailand Science research and Innovation Fund Chulalongkorn University (IND\_FF\_69\_258\_2300\_062).
R.F.~acknowledges support from the U.S.~Department of Energy QuantISED program through the theory consortium “Intersections of QIS and Theoretical Particle Physics” at Fermilab, from the U.S.~Department of Energy, Office of Science, Accelerated Research in Quantum Computing, Quantum Utility through Advanced Computational Quantum Algorithms (QUACQ), and from the Institute for Quantum Information and Matter, an NSF Physics Frontiers Center
(PHY-2317110). 
R.F.~additionally acknowledges support from a Burke Institute prize fellowship. 
This research was done using services provided by the OSG Consortium~\cite{osg07,osg09,https://doi.org/10.21231/906p-4d78,https://doi.org/10.21231/0kvz-ve57}, which is supported by the NSF awards \#2030508 and \#2323298.

\end{acknowledgments}
\section*{Artificial Intelligence Disclosure}
\noindent
The authors acknowledge the use of Claude and ChatGPT for assistance with manuscript writing and revision, analytical calculations, and the improvement of existing code. All scientific content, analyses, and conclusions were independently reviewed and verified by the authors.

\newpage
\bibliography{bibi}

\onecolumngrid

\newpage

\appendix

\makeatletter
\begingroup

\begin{center}
    {\large \bfseries Appendix for\par ``\@title''\par}
    \bigskip
    {\bfseries Contents\par}
\end{center}

\c@tocdepth=1\relax
\renewcommand{\cftsecaftersnum}{.}
\renewcommand{\cftsecleader}{\cftdotfill{\cftdotsep}}

\let\savedcontentsline\contentsline
\let\contentsline\@gobblefour
\def\appendix{\let\contentsline\savedcontentsline}
\@starttoc{toc}

\endgroup
\makeatother

\newpage


\section{Classical evaluation of IQP+1q}
\label{app:IQP_V_formula}
\noindent 
Local observables can be classically computed efficiently in the IQP+1q ansatz.
This was used for pure states (no $p_z$) in Ref.~\cite{Recio-Armengol:2025dpz} and improved to remove Monte Carlo sampling variance in Ref.~\cite{schindler2022variational}.
The expectation value of an observable $O$ is
\begin{align}
\text{Tr}(\rho(\vec{\theta}) O) \ &= \ \sum_z p_{z}
    \langle z|W^{\dagger}_{1q}U^{\dagger}_{\text{IQP}}V_{1q}^{\dagger}OV_{1q}U_{\text{IQP}}W_{1q}|z\rangle \ ,
\end{align}
where we have dropped the $\vec{\theta}$ dependence on the right hand side for clarity.
The single qubit rotation $V_{1q}$ can be absorbed to define a new observable $\tilde{O} = V_{1q}^{\dagger}OV_{1q}$ that is supported on the same number of sites.
Similarly, $W_{1q}$ can be applied to the initial state to give,
\[
|\phi_z\rangle \ = \ W_{1q}|z\rangle \ = \ \otimes_{i=1}^{N}\left (u_i|0\rangle + v_i|1\rangle \right)
\]
where $u_i$ and $v_i$ are complex coefficients, with $|u_i|^2 + |v_i|^2=1$, that depend on $|z\rangle$ and $W_{1q}$.
In this notation we have,
\[
\text{Tr}(\rho(\vec{\theta}) O) \ =  \ \sum_z p_z \langle \phi_z|U^{\dagger}_{\text{IQP}} \tilde{O}U_{\text{IQP}}|\phi_z\rangle \ .
\]
It is sufficient to just consider the evaluation for a single computational basis state $|z\rangle$ as an unbiased estimator for the full expectation value can be obtained by sampling from $p_z$.

Of relevance to this work is the evaluation of the terms in the Hamiltonian, as well as the magnetization.
This is captured by the evaluation of an arbitrary single or two qubit observable.
First, consider a single qubit observable $O_i$.
It will be convenient to write $\sigma^z_i\equiv Z_i$ and $\sigma^{\pm}_i=(X_i\pm iY_i)/2$, and to define,
\begin{align}
    m_i \ &= \ \langle\phi_z| \sigma^z_i|\phi_z\rangle \ = \ |u_i|^2 - |v_i|^2 \nonumber \\
    q_i \ &= \ \langle \phi_z |\sigma^+_i|\phi_z\rangle \ = \ u_i^* v_i
\end{align}
After conjugating by the single qubit rotation the observable can be expanded in the Pauli basis as,
\[
\tilde{O}_i \ = \ a_0 \1 \ + \ a_+ \sigma^+_i \ + \ a_- \sigma^-_i \ + \ a_z \sigma^z_i \ .
\]
Each term can be evaluated separately,
\begin{align}
   \langle \phi_z|U_{\text{IQP}}^{\dagger} \, \1 \, U_{\text{IQP}}|\phi_z\rangle \ &= \ 1 \nonumber \\
   \langle \phi_z| U_{\text{IQP}}^{\dagger}\sigma^z_iU_{\text{IQP}}|\phi_z\rangle \ &= \ m_i \nonumber \\
   \langle \phi_z|U_{\text{IQP}}^{\dagger} \sigma^+_iU_{\text{IQP}}|\phi_z\rangle \ &= \  q_i\prod_{j\in \text{n.n.}(i)}\left [\cos\phi_{ij} + i m_j \sin\phi_{ij}\right ] \nonumber \\
   \langle \phi_z|U_{\text{IQP}}^{\dagger} \sigma^-_iU_{\text{IQP}}|\phi_z\rangle \ &= \   (\langle \phi_z|U_{\text{IQP}}^{\dagger} \sigma^+_iU_{\text{IQP}}|\phi_z\rangle)^* \ ,
\end{align}
where $\text{n.n.}(i)$ is the set of sites that are connected to $i$.
The third line follows from $U_{\text{IQP}}=\prod_{\langle ij\rangle}e^{-i\phi_{ij}\sigma^z_i\sigma^z_j/2}$ and the identity $e^{i\phi_{ij}\sigma^z_i\sigma^z_j/2}\,\sigma_i^+\,e^{-i\phi_{ij}\sigma^z_i\sigma^z_j/2} = \sigma_i^+ e^{i\phi_{ij}\sigma^z_j}$, with $\langle\phi_z|e^{i\phi_{ij}\sigma^z_j}|\phi_z\rangle=\cos\phi_{ij}+im_j\sin\phi_{ij}$.
Putting everything together gives,
\begin{align}
    \langle \phi_z|U_{\text{IQP}}^{\dagger}\tilde{O}_iU_{\text{IQP}}|\phi_z\rangle  =  a_0  +  a_+q_i\prod_{j\in \text{n.n.}(i)}\left [ \cos\phi_{ij}+im_j\sin\phi_{ij}\right ] +  a_-q_i^*\prod_{j\in \text{n.n.}(i)}\left [ \cos\phi_{ij}-im_j\sin\phi_{ij}\right ]  +  a_zm_i
\end{align}
A similar process can be used to obtain a closed form expression for the expectation value of a two-qubit observable $O_{ij}$.
Expanding again in the Pauli basis gives,
\begin{align}
    \tilde{O}_{ij} \ = \ V_{1q}^{\dagger}O_{ij}V_{1q} \ = \ \sum_{\mu,\nu\in\{\mathds{1},\sigma^+,\sigma^-,\sigma^z \}}a_{\mu\nu} \sigma^\mu_i\sigma^\nu_j \ .
    \label{eq:Oij_decomp}
\end{align}
All the components with the identity are covered by the previous determination of $O_i$.
This leaves the terms with Pauli weight two, of which there are four unique classes,
\begin{align}
&\langle \phi_z|U_{\text{IQP}}^{\dagger}\sigma^z_i\sigma^z_jU_{\text{IQP}}|\phi_z\rangle
= m_i m_j ,
\nonumber\\
&\langle \phi_z|U_{\text{IQP}}^{\dagger}\sigma_i^+ \sigma^z_jU_{\text{IQP}}|\phi_z\rangle
= q_i
\left[
    m_j\cos\phi_{ij}+i\sin\phi_{ij}
\right]\prod_{\ell\in\text{n.n.}(i)\setminus\{j\}}
\left[
    \cos\phi_{i\ell}
    +i m_\ell\sin\phi_{i\ell}
\right] ,
\nonumber\\
&\langle \phi_z|U_{\text{IQP}}^{\dagger}\sigma_i^+\sigma_j^-U_{\text{IQP}}|\phi_z\rangle
= q_i q_j^*
\prod_{\ell\in[\text{n.n.}(i)\cup\text{n.n.}(j)]\setminus\{i,j\}}
\left[
    \cos (\phi_{i\ell}-\phi_{j\ell})
    +i m_\ell
    \sin (\phi_{i\ell}-\phi_{j\ell})
\right] ,
\nonumber\\
&\langle \phi_z|U_{\text{IQP}}^{\dagger}\sigma_i^+\sigma_j^+U_{\text{IQP}}|\phi_z\rangle
= q_i q_j
\prod_{\ell\in[\text{n.n.}(i)\cup\text{n.n.}(j)]\setminus\{i,j\}}
\left[
    \cos (\phi_{i\ell}+\phi_{j\ell})
    +i m_\ell
    \sin (\phi_{i\ell}+\phi_{j\ell})
\right] \ .
\end{align}
where $\phi_{i\ell}=0$ if $\ell\notin\text{n.n.}(i)$.
The other expectation values can be obtained by reflection symmetry or the Hermitian conjugate.
Combining these expressions with Eq.~\eqref{eq:Oij_decomp} gives a closed form expression for an arbitrary two-qubit observable.

\section{Warm-start initialization guarantee}
\label{app:warmstart}
\providecommand{\Var}{\operatorname{Var}}
\noindent
In this appendix, we prove the warm-start guarantee that is stated informally in Theorem~\ref{th:thermal-warm-start-informal}.
The training procedure of Sec.~\ref{sec:ansatz} cools the ansatz through a sequence of inverse temperatures, and initializes the training at each one with the parameters optimized at the previous one.
To determine if an initialization is useful, we must bound two quantities. First, we must show the free energy varies appreciably in the region around the inherited parameters, so that the loss landscape is not exponentially flat where the training starts.
Second, we must show how far the inherited state is from the new Gibbs state.
We derive both quantities for a single cooling step.

The appendix is organized as follows.
Appendix~\ref{app:warmstart-setup} introduces the notation and the assumptions on the circuit.
Appendix~\ref{app:warmstart-summary} states the formal version of Theorem~\ref{th:thermal-warm-start-informal}, describes two supporting results, and outlines the proof.
Appendix~\ref{app:warmstart-proofs} contains the proofs.
Throughout this appendix, we take $h\to-h$ in Eq.~\eqref{eq:Hamiltonian} which can be achieved by the unitary transformation $H\to Z^{\otimes N}HZ^{\otimes N}$.

\subsection{Setup}\label{app:warmstart-setup}
\noindent
The training procedure in Sec.~\ref{sec:ansatz} lowers the temperature in steps, where each step starts from the parameters optimized at the previous inverse temperature.
We call these the inherited parameters, and the state that they prepare the inherited state.
Here we analyze one such step.
Consider a cooling step from $\beta=\beta_\ell\geq0$ to $\beta'=\beta_{\ell+1}>\beta$, so that the step $\delta\beta$ of Theorem~\ref{th:thermal-warm-start-informal} is $\beta'-\beta$. We bound the variance of the free energy $F_{\beta'}$ around the inherited parameters and the distance of the inherited state from the Gibbs state $\rho_{\beta'}$. The variance quantifies how much the loss landscape varies in the region where the training at $\beta'$ starts, which is a proxy for the trainability of the loss in that region.
The distance quantifies how well the warm start approximates the new target.

We write $\rho_\beta=e^{-\beta H}/Z_\beta$, where $Z_\beta=\Tr(e^{-\beta H})$. Throughout, $\|\cdot\|_1$ denotes the trace norm and $\|\cdot\|_\infty$ the operator norm. In the main text, $\vec\theta$ collects all variational parameters. Here we split it as $\vec\theta=(\vec\theta_U,\vec\theta_p)$, because the two parts enter the proofs differently. In the ensemble of Eq.~\eqref{eq:ansatz}, let $\vec\theta_U=(\vec\theta_V,\vec\phi,\vec\theta_W)$ denote the circuit angles in Eq.~\eqref{eq:unitary} and ${\vec\theta_p=(\vec b,W)}$ the classical parameters of the FVSBN. All components of $\vec\theta$ are independent parameters. The input state $D_{{\vec\theta_p}}=\sum_{z\in\{0,1\}^N}p_{{\vec\theta_p}}(z)\ket{z}\bra{z}$ and the output state $\rho({\vec\theta_U},{\vec\theta_p})=U({\vec\theta_U})D_{{\vec\theta_p}}U({\vec\theta_U})^\dagger$ have the same eigenvalues. Since $S(\rho)=-\Tr(\rho\log\rho)$, the free energy $E-S/\beta$ at $\beta>0$ takes the form
\begin{align}
F_\beta({\vec\theta_U},{\vec\theta_p})
&=\Tr[H\rho({\vec\theta_U},{\vec\theta_p})]+\frac{1}{\beta}\sum_z p_{{\vec\theta_p}}(z)\log p_{{\vec\theta_p}}(z).
\label{eq:thermal-free-energy}
\end{align}
The circuit angles therefore enter the free energy only through the expectation value of $H$, while the classical parameters enter through both the energy and the entropy.
For the fully visible sigmoid belief network (FVSBN) in Eqs.~\eqref{eq: FVSBN} and \eqref{eq: FVSBN paramteres}, write $z_{<i}=({z_1},\ldots,z_{i-1})$ and $z_{>i}=(z_{i+1},\ldots,{z_N})$. With $g(x)=(1+e^{-x})^{-1}$,
\begin{align}
p_{{\vec\theta_p}}(z_i=1\mid z_{<i})
&=g\!\left(b_i+\sum_{k<i}W_{ik}z_k\right).
\label{eq:thermal-step-fvsbn}
\end{align}
Here $g$ is the sigmoid function, which is denoted $\sigma$ in Eq.~\eqref{eq: FVSBN paramteres}. We rename it to avoid confusion with the inherited state $\sigma_\ell$ defined below.

To probe the loss landscape around the warm start, we sample parameters in a hypercube centered on the inherited values.
We perturb $M$ circuit angles and $K$ biases or weights about their inherited values $({\vec\theta_{U,\ell}^\star},{\vec\theta_{p,\ell}^\star})$. We sample all components of the circuit perturbation $\vec\delta$ and the classical perturbation ${\vec\nu}$ independently and uniformly in $[-r,r]$.
We denote the inherited state by $\sigma_\ell=\rho({\vec\theta_{U,\ell}^\star},{\vec\theta_{p,\ell}^\star})$, and write $\Var_{\vec\delta,{\vec\nu}}$ for the variance over this sampling.

For a step that starts at $\beta>0$, the variance bound comes from a single rotation at the output of the circuit, so we give this rotation its own coordinate.
We single out one of the sampled rotations at the output of the circuit. Let $G$ be its Pauli generator. Write $\vec\delta=(t,{\bar{\vec\delta}})$, where $t$ perturbs this rotation and ${\bar{\vec\delta}}$ contains the other $M-1$ perturbations. For a gate $R_G(\alpha)=e^{-i\alpha G/2}$, the corresponding coordinate of ${\vec\theta_U}$ is $\alpha/2$. Thus $R_G(\alpha^\star+2t)=e^{-itG}R_G(\alpha^\star)$. We assume that the perturbed circuit takes the form
\begin{align}
U({\vec\theta_{U,\ell}^\star}+\vec\delta)
&=e^{-itG}\widetilde U({\bar{\vec\delta}}),\qquad
\widetilde U(0)=U({\vec\theta_{U,\ell}^\star}).
\label{eq:thermal-local-chart}
\end{align}
Each remaining perturbation $\delta_j$ occurs in a single gate $e^{-i\delta_j P_j}$. Each $P_j$ is a Pauli string. Fixed gates may occur between rotations.
The IQP+1q circuit in Eq.~\eqref{eq:unitary} has this form. Its last layer consists of the rotations $R_Z(\gamma_i)$ in Eq.~\eqref{eqn:single_q_layers}, so we can take $G=Z_i$ for any qubit $i$. The remaining gates are single-qubit Pauli rotations, $Z_iZ_j$ rotations, and fixed Hadamard gates.

All bounds below are controlled by the part of the Hamiltonian that anticommutes with $G$,
\begin{align}
H_-&=\frac{H-GHG}{2}.
\label{eq:thermal-anticommuting-part}
\end{align}
Since $G$ is Hermitian and unitary, conjugating a state $\omega$ by $G$ changes its energy by $\Tr(G\omega GH)-\Tr(\omega H)=-2\Tr(\omega H_-)$.
We call $-\Tr(\omega H_-)$ the \emph{contrast} of the state $\omega$ with respect to the output rotation.
The contrast of the Gibbs state, $-\Tr(\rho_\beta H_-)$, is therefore half the energy cost of conjugating $\rho_\beta$ by $G$.
It is nonnegative for every $\beta>0$, as Eq.~\eqref{eq:thermal-spectral-pairs} below shows.

\subsection{Summary of the results and proof strategy}\label{app:warmstart-summary}
\noindent
This section collects the results of this appendix, including the main theorem and  two supporting results, which are rigorously proven in Appendix~\ref{app:warmstart-proofs}.

\paragraph*{Main result.}
Theorem~\ref{th:thermal-formal} below is the formal version of Theorem~\ref{th:thermal-warm-start-informal}.
For a cooling step that starts at a finite temperature, $\beta>0$, it gives a lower bound on the variance of the free energy at the new inverse temperature $\beta'$, taken over the hypercube of half-width $r$ around the inherited parameters.
It also gives an upper bound on the trace distance between the inherited state and the new Gibbs state, which grows at most linearly with the step $\beta'-\beta$.

The variance bound has some physical intuition.
By Eq.~\eqref{eq:thermal-angle-curvature} below, the contrast of a state is proportional to the curvature of its energy along the output angle.
A Gibbs state with positive contrast thus sits at a point where the free energy curves upward along this angle.
The theorem shows that most of this curvature survives two imperfections,
that the inherited state is only $\epsilon_\ell$-close to the Gibbs state, and that all other parameters are perturbed at the same time.

\begin{theorem}[Variance and distance after a cooling step]
\label{th:thermal-formal}
Let $\beta'>\beta>0$ and sample the perturbations as above. Suppose the inherited state $\sigma_\ell=\rho({\vec\theta_{U,\ell}^\star},{\vec\theta_{p,\ell}^\star})$ satisfies $\|\sigma_\ell-\rho_\beta\|_1\leq\epsilon_\ell$. Let $s$ satisfy
\begin{align}
0<s\leq-\Tr(\rho_\beta H_-),\qquad
a:=s-\|H\|_\infty\epsilon_\ell>0.
\label{eq:thermal-signal}
\end{align}
For $0<\xi<1$ and $0<r\leq\pi/4$, suppose
\begin{align}
\frac{r^2}{3}\left[(M-1)(a+\|H\|_\infty)+\frac{K\|H\|_\infty}{4}\right]\leq\xi a.
\label{eq:thermal-formal-radius}
\end{align}
Then,
\begin{align}
\Var_{\vec\delta,{\vec\nu}}[F_{\beta'}({\vec\theta_{U,\ell}^\star}+\vec\delta,{\vec\theta_{p,\ell}^\star}+{\vec\nu})]
&\geq\frac{16(1-\xi)^2a^2r^4}{45}\left(1-\frac{4r^2}{7}\right).
\label{eq:thermal-formal-variance-polynomial}
\end{align}
The inherited state also satisfies
\begin{align}
\|\sigma_\ell-\rho_{\beta'}\|_1
&\leq\epsilon_\ell+(\beta'-\beta)\|H\|_\infty.
\label{eq:thermal-formal-trace}
\end{align}
In particular, if $0<\eta<1$ and
\begin{align}
\beta'-\beta&\leq\frac{\eta a}{\|H\|_\infty^2},
\label{eq:thermal-formal-step}
\end{align}
then $\|\sigma_\ell-\rho_{\beta'}\|_1\leq\epsilon_\ell+\eta a/\|H\|_\infty$. 
\end{theorem}

Theorem~\ref{th:thermal-formal} presents a general, Hamiltonian-independent warm-starting guarantee; it applies to any circuit of the form in Eq.~\eqref{eq:thermal-local-chart} acting on the FVSBN ensemble.

The variance bound in Eq.~\eqref{eq:thermal-formal-variance-polynomial} scales as $a^2r^4$. Also,
since $a\leq\|H\|_\infty$, the radius condition in Eq.~\eqref{eq:thermal-formal-radius} allows a half-width with $r^2\in\Theta\big(a/[(M+K)\|H\|_\infty]\big)$.
The variance is thus at worst inverse-polynomial in $N$ whenever $M$, $K$, $\|H\|_\infty$, and $1/a$ grow at most polynomially with $N$.
The parameters $\xi$ and $\eta$ are free.
The parameter $\xi$ sets the fraction of the contrast $a$ that the perturbations are allowed to remove.
The parameter $\eta$ sets how much of the margin $a/\|H\|_\infty$ the cooling step is allowed to use.
The distance bound in Eq.~\eqref{eq:thermal-formal-trace} holds for any step.
Under the step condition in Eq.~\eqref{eq:thermal-formal-step}, the inherited state stays within a distance $s/\|H\|_\infty$ of the new Gibbs state, which is the same threshold that Eq.~\eqref{eq:thermal-signal} imposes on $\epsilon_\ell$.
The theorem is conditional on the assumption that the training at $\beta$ reached a state $\epsilon_\ell$-close to the Gibbs state. It also gives sufficient conditions on $r$ and $\beta'-\beta$.

\paragraph*{Supporting results.}
\begin{itemize}
    \item \emph{Explicit conditions for the Hamiltonian in Eq.~\eqref{eq:Hamiltonian}.}
    Theorem~\ref{th:thermal-formal} leaves the contrast bound $s$ unspecified.
    Lemma~\ref{lem:thermal-sk} evaluates it for the Hamiltonian in Eq.~\eqref{eq:Hamiltonian} and an output rotation $G=Z_i$.
    In this case $H_-=hX_i$, so the contrast is $-h\Tr(\rho_\beta X_i)$, the magnitude of the transverse-field energy of qubit $i$.
    It is positive for $h\neq0$ because the Gibbs state is partially polarized in the direction of the transverse field.
    The lemma bounds it from below by $s=h^2\tanh(\beta\|H\|_\infty)/\|H\|_\infty$ without computing $\Tr(\rho_\beta X_i)$.
    Substituting this value into Theorem~\ref{th:thermal-formal} makes the conditions of Theorem~\ref{th:thermal-warm-start-informal} explicit.
    The inherited error must satisfy $\epsilon_\ell\in\mathcal{O}(\|H\|_\infty^{-2})$, a step $\beta'-\beta\in\mathcal{O}(\|H\|_\infty^{-3})$ suffices, and an inverse-polynomial radius gives an inverse-polynomial variance.
    \item \emph{The first step from infinite temperature.}
    Theorem~\ref{th:thermal-formal} requires $\beta>0$.
    At $\beta=0$ the inherited state is maximally mixed and is invariant under every rotation, so its contrast vanishes.
    Theorem~\ref{th:thermal-infinite-temperature} treats this case with a different mechanism.
    Perturbing the first bias of the FVSBN changes the entropy of the first bit, and this change alone gives $\Var[F_{\beta_1}]\geq r^4/[720\,\beta_1^2\cosh^4(r/2)]$, a bound which is independent of the system size and of the circuit.
\end{itemize}

\paragraph*{Proof strategy for Theorem~\ref{th:thermal-formal}.}
\begin{enumerate}
    \item \emph{Reduction to one angle.}
    By the law of total variance, the variance over all perturbations is at least the variance over the output angle $t$ of the free energy averaged over the other perturbations.
    Only the energy depends on $t$, and its dependence is known in closed form (Appendix~\ref{section:thermal-imports}).
    This reduces the problem to a lower bound on the contrast of the averaged state $\bar\sigma$ before the output rotation.
    \item \emph{Contrast of the inherited state.}
    The inherited state is $\epsilon_\ell$-close to the Gibbs state in trace norm, so its contrast is at least $a=s-\|H\|_\infty\epsilon_\ell$.
    \item \emph{Average over the classical perturbations.}
    The contrast is a smooth function of the FVSBN parameters with bounded second derivatives.
    Averaging over the $K$ classical perturbations therefore lowers it by at most $K\|H\|_\infty r^2/12$.
    \item \emph{Average over the circuit perturbations.}
    Averaging a Pauli rotation over its angle gives a mixture of the unrotated state and a Pauli-conjugated state.
    The unperturbed circuit thus keeps a weight of at least $1-(M-1)r^2/3$ in the average.
    The radius condition ensures that the total loss of contrast from steps 3 and 4 is at most $\xi a$.
    \item \emph{Distance to the new Gibbs state.}
    The triangle inequality reduces the distance bound to the distance between the Gibbs states at $\beta$ and $\beta'$.
    We bound this distance through their fidelity, which is a ratio of partition functions controlled by the energy variance.
\end{enumerate}
The proof of Lemma~\ref{lem:thermal-sk} adds a general inequality that bounds the contrast of a Gibbs state from below by the thermal expectation value of $[G,H]^\dagger[G,H]$.
The proof of Theorem~\ref{th:thermal-infinite-temperature} follows the logic of step 1, with the first bias in place of the output angle.

\subsection{Proofs of the warm-start results}\label{app:warmstart-proofs}

\noindent
In this section, we prove the three results summarized in Appendix~\ref{app:warmstart-summary}.
We first derive the single-angle variance bound that underlies step 1 of the proof strategy (Appendix~\ref{section:thermal-imports}).
We then prove Theorem~\ref{th:thermal-formal} (Appendix~\ref{app:warmstart-finite}), Lemma~\ref{lem:thermal-sk} (Appendix~\ref{app:warmstart-sk}), and Theorem~\ref{th:thermal-infinite-temperature} (Appendix~\ref{app:warmstart-first}).

\subsubsection{Variance along one output angle}\label{section:thermal-imports}
\noindent

We begin with the dependence of the free energy on the output angle $t$ alone.
The result of this section is the single-angle bound in Eq.~\eqref{eq:thermal-import-slice}, which holds for an arbitrary state before the output rotation.
It is used as follows in the proof of Theorem~\ref{th:thermal-formal}.
We first average the free energy over the other perturbations at fixed $t$. The variance of this average over $t$ gives a lower bound on the full variance. Only the energy in Eq.~\eqref{eq:thermal-free-energy} depends on $t$, so it suffices to study how the energy of a generic state changes under the output rotation. Let $\omega$ be the state just before $e^{-itG}$ and recall the definition of $H_-$ in Eq.~\eqref{eq:thermal-anticommuting-part}. Expanding $e^{-itG}=\1\cos t-iG\sin t$ gives
\begin{align}
\Tr(\omega e^{itG}He^{-itG})
&=\Tr(\omega H)-2\sin^2t\,\Tr(\omega H_-)
+i\sin t\cos t\,\Tr(\omega[G,H]).
\label{eq:thermal-angle-expansion}
\end{align}
At the Gibbs state, the odd term vanishes, since $\Tr(\rho_\beta[G,H])=\Tr([H,\rho_\beta]G)=0$. For a general state $\omega$, the odd term survives, but it cannot reduce the variance. For any $\omega$, the term in $\sin^2t$ is even, and the term in $\sin t\cos t$ is odd. Their covariance vanishes for $t$ uniform on $[-r,r]$. Keeping the contribution of the even term gives
\begin{align}
\Var_t\!\left[\Tr(\omega e^{itG}He^{-itG})\right]
&\geq 4{v(r)}\bigl(\Tr(\omega H_-)\bigr)^2,
\label{eq:thermal-import-slice}
\end{align}
where ${v(r)}:=\Var_t[\sin^2t]$. For $0<r\leq\pi/4$, Eqs.~(B41), (B42) and (B83) to (B85) in the proof of Theorem~3 of Ref.~\cite{puig2026warmstartscoldstates} give
\begin{align}
{v(r)}&=\frac{\cos(4r)-1}{32r^2}+\frac18\left(1+\frac{\sin(4r)}{4r}\right)\\
&\geq\frac{4r^4}{45}\left(1-\frac{4r^2}{7}\right).
\label{eq:thermal-import-moment}
\end{align}
The single-angle variance is thus of order $r^4$ times the squared contrast of $\omega$.

The contrast also has a direct interpretation as a curvature.
Differentiating the energy twice at $t=0$ gives
\begin{align}
\left.\frac{d^2}{dt^2}\Tr(\omega e^{itG}He^{-itG})\right|_{t=0}
&=-4\Tr(\omega H_-).
\label{eq:thermal-angle-curvature}
\end{align}
If $-\Tr(\rho_\beta H_-)\geq s>0$, the curvature at the Gibbs state is at least $4s$. We now bound how much of this curvature remains when we start from an approximate Gibbs state and average over the other parameters.

\subsubsection{Cooling from a finite temperature: proof of Theorem~\ref{th:thermal-formal}}\label{app:warmstart-finite}
\noindent
We now prove Theorem~\ref{th:thermal-formal}, following the five steps outlined in Appendix~\ref{app:warmstart-summary}.
Steps 1 to 4 establish the variance bound in Eq.~\eqref{eq:thermal-formal-variance-polynomial}, and step 5 establishes the distance bound in Eq.~\eqref{eq:thermal-formal-trace}.

\begin{proof}

\emph{Step 1: Reduction to one angle.}
To apply Eq.~\eqref{eq:thermal-import-slice}, we hold $t$ fixed and average over $({\bar{\vec\delta}},{\vec\nu})$. Since the perturbations are independent, the mean state before $e^{-itG}$ is
\begin{align}
\bar\sigma
&=\mathbb E_{{\bar{\vec\delta}},{\vec\nu}}\!\left[
\widetilde U({\bar{\vec\delta}})D_{{\vec\theta_{p,\ell}^\star}+{\vec\nu}}
\widetilde U({\bar{\vec\delta}})^\dagger\right]\\
&=\mathbb E_{{\bar{\vec\delta}}}\!\left[
\widetilde U({\bar{\vec\delta}})\bar D\widetilde U({\bar{\vec\delta}})^\dagger\right],
\label{eq:thermal-average-state}
\end{align}
where $\bar D=\mathbb E_{{\vec\nu}}[D_{{\vec\theta_{p,\ell}^\star}+{\vec\nu}}]$. The mean state after the rotation is $e^{-itG}\bar\sigma e^{itG}$. By linearity of the trace,
\begin{align}
\mathbb E[F_{\beta'}\mid t]
&=\Tr(\bar\sigma e^{itG}He^{-itG})-\frac{1}{\beta'}\mathbb E_{{\vec\nu}}\!\left[S(D_{{\vec\theta_{p,\ell}^\star}+{\vec\nu}})\right].
\end{align}
The mean entropy is independent of $t$. The law of total variance and Eq.~\eqref{eq:thermal-import-slice} therefore give
\begin{align}
\Var_{\vec\delta,{\vec\nu}}[F_{\beta'}]
&\geq\Var_t\!\left[\mathbb E[F_{\beta'}\mid t]\right]\label{eq:thermal-import-decomposition}\\
&=\Var_t\!\left[\Tr(\bar\sigma e^{itG}He^{-itG})\right]\\
&\geq4{v(r)}\bigl(\Tr(\bar\sigma H_-)\bigr)^2.
\label{eq:thermal-step-even-variance}
\end{align}
In the first line we drop $\mathbb E_t[\Var(F_{\beta'}\mid t)]\geq0$. This leaves the last term in the variance decomposition of Refs.~\cite{mhiri2025unifying,lerch2026iqp}, Eqs.~(B70) and (G11), respectively, with $t$ ordered last. To recover Eq.~\eqref{eq:thermal-formal-variance-polynomial}, it suffices to show that
\begin{align}
-\Tr(\bar\sigma H_-)&\geq(1-\xi)a.
\label{eq:thermal-average-target}
\end{align}
Steps 2 to 4 follow the contrast from the Gibbs state to $\bar\sigma$.

\emph{Step 2: Contrast of the inherited state.}
We start from the unperturbed inherited state, whose contrast differs from that of the Gibbs state only through the training error $\epsilon_\ell$. Since $G$ is unitary, $\|H_-\|_\infty\leq(\|H\|_\infty+\|GHG\|_\infty)/2=\|H\|_\infty$. Using $\|\sigma_\ell-\rho_\beta\|_1\leq\epsilon_\ell$ and Eq.~\eqref{eq:thermal-signal}, we obtain
\begin{align}
-\Tr(\sigma_\ell H_-)
&=-\Tr(\rho_\beta H_-)-\Tr[(\sigma_\ell-\rho_\beta)H_-]\\
&\geq s-\|\sigma_\ell-\rho_\beta\|_1\|H_-\|_\infty\\
&\geq s-\epsilon_\ell\|H\|_\infty=a.
\label{eq:thermal-step-inherited-signal}
\end{align}
To prove Eq.~\eqref{eq:thermal-average-target}, we can therefore allow a total decrease of at most $\xi a$ when we average over ${\vec\nu}$ and ${\bar{\vec\delta}}$.

\emph{Step 3: Average over the classical perturbations.}
We first average over the classical perturbations while keeping $U_\ell=U({\vec\theta_{U,\ell}^\star})$ fixed. Write ${\vec\theta_p}={\vec\theta_{p,\ell}^\star}+{\vec\nu}$ and let
\begin{align}
f({\vec\nu})
&=-\Tr(U_\ell D_{{\vec\theta_p}}U_\ell^\dagger H_-)\\
&=-\sum_z p_{{\vec\theta_p}}(z)\bra{z}U_\ell^\dagger H_-U_\ell\ket{z}.
\end{align}
We have $f(0)=-\Tr(\sigma_\ell H_-)\geq a$ by Eq.~\eqref{eq:thermal-step-inherited-signal}. Adding and subtracting $f(0)$ gives
\begin{align}
-\Tr(U_\ell\bar D U_\ell^\dagger H_-)
&=\mathbb E_{{\vec\nu}}[f({\vec\nu})]\\
&=f(0)+\bigl(\mathbb E_{{\vec\nu}}[f({\vec\nu})]-f(0)\bigr)\\
&\geq f(0)-\left|\mathbb E_{{\vec\nu}}[f({\vec\nu})]-f(0)\right|\\
&\geq a-\left|\mathbb E_{{\vec\nu}}[f({\vec\nu})]-f(0)\right|\label{eq:thermal-step-classical-mean}\\
&\geq a-\frac{r^2}{6}\sum_{j=1}^K\max_{{\vec\nu}}
|\partial_{{\nu_j}}^2 f({\vec\nu})|.
\label{eq:thermal-import-mean}
\end{align}
The last inequality follows from Proposition~7, Eq.~(G15), of Ref.~\cite{lerch2026iqp}, which bounds the shift of the mean of a function under uniform sampling on a hypercube in terms of its second derivatives. The maximum is over all ${\vec\nu}\in[-r,r]^K$.

It remains to bound the second derivatives of $f$, which requires the second derivatives of the FVSBN probabilities.
Suppose ${\nu_j}$ perturbs a bias or weight in row $i$ of the FVSBN. We factor the probability of a bitstring $z$ as
\begin{align}
p_{{\vec\theta_p}}(z)&=p_{{\vec\theta_p}}(z_{<i})\,p_{{\vec\theta_p}}(z_i\mid z_{<i})\,p_{{\vec\theta_p}}(z_{>i}\mid z_{<i},z_i).
\end{align}
At fixed $z$, only the middle factor depends on ${\nu_j}$. In Eq.~\eqref{eq:thermal-step-fvsbn}, the coefficient of ${\nu_j}$ in the argument of $g$ is $1$ for a bias and $z_k$ for a weight $W_{ik}$. Since $z_k\in\{0,1\}$ and $|g''|=|g(1-g)(1-2g)|\leq1/4$, we have
\begin{align}
\left|\partial_{{\nu_j}}^2p_{{\vec\theta_p}}(z_i\mid z_{<i})\right|&\leq\frac14,\qquad z_i\in\{0,1\}.
\end{align}
For each $z_{<i}$ and $z_i$, the sum of $p_{{\vec\theta_p}}(z_{>i}\mid z_{<i},z_i)$ over $z_{>i}$ is one. Summing over these bits first gives
\begin{align}
|\partial_{{\nu_j}}^2f({\vec\nu})|
&\leq\|H\|_\infty\sum_z\left|\partial_{{\nu_j}}^2p_{{\vec\theta_p}}(z)\right|\\
&=\|H\|_\infty\mathbb E_{z_{<i}}\!\left[\sum_{z_i=0}^1
\left|\partial_{{\nu_j}}^2p_{{\vec\theta_p}}(z_i\mid z_{<i})\right|\right]\\
&\leq\frac{\|H\|_\infty}{2}.
\end{align}
The first line uses $|\bra{z}U_\ell^\dagger H_-U_\ell\ket{z}|\leq\|H_-\|_\infty\leq\|H\|_\infty$. Here each of the two values of $z_i$ contributes at most $1/4$. Substituting into Eq.~\eqref{eq:thermal-import-mean} gives
\begin{align}
-\Tr(U_\ell\bar D U_\ell^\dagger H_-)
&\geq a-\frac{r^2}{6}\sum_{j=1}^K\frac{\|H\|_\infty}{2}\\
&=a-\frac{K\|H\|_\infty r^2}{12}.
\label{eq:thermal-step-classical-contrast}
\end{align}
The classical perturbations therefore lower the contrast by at most $K\|H\|_\infty r^2/12$.

\emph{Step 4: Average over the circuit perturbations.}
We now average over ${\bar{\vec\delta}}$ in Eq.~\eqref{eq:thermal-average-state}. To use Eq.~\eqref{eq:thermal-step-classical-contrast}, we need the weight of $U_\ell\bar D U_\ell^\dagger$ in this average. For a single rotation, expand $e^{-i\delta_jP_j}=\1\cos\delta_j-iP_j\sin\delta_j$. The term proportional to $\sin\delta_j\cos\delta_j$ averages to zero. Thus, for any state $\omega$,
\begin{align}
\mathbb E_{\delta_j}\!\left[e^{-i\delta_jP_j}\omega e^{i\delta_jP_j}\right]
&=k_+\omega+(1-k_+)P_j\omega P_j,
\end{align}
where
\begin{align}
k_+&=\mathbb E_{\delta_j}[\cos^2\delta_j]
=\frac12\left(1+\frac{\sin(2r)}{2r}\right).
\end{align}
The same average appears in Eqs.~(B21) to (B23) in the proof of Theorem~3 of Ref.~\cite{puig2026warmstartscoldstates}. By independence, we average each rotation in circuit order and leave the fixed gates in place, as in Eq.~(B30) of that proof. The term $k_+\omega$ leaves the state unchanged. Taking this term at all $M-1$ rotations gives the circuit $\widetilde U(0)=U_\ell$ with weight $K_+=k_+^{M-1}$. Thus
\begin{align}
\bar\sigma&=K_+U_\ell\bar D U_\ell^\dagger+(1-K_+)\tau.
\end{align}
Here $\tau$ is the normalized mixture of the remaining unitary conjugations of $\bar D$. For $M=1$, $K_+=1$ and the second term vanishes. Since $1-k_+=\mathbb E_{\delta_j}[\sin^2\delta_j]\leq\mathbb E_{\delta_j}[\delta_j^2]=r^2/3$, we recover the bound in Eqs.~(B63) to (B66) of Ref.~\cite{puig2026warmstartscoldstates},
\begin{align}
1-K_+&\leq(M-1)(1-k_+)
\leq\frac{(M-1)r^2}{3}.\label{eq:thermal-import-branch}
\end{align}
We can now bound the contribution of each term in $\bar\sigma$. For the first term, we use Eq.~\eqref{eq:thermal-step-classical-contrast} and $K_+\leq1$. For the second, we use $|\Tr(\tau H_-)|\leq\|H\|_\infty$. This gives
\begin{align}
-K_+\Tr(U_\ell\bar D U_\ell^\dagger H_-)
&\geq K_+a-\frac{K\|H\|_\infty r^2}{12},\\
-(1-K_+)\Tr(\tau H_-)
&\geq -(1-K_+)\|H\|_\infty.
\end{align}
Adding the two inequalities and collecting the terms proportional to $1-K_+$, we obtain
{\small
\begin{align}
-\Tr(\bar\sigma H_-)
&\geq K_+a-(1{-}K_+)\|H\|_\infty-\frac{Kr^2\|H\|_\infty}{12}\label{eq:thermal-step-combined-contrast}\\
&=a-(1{-}K_+)(a{+}\|H\|_\infty)-\frac{Kr^2\|H\|_\infty}{12}.\label{eq:thermal-step-contrast-rearranged}
\end{align}}
The two subtracted terms bound the decreases due to the circuit and classical perturbations, respectively. Substituting Eq.~\eqref{eq:thermal-import-branch} and using the radius condition in Eq.~\eqref{eq:thermal-formal-radius} gives
{\small
\begin{align}
-\Tr(\bar\sigma H_-)
&\geq a-\frac{r^2}{3}\left[(M{-}1)(a{+}\|H\|_\infty)+\tfrac{K\|H\|_\infty}{4}\right]\\
&\geq(1-\xi)a>0.\label{eq:thermal-step-patch-signal}
\end{align}}
This proves Eq.~\eqref{eq:thermal-average-target}. Since $(1-\xi)a>0$, we can square the bound and substitute it into Eq.~\eqref{eq:thermal-step-even-variance}. Using Eq.~\eqref{eq:thermal-import-moment} gives
\begin{align}
\Var_{\vec\delta,{\vec\nu}}[F_{\beta'}]
&\geq4(1-\xi)^2a^2{v(r)}\label{eq:thermal-step-variance-final}\\
&\geq\frac{16(1-\xi)^2a^2r^4}{45}\left(1-\frac{4r^2}{7}\right).
\end{align}
This is the variance bound in Eq.~\eqref{eq:thermal-formal-variance-polynomial}.

\emph{Step 5: Distance to the new Gibbs state.}
The variance bound holds for any $\beta'>\beta$. To see how the step size affects the error at $\beta'$, we apply the triangle inequality,
\begin{align}
\|\sigma_\ell-\rho_{\beta'}\|_1
&\leq\|\sigma_\ell-\rho_\beta\|_1+\|\rho_\beta-\rho_{\beta'}\|_1\\
&\leq\epsilon_\ell+\|\rho_\beta-\rho_{\beta'}\|_1.
\end{align}
It remains to bound the distance between two Gibbs states of the same Hamiltonian. The following estimate holds for all $\beta'\geq\beta\geq0$. In the energy eigenbasis $H\ket{j}=E_j\ket{j}$, the two Gibbs states have eigenvalues $p_j=e^{-\beta E_j}/{Z_\beta}$ and $p'_j=e^{-\beta' E_j}/{Z_{\beta'}}$. The root fidelity ${\mathcal F_{\rm root}}=\sqrt{\mathcal F_1(\rho_\beta,\rho_{\beta'})}$ from Eq.~\eqref{eq:F1} satisfies
\begin{align}
{\mathcal F_{\rm root}}
&=\sum_j\sqrt{p_jp'_j}\\
&=\frac{{Z_{(\beta+\beta')/2}}}{\sqrt{{Z_\beta}{Z_{\beta'}}}}.\label{eq:thermal-step-root-fidelity}
\end{align}
Factoring each probability difference and applying the Cauchy-Schwarz inequality gives
\begin{align}
\|\rho_\beta-\rho_{\beta'}\|_1
&=\sum_j|p_j-p'_j|\\
&=\sum_j\left|\sqrt{p_j}-\sqrt{p'_j}\right|
\left(\sqrt{p_j}+\sqrt{p'_j}\right)\\
&\leq\sqrt{(2-2{\mathcal F_{\rm root}})(2+2{\mathcal F_{\rm root}})}\\
&=2\sqrt{1-{\mathcal F_{\rm root}}^2}.
\end{align}
It remains to lower-bound ${\mathcal F_{\rm root}}$. Differentiating $f_Z(u)=\log {Z_u}$ gives
\begin{align}
f_Z'(u)&=-\Tr(\rho_u H),\\
f_Z''(u)&=\Tr(\rho_u H^2)-\Tr(\rho_u H)^2\leq\|H\|_\infty^2.
\end{align}
Thus $f_Z(u)-u^2\|H\|_\infty^2/2$ is concave. Applying its midpoint inequality to Eq.~\eqref{eq:thermal-step-root-fidelity} yields
\begin{align}
-\log {\mathcal F_{\rm root}}
&=\frac{f_{Z_\beta}+f_{Z_{\beta'}}}{2}-f_Z\!\left(\frac{\beta+\beta'}{2}\right)\\
&\leq\frac{\|H\|_\infty^2}{2}
\left[\frac{\beta^2+(\beta')^2}{2}-\left(\frac{\beta+\beta'}{2}\right)^2\right]\\
&=\frac{\|H\|_\infty^2(\beta'-\beta)^2}{8}.\label{eq:thermal-step-fidelity-bound}
\end{align}
Substituting this bound and using $1-e^{-x}\leq x$ for $x\geq0$ gives
\begin{align}
\|\rho_\beta-\rho_{\beta'}\|_1
&\leq2\sqrt{1-e^{-\|H\|_\infty^2(\beta'-\beta)^2/4}}\\
&\leq(\beta'-\beta)\|H\|_\infty.\label{eq:thermal-step-trace}
\end{align}
Adding the inherited error and applying Eq.~\eqref{eq:thermal-formal-step}, we obtain
\begin{align}
\|\sigma_\ell-\rho_{\beta'}\|_1
&\leq\epsilon_\ell+(\beta'-\beta)\|H\|_\infty\\
&\leq\epsilon_\ell+\frac{\eta a}{\|H\|_\infty}\label{eq:thermal-step-center-error}\\
&=(1-\eta)\epsilon_\ell+\eta\frac{s}{\|H\|_\infty}
<\frac{s}{\|H\|_\infty}.
\end{align}
The last inequality uses $\epsilon_\ell<s/\|H\|_\infty$ from Eq.~\eqref{eq:thermal-signal}.
The first line is the distance bound in Eq.~\eqref{eq:thermal-formal-trace}, and the second line is its form under the step condition. The last line shows that the inherited state then lies within the threshold $s/\|H\|_\infty$ of the new Gibbs state.
\end{proof}

The fidelity bound in Eq.~\eqref{eq:thermal-step-fidelity-bound} can also be read as a criterion on the step size for a target fidelity between consecutive Gibbs states.
For $0<\varepsilon<1$, Eq.~\eqref{eq:thermal-step-fidelity-bound} also gives ${\mathcal F_{\rm root}}(\rho_\beta,\rho_{\beta'})\geq1-\varepsilon^2$ whenever $\|H\|_\infty^2(\beta'-\beta)^2\leq-8\log(1-\varepsilon^2)$.

\subsubsection{Application to the random Ising Hamiltonian: proof of Lemma~\ref{lem:thermal-sk}}\label{app:warmstart-sk}
\noindent
Theorem~\ref{th:thermal-formal} is stated in terms of a lower bound $s$ on the contrast of the Gibbs state.
We now evaluate this bound for the Hamiltonian in Eq.~\eqref{eq:Hamiltonian} and an output $Z$ rotation, which makes every condition of the theorem explicit.
The result is the following lemma.
\begin{lemma}[Warm-start guarantee for the sparse quantum SK Hamiltonian]
\label{lem:thermal-sk}
Let $\beta'>\beta>0$ and consider the Hamiltonian in Eq.~\eqref{eq:Hamiltonian} with $h\neq0$. Sample the perturbations as in Theorem~\ref{th:thermal-formal}, including an output $Z$ rotation in Eq.~\eqref{eqn:single_q_layers}. Suppose that
\begin{align}
\|\sigma_\ell-\rho_\beta\|_1&\leq\epsilon_\ell\leq\frac{h^2\tanh(\beta\|H\|_\infty)}{2\|H\|_\infty^2}.
\label{eq:thermal-sk-error}
\end{align}
Set $a=h^2\tanh(\beta\|H\|_\infty)/\|H\|_\infty-\epsilon_\ell\|H\|_\infty$. For any radius satisfying
\begin{align}
0<r^2&\leq\min\!\left\{\frac{\pi^2}{16},\frac{3a}{2\|H\|_\infty(2M+K/4)}\right\},
\label{eq:thermal-sk-radius}
\end{align}
the free energy at $\beta'$ satisfies
\begin{align}
\Var_{\vec\delta,{\vec\nu}}[F_{\beta'}]&\geq\frac{4a^2r^4}{45}\left(1-\frac{4r^2}{7}\right).
\label{eq:thermal-sk-variance}
\end{align}
If the cooling step also satisfies
\begin{align}
0<\beta'-\beta&\leq\frac{h^2\tanh(\beta\|H\|_\infty)}{4\|H\|_\infty^3},
\label{eq:thermal-sk-step}
\end{align}
then the inherited state obeys
\begin{align}
\|\sigma_\ell-\rho_{\beta'}\|_1&\leq\epsilon_\ell+(\beta'-\beta)\|H\|_\infty\leq\epsilon_\ell+\frac{a}{2\|H\|_\infty}.
\label{eq:thermal-sk-trace}
\end{align}
\end{lemma}
\begin{proof}
The proof has two parts. We first derive the lower bound on the contrast, and then verify the conditions of Theorem~\ref{th:thermal-formal} with $\xi=\eta=1/2$.
To apply Theorem~\ref{th:thermal-formal}, we first bound $-\Tr(\rho_\beta H_-)$ for the sampled output rotation with generator $G=Z_i$. Since $Z_i$ commutes with every term of $H$ except $hX_i$, we have $H_-=hX_i$ and $[Z_i,H]=2ihY_i$. Hence
\begin{align}
[Z_i,H]^\dagger[Z_i,H]&=4h^2\1.
\label{eq:thermal-Z-commutator}
\end{align}
It follows that $Q_\beta(G)=\Tr(\rho_\beta[G,H]^\dagger[G,H])$ equals $4h^2$ for $G=Z_i$. We use this identity to bound $-\Tr(\rho_\beta H_-)$ without computing $\Tr(\rho_\beta X_i)$.

To do so, we relate the contrast to $Q_\beta(G)$ through their spectral representations. In the energy eigenbasis of Eq.~\eqref{eq:thermal-step-root-fidelity}, let $G_{jk}=\bra{j}G\ket{k}$. Since $G$ is unitary and Hermitian, $\sum_k|G_{jk}|^2=1$ and $|G_{jk}|^2=|G_{kj}|^2$. Pairing $(j,k)$ with $(k,j)$ gives
\begin{align}
-\Tr(\rho_\beta H_-)
&=\frac12\Tr[\rho_\beta(GHG-H)]\\
&=\frac12\sum_{j,k}p_j(E_k-E_j)|G_{jk}|^2\\
&=\frac12\sum_{E_j<E_k}(p_j-p_k)(E_k-E_j)|G_{jk}|^2.\label{eq:thermal-spectral-pairs}
\end{align}
We expand $Q_\beta(G)$ over the same pairs of energies as in Eq.~\eqref{eq:thermal-spectral-pairs}. Since $\bra{k}[G,H]\ket{j}=(E_j-E_k)G_{kj}$, we have
\begin{align}
Q_\beta(G)&=\sum_{j,k}p_j(E_k-E_j)^2|G_{jk}|^2\\
&=\sum_{E_j<E_k}(p_j+p_k)(E_k-E_j)^2|G_{jk}|^2.
\label{eq:thermal-squared-commutator}
\end{align}
To compare Eqs.~\eqref{eq:thermal-spectral-pairs} and \eqref{eq:thermal-squared-commutator}, fix a pair with energy difference ${\Delta_{jk}}=E_k-E_j>0$. Its Boltzmann weights satisfy
\begin{align}
\frac{p_j-p_k}{p_j+p_k}
&=\frac{1-e^{-\beta{\Delta_{jk}}}}{1+e^{-\beta{\Delta_{jk}}}}
=\tanh(\beta{\Delta_{jk}}/2)\\
&\geq\frac{{\Delta_{jk}}}{2\|H\|_\infty}\tanh(\beta\|H\|_\infty).
\end{align}
The inequality follows from concavity of $\tanh$ on $[0,\beta\|H\|_\infty]$, since $\tanh(0)=0$ and ${\Delta_{jk}}\leq 2\|H\|_\infty$. Multiplying by $(p_j+p_k){\Delta_{jk}}|G_{jk}|^2/2$ and summing over the pairs yields
\begin{align}
-\Tr(\rho_\beta H_-)
&\geq\frac{\tanh(\beta\|H\|_\infty)}{4\|H\|_\infty}Q_\beta(G).
\label{eq:thermal-response-B}
\end{align}
Substituting $Q_\beta(Z_i)=4h^2$ into Eq.~\eqref{eq:thermal-response-B} gives
\begin{align}
-\Tr(\rho_\beta H_-)&\geq\frac{h^2\tanh(\beta\|H\|_\infty)}{\|H\|_\infty}.
\label{eq:thermal-sk-s}
\end{align}
This completes the first part of the proof. For the second part, we check the three conditions of Theorem~\ref{th:thermal-formal} in turn.
We take the right-hand side of Eq.~\eqref{eq:thermal-sk-s} for $s$ in Eq.~\eqref{eq:thermal-signal}. By Eq.~\eqref{eq:thermal-sk-error}, the inherited error reduces this bound by at most half. Thus
\begin{align}
a&=\frac{h^2\tanh(\beta\|H\|_\infty)}{\|H\|_\infty}-\epsilon_\ell\|H\|_\infty
\geq\frac{h^2\tanh(\beta\|H\|_\infty)}{2\|H\|_\infty}>0.
\label{eq:thermal-sk-a}
\end{align}
We check the radius condition in Eq.~\eqref{eq:thermal-formal-radius} with $\xi=1/2$. Since $a\leq-\Tr(\rho_\beta H_-)\leq\|H\|_\infty$, Eq.~\eqref{eq:thermal-sk-radius} implies
\begin{align}
\frac{r^2}{3}\left[(M-1)(a+\|H\|_\infty)+\frac{K\|H\|_\infty}{4}\right]
&\leq\frac{r^2\|H\|_\infty}{3}\left(2M+\frac K4\right)\leq\frac a2.
\end{align}
Substituting $\xi=1/2$ into Eq.~\eqref{eq:thermal-formal-variance-polynomial} gives Eq.~\eqref{eq:thermal-sk-variance}.

For the distance bound, Eqs.~\eqref{eq:thermal-sk-step} and \eqref{eq:thermal-sk-a} give
\begin{align}
\beta'-\beta&\leq\frac{h^2\tanh(\beta\|H\|_\infty)}{4\|H\|_\infty^3}\leq\frac{a}{2\|H\|_\infty^2}.
\end{align}
This is Eq.~\eqref{eq:thermal-formal-step} with $\eta=1/2$. Substituting into Eq.~\eqref{eq:thermal-formal-trace} proves Eq.~\eqref{eq:thermal-sk-trace}.
\end{proof}

Lemma~\ref{lem:thermal-sk} contains the asymptotic statement of Theorem~\ref{th:thermal-warm-start-informal}, which we now read off.
For the scaling in Theorem~\ref{th:thermal-warm-start-informal}, take $h\neq0$ fixed and assume $\beta\|H\|_\infty$ is bounded below by a positive constant. Then $a\in\Theta(\|H\|_\infty^{-1})$ and Eq.~\eqref{eq:thermal-sk-step} permits a step of order $\|H\|_\infty^{-3}$. If $\|H\|_\infty$, $M$ and $K$ grow at most polynomially in $N$, Eq.~\eqref{eq:thermal-sk-radius} permits an inverse-polynomial radius. For such a radius, Eqs.~\eqref{eq:thermal-sk-variance} and \eqref{eq:thermal-sk-a} give
\begin{align}
\Var_{\vec\delta,{\vec\nu}}[F_{\beta'}]
&\geq\frac{h^4\tanh^2(\beta\|H\|_\infty)r^4}{45\|H\|_\infty^2}\left(1-\frac{\pi^2}{28}\right)
\in\Omega\!\left(\frac{1}{\mathrm{poly}(N)}\right).
\end{align}
These polynomial bounds hold for the IQP+1q ansatz. The circuit has $kN/2$ two-qubit angles and four single-qubit angles per qubit, so $M\leq(k/2+4)N$. The FVSBN has $N$ biases and $N(N-1)/2$ weights, so $K\leq N(N+1)/2$. The Hamiltonian satisfies $\|H\|_\infty\leq\sum_{\langle ij\rangle}|J_{ij}|+|h|N$.
The requirement on the inherited error in Eq.~\eqref{eq:thermal-sk-error} is $\epsilon_\ell\in\mathcal{O}(\|H\|_\infty^{-2})$.

\subsubsection{The first cooling step: proof of Theorem~\ref{th:thermal-infinite-temperature}}\label{app:warmstart-first}
\noindent
Theorem~\ref{th:thermal-formal} does not cover the first step, which starts from the maximally mixed state.
At $\beta_0=0$, the state $\rho_0=\1/2^N$ is invariant under every circuit rotation, so $-\Tr(\rho_0 H_-)=0$ and we cannot choose $s>0$. The variance must then come from the entropy term of the free energy, which depends on the classical parameters only. Perturbing the first bias of the FVSBN changes the probabilities of the first bit and hence its entropy. We use the loss $\mathcal L_\beta=\beta F_\beta=\beta\Tr(\rho H)-S(\rho)$, which remains finite as $\beta\to0$.
The result is the following theorem.

\begin{theorem}[Variance for the first step from infinite temperature]
\label{th:thermal-infinite-temperature}
Suppose the inherited FVSBN distribution is uniform on $\{0,1\}^N$. Sample the perturbations independently and uniformly in $[-r,r]$, including the perturbation of the first bias ${b_1}$. For any $\beta_1>0$ and $r>0$,
\begin{align}
\beta_1^2\Var\!\left[F_{\beta_1}\right]=\Var\!\left[\mathcal L_{\beta_1}\right]&\geq\frac{r^4}{720\cosh^4(r/2)}.\label{eq:thermal-first-variance}
\end{align}
The inherited state satisfies $\|\rho_0-\rho_{\beta_1}\|_1\leq\beta_1\|H\|_\infty$.
\end{theorem}
\begin{proof}
The proof follows the logic of step 1 in the proof of Theorem~\ref{th:thermal-formal}, with the bias ${b_1}$ in place of the output angle. We condition on one coordinate, isolate the part of the loss that is even in it, and bound the variance of that part.
Let $t$ now denote the perturbation of ${b_1}$. At the inherited parameters, $p_{{\vec\theta_p}}({z_1}=1)=1/2$, so ${b_1}=0$ by Eq.~\eqref{eq:thermal-step-fvsbn}. After perturbing the bias, write $q(t)=p_{{\vec\theta_p}}({z_1}=1)=g(t)$. Only the first factor in $p_{{\vec\theta_p}}(z)=p_{{\vec\theta_p}}({z_1})p_{{\vec\theta_p}}({z_{>1}}\mid {z_1})$ depends on $t$.

Using Eq.~\eqref{eq:thermal-free-energy} with the perturbed circuit $U$ and classical parameters ${\vec\theta_p}$, we have
\begin{align}
\mathcal L_{\beta_1}
&=\sum_z p_{{\vec\theta_p}}(z)\left[\beta_1\bra{z}U^\dagger H U\ket{z}+\log p_{{\vec\theta_p}}(z)\right].
\end{align}
We split the logarithm into $\log p_{{\vec\theta_p}}({z_1})+\log p_{{\vec\theta_p}}({z_{>1}}\mid {z_1})$. The first term contributes the negative binary entropy
\begin{align}
b(t)&=q(t)\log q(t)+(1-q(t))\log(1-q(t)).
\end{align}
For each value of ${z_1}$, average the remaining terms over the other perturbations and over ${z_{>1}}$ drawn from $p_{{\vec\theta_p}}(\cdot\mid {z_1})$. This gives a constant independent of $t$,
\begin{align}
c_{{z_1}}&=\mathbb E\!\left[\beta_1\bra{z}U^\dagger H U\ket{z}
+\log p_{{\vec\theta_p}}({z_{>1}}\mid {z_1})\,\big|\, {z_1}\right].
\end{align}
Averaging over ${z_1}$ now gives
\begin{align}
\mathbb E[\mathcal L_{\beta_1}\mid t]
&=b(t)+(1-q(t))c_0+q(t)c_1.
\end{align}
Since $q(-t)=1-q(t)$, $b(t)$ is even and $q(t)-1/2$ is odd. Their covariance vanishes under uniform sampling on $[-r,r]$. Applying the law of total variance as in Eq.~\eqref{eq:thermal-import-decomposition} gives
\begin{align}
\Var\bigl[\mathcal L_{\beta_1}\bigr]
&\geq\Var_t\!\left[\mathbb E[\mathcal L_{\beta_1}\mid t]\right]\\
&=\Var_t[b(t)]+(c_1-c_0)^2\Var_t[q(t)]\\
&\geq\Var_t[b(t)].\label{eq:thermal-first-even}
\end{align}
It remains to bound the variance of the binary entropy from below.
To compare the variation of $b(t)$ with that of $t^2$, let $t'$ be an independent copy of $t$. Then
\begin{align}
\Var_t[b(t)]
&=\frac12\mathbb E_{t,t'}[(b(t)-b(t'))^2].
\label{eq:thermal-first-copy}
\end{align}
For $0\leq t\leq r$, we use $\log(q(t)/(1-q(t)))=t$ to obtain
\begin{align}
b'(t)&=t g'(t)=\frac{t}{4\cosh^2(t/2)}
\geq\frac{t}{4\cosh^2(r/2)}.
\end{align}
We use $b(t)=b(|t|)$ to integrate this bound between $|t|$ and $|t'|$. This gives
\begin{align}
|b(t)-b(t')|&=\left|\int_{|t'|}^{|t|} b'(u)\,du\right|\\
&\geq\frac{|t^2-(t')^2|}{8\cosh^2(r/2)}.
\end{align}
Substituting into Eq.~\eqref{eq:thermal-first-copy} gives
\begin{align}
\Var_t[b(t)]
&\geq\frac{\mathbb E_{t,t'}[(t^2-(t')^2)^2]}{128\cosh^4(r/2)}\\
&=\frac{\Var_t[t^2]}{64\cosh^4(r/2)}\\
&=\frac{r^4/5-(r^2/3)^2}{64\cosh^4(r/2)}
=\frac{r^4}{720\cosh^4(r/2)}.
\label{eq:thermal-first-entropy}
\end{align}
Substituting Eq.~\eqref{eq:thermal-first-entropy} into Eq.~\eqref{eq:thermal-first-even} and using $\mathcal L_{\beta_1}=\beta_1 F_{\beta_1}$ proves Eq.~\eqref{eq:thermal-first-variance}.

For the distance bound, we use the estimate from step 5 of the proof of Theorem~\ref{th:thermal-formal}.
At the inherited parameters, $U D_{{\vec\theta_p}}U^\dagger=U(\1/2^N)U^\dagger=\rho_0$. The derivation of Eq.~\eqref{eq:thermal-step-trace} also holds at $\beta=0$. Taking $\beta'=\beta_1$ gives the claimed trace-norm bound.
\end{proof}

Theorem~\ref{th:thermal-infinite-temperature} completes the analysis of the cooling schedule.
The first step has a variance bound that does not depend on the system size, and Theorem~\ref{th:thermal-formal} covers every later step.
In both cases, the warm start places the training in a region where the free energy is not exponentially flat.
These results do not show that the training converges from the warm start.
A lower bound on the variance only excludes a flat landscape near the initialization.
Moreover, Theorem~\ref{th:thermal-formal} applies at a given step only if the training at the previous temperature reached a state within $s/\|H\|_\infty$ of the Gibbs state.

\section{IQP+1q ansatz applied to the Ising model in 1D and 2D}
\label{app:clean_ising}
\noindent
In this appendix, we use the IQP+1q ansatz to prepare approximate thermal states in the one and two dimensional transverse field Ising models.
The Hamiltonian is 
\begin{align}
    H \ = \ -\sum_{\langle ij\rangle} Z_i Z_j \ - \ h\sum_{i} X_i \ .
\label{eq:tfim_clean}
\end{align}
The IQP ansatz is restricted to only have $R_{ZZ}$ gates connecting sites that are connected on the lattice.
For a one-dimensional ring this leads to a two-qubit depth-2 brickwork circuit while in two dimension it is depth-4.

The symmetries of the Hamiltonian leave the Gibbs state invariant.
For the 1D and 2D Ising models there are symmetries under global spin flips $X^{\otimes N}$ and lattice translations.\footnote{There are also reflection and rotation symmetries not considered here.}
For the random Ising model studied in the main text, we show in Appendix~\ref{app:spin_flip_sym} that the spin-flip symmetry emerges through training.
For the 1D and 2D Ising models considered here, we find the ansatz is more performant if the symmetries are encoded at the level of the circuit ensemble.
This could be implemented by restricting the IQP+1q circuit and the classical probability distribution to only parameterize symmetric states.
We find that this performs poorly.
Instead, we symmetrize the circuit ensemble by applying a random symmetry transformation to the (non-symmetric) density matrix,
\begin{align}
    \rho_{\text{sym}} \ = \ \frac{1}{|G|}\sum_{g\in G} g\,\rho\,g^{\dagger} \ .
\label{eq:rho_sym}
\end{align}
The unsymmetrized density matrix $\rho$ is the IQP+1q ansatz given in Eq.~\eqref{eq:ansatz}.
The symmetry transformation $g$ is drawn from the group $G$ consisting of all lattice translations composed with $X^{\otimes N}$.
The group contains $|G|=2N$ elements and by construction $[\rho_{\text{sym}},g]=0\  \forall \ g$. 
These symmetry operations require no additional two-qubit gates as translations can be implemented by running the same circuit with its parameters and input bitstring translated, and $X^{\otimes N}$ is just a layer of $X$ gates.
The energy is unchanged, $\text{Tr}(\rho H) = \text{Tr}(\rho_{\text{sym}} H)$, but the entropy can increase,
\begin{align}
    S(\rho_{\text{sym}}) \ = \ S(\rho) + \Delta S \ , \quad 0 \ \le \ \Delta S \ \le \ \log (2N) \ .
\label{eq:deltaS}
\end{align}
Any entropy gained decreases the free energy and increases the quality of the ansatz.

The symmetry transformations are drawn from a uniform random distribution which has entropy $\log{2N}$, the maximum of $\Delta S$.
This is achieved if all $2N$ states generated by $g\rho g^{\dagger}$ are orthogonal and are thus completely distinguishable.
The opposite extreme is if $\rho$ is already symmetric, $\rho=\rho_{\text{sym}}$, and therefore no entropy is gained by symmetrization.
In general, $\Delta S$ is the Holevo information between the symmetry transformed density matrices~\cite{Hol73}.
Unlike $S(\rho)$, the Holevo information can not be efficiently computed from the distribution $p_z$ as the ensemble is in general no longer orthogonal. 
Instead we bound it below by looking at small patches of spins where we can exactly compute the density matrix.
Tracing out spins does not increase the Holevo information, and it follows that
\begin{align}
    \Delta S \ \ge \ \Delta S_R \ = \ S\Big[\frac{1}{|G|}\sum_{g\in G}(g\rho g^{\dagger})_R\Big] - \frac{1}{|G|}\sum_{g\in G} S\big[(g\rho g^{\dagger})_R\big] \ ,
\label{eq:patch}
\end{align}
where $\rho_R=\text{Tr}_{\bar{R}}(\rho)$ is the reduced density matrix on a patch of spins $R$, with $\bar{R}$ its complement.
For our ansatz, $\rho_R$ can be computed exactly from an initial computational basis state $|z\rangle$ with a cost that grows as $4^{|R|}$.
This does not depend on $N$, because the IQP two-qubit gates commute and those that do not act on $R$ cancel when taking the partial trace.
Averaging over the symmetry elements increases the scaling of the computation cost to $N 4^{|R|}$.
The free energy of the symmetrized state then satisfies
\begin{align}
    F(\rho_{\text{sym}}) \ \le \ \text{Tr}(\rho H) - \frac{1}{\beta}\Big[S(\rho) + \Delta S_R\Big] \ .
\label{eq:F_sym}
\end{align}

We choose to optimize the original unsymmetrized ansatz using the exact free energy estimator.
Then, we symmetrize the optimized circuit ensemble through Eq.~\eqref{eq:rho_sym} and check if the free energy has been decreased using Eq.~\eqref{eq:F_sym} with a patch size of $|R|=8$.
We found that this performs nearly as well as using Eq.~\eqref{eq:F_sym} throughout the training process, but with a much smaller compute overhead.

\begin{figure*}
    \centering
    \includegraphics[width=\linewidth]{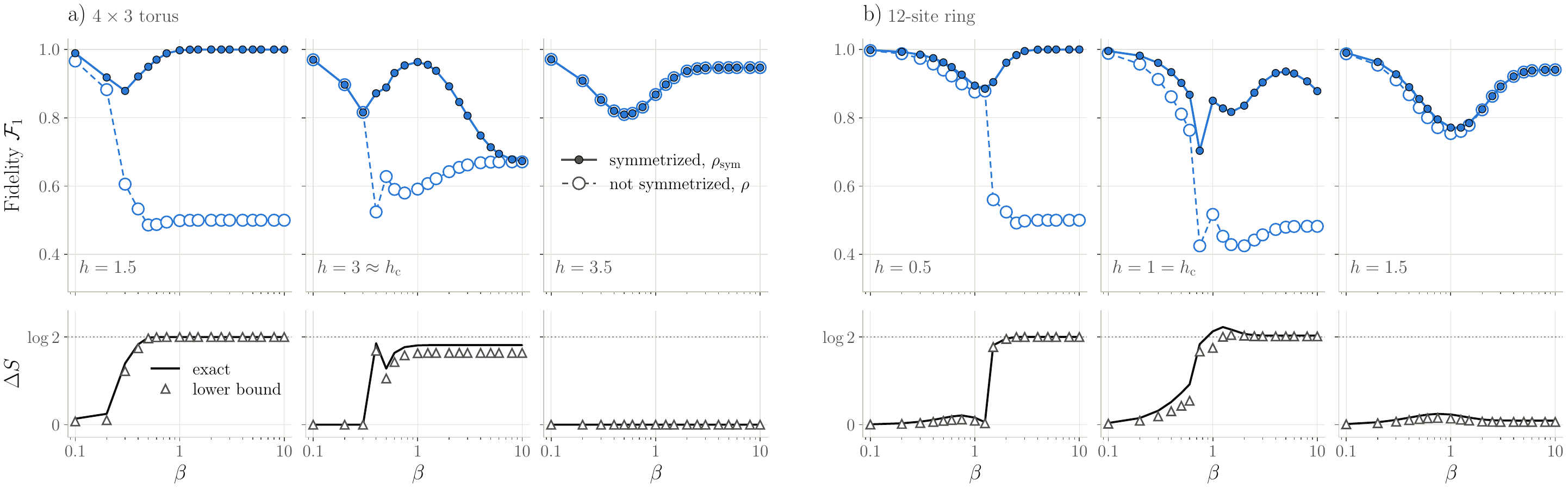}
    \caption{Fidelity of the optimized ansatz with the Gibbs state of the 1D and 2D Ising models.
    a) A $4\times3$ torus at three transverse fields.
    Upper panels: fidelity ${\cal F}_1$ with the Gibbs state against inverse temperature, for the symmetrized state $\rho_{\text{sym}}$ in Eq.~\eqref{eq:rho_sym} (filled circles) and for the optimized state $\rho$ (open circles).
    Lower panels: entropy gain $\Delta S$ from the symmetrization, exact (line) and the lower bound $\Delta S_R$ in Eq.~\eqref{eq:patch} from a patch of $|R|=8$ spins (triangles).
    b) The same for a $12$-site ring.}
    \label{fig:clean_ising}
\end{figure*}

Figure~\ref{fig:clean_ising} shows results for $N=12$ on a 1D ring and a 2D torus with three transverse field strengths, $h<h_c$, $h\approx h_c$ (the zero-temperature quantum critical point) and $h>h_c$.
The infinite-size critical points are $h_c=1$ in 1D and $h_c =3.04\ldots$~\cite{Blote:2002ieo} in 2D.
The upper panels show the fidelity ${\cal F}_1$, defined in Eq.~\eqref{eq:F1}, with the exact Gibbs state, for both $\rho$ and $\rho_{\text{sym}}$.
The general trend is the same across $h$ and for 1D and 2D.
The system is disordered (paramagnetic) at high temperatures or transverse fields and the symmetries emerge in $\rho$ during training. As such, there is little improvement when using $\rho_{\text{sym}}$ over $\rho$.
Decreasing the temperature and/or transverse field gives rise to ferromagnetic correlations and the optimized state tends to incorrectly acquire a magnetization.
In this case, symmetrizing the density matrix significantly improves the fidelity.
For $h\approx h_c$ on the torus, the fidelities of $\rho$ and $\rho_{\text{sym}}$ converge at low temperatures.
This is because almost all of the Boltzmann weight is in the ground state which is a superposition of two magnetization sectors (like a GHZ state).
This long-range entanglement cannot be reproduced by the shallow IQP+1q circuits, irrespective of symmetrization. 
This behavior is observed for $h<h_c$ and large $\beta$ (not shown) in the other systems as well for the same reason.

The lower panels in Fig.~\ref{fig:clean_ising} compare the entropy bound $\Delta S_R$ to its exact value.
The numerics show that the bound is tight, except at intermediate temperature and $h\approx h_c$.
The entropy increase is mostly bounded by one bit, $\Delta S = \log{2}$, that comes from spin-flips.
Lattice translations contribute little except on the ring at $h=h_c$, where they give up to $\Delta S=0.32$. 
We emphasize that the IQP+1q circuits are extremely shallow, two-qubit gate depth 2 (ring) and 4 (torus), and could be used as a starting point for simulating finite-temperature dynamics on existing quantum hardware.
%

\section{Quantum Monte Carlo with Parallel Tempering}
\label{app:QMC_PT}
\noindent
We use PT-QMC to classically determine finite-temperature observables in the random Ising Hamiltonians defined by Eq.~\eqref{eq:Hamiltonian}.
This appendix describes the method and how the observables reported in the main text are obtained.

It is convenient to write $H=H_Z+H_X$ with $H_Z=\sum_{\langle ij\rangle }J_{ij}Z_iZ_j$ and $H_X=-h\sum_iX_i$.
In path integral Monte Carlo, the partition function is approximated by a product of $M$ imaginary-time steps of length $\Delta\tau=\beta/M$,
\begin{align}
    Z_\beta \ \simeq \ Z_M \ = \ \text{Tr}\Big[\big(e^{-\Delta\tau H_Z}\,e^{-\Delta\tau H_X}\big)^M\Big] \ .
\label{eq:trotter}
\end{align}
Inserting a complete set of computational-basis states between the factors turns the trace into a sum over transitions between classical spin configurations.
We label spin configurations $s_{i}^m=\pm1$ with $i\in[1,N]$ and $m\in[1,M]$.
The trace in the partition function enforces periodic boundary conditions along the imaginary time direction, i.e. $s_{i}^{M+1}=s_{i}^{1}$.
In this notation, 
\begin{align}
    Z_M \ & = \ C\sum_{\{s\}} \underbrace{\exp\bigg[-\Delta\tau\sum_{m=1}^{M}\sum_{\langle ij \rangle}J_{ij}\,s_{i}^{m}s_{j}^{m} \ + \ \gamma\sum_{i=1}^{N}\sum_{m=1}^{M}s_{i}^{m}s_{i}^{m+1}\bigg]}_{W(s)} \ ,
\label{eq:weight}
\end{align}
where $\gamma=-\log\left (\tanh(\Delta\tau h)\right )/2$ with $C$ an overall constant.
The outer sum is over all $2^{N\times M}$ configurations of the classical spins $\{s\}=\{{\bf s}^1,{\bf s}^2,\ldots,{\bf s}^{M}\}$.
Evaluating the quantum partition function is thus equivalent to determining the partition function of a classical Ising model on $N\times M$ spins.
The $J_{ij}$ terms couple spins within an imaginary time slice, and the transverse field couples spins on neighboring time slices.
The weight function $W(s)>0$ defines a probability distribution over classical spin configurations, and we will evaluate the partition function using Monte Carlo importance sampling.

Our Monte Carlo update draws a new configuration for the imaginary-time worldline of one spin, $(s_{i}^1,\dots,s_{i}^M)$, with all other spins held fixed.
As a function of this worldline alone, the weight in Eq.~\eqref{eq:weight} is
\begin{align}
    W(s) \ \propto \ W_i(s_i^1,\dots,s_i^M) \ = \ \prod_{m=1}^M\exp\left[\gamma\, s_i^m s_i^{m+1} + b_i^m s_i^m\right] \ = \ T^{(1)}_{s_i^1s_i^2}\,T^{(2)}_{s_i^2s_i^3}\cdots T^{(M)}_{s_i^M s_i^1} \ ,
\end{align}
where the proportionality factor does not depend on the worldline of spin $i$, and $b_i^m = -\Delta\tau\sum_{j\in\text{n.n.}(i)}J_{ij}\,s_j^m$ is the effective field that the frozen neighbors of spin $i$ induces on $s_i^m$.
We have defined a $2\times2$ transfer matrix for every time slice,
\begin{align}
    T^{(m)} \ = \ \begin{pmatrix}
        e^{\gamma+b_i^m} & e^{-\gamma+b_i^m} \\
        e^{-\gamma-b_i^m} & e^{\gamma-b_i^m}
    \end{pmatrix} \ ,
\end{align}
whose rows and columns are labeled by $s_i^m=\pm1$ and $s_i^{m+1}=\pm1$, respectively.
The probability of a worldline configuration, $P_i=W_i/\text{Tr}\big(T^{(1)}\cdots T^{(M)}\big)$, is a product of conditional probabilities,
\begin{align}
    P_i(s_i^1,\ldots, s_i^M) \ = \ P_i(s_i^1)\,P_i(s_i^2|s_i^1)\,P_i(s_i^3|s_i^2, s_i^1)\ldots \ .
\end{align}
Each of them follows from the transfer matrices, because a sum over the spins that have not yet been drawn is a matrix product,
\begin{align}
    P_i(s_i^1) \ \propto \ \big[T^{(1)}\cdots T^{(M)}\big]_{s_i^1s_i^1} \ , \quad
    P_i(s_i^{m+1}|s_i^{m},\ldots,s_i^1) \ \propto \ T^{(m)}_{s_i^{m}s_i^{m+1}}\,\big[T^{(m+1)}\cdots T^{(M)}\big]_{s_i^{m+1}s_i^1} \ .
\end{align}
This allows an entire worldline to be efficiently sampled from its exact probability distribution.
The full sampling procedure starts from a random spin initialization and then a complete configuration is sampled via sampling worldlines from left to right, i.e. $i=1,2,\ldots$.

At low temperatures, the configurations of a spin glass are confined to valleys separated by large free-energy barriers, and local updates at a fixed temperature do not move between them.
This is addressed by parallel tempering~\cite{Hukushima_1996}, in which $N_\beta$ copies of the system are simulated simultaneously at the inverse temperatures $\beta_1<\beta_2<\dots<\beta_{N_\beta}$.
First, a sweep of worldline updates is applied to every copy.
Then the configurations $s$ at $\beta_\ell$ and $s'$ at $\beta_{\ell+1}$ of two neighboring temperatures are exchanged with probability,
\begin{align}
    \text{Pr}(s \leftrightarrow s') \ & = \ \min\left (1,\frac{W_\ell(s')W_{\ell+1}(s)}{W_\ell(s)W_{\ell+1}(s')}\right )\ ,
\label{eq:swap}
\end{align}
where $\ell$ is a subscript that has been added to $W$ to label the temperature that $\Delta\tau$ and $\gamma$ are evaluated at.
This probability ensures that every copy remains distributed according to the Gibbs state at its own temperature.
Exchanges are attempted after every sweep, in the alternating pattern $(\beta_1,\beta_2),(\beta_3,\beta_4),\dots$ followed by $(\beta_2,\beta_3),(\beta_4,\beta_5),\dots$.
In this way a configuration that is trapped in a valley at low temperature can diffuse to high temperature, where it de-correlates rapidly, and return to low temperature in a different valley.
In addition, each update flips every spin in a copy with probability $1/2$ to reproduce the $Z_2$ symmetry of the Hamiltonian.
\begin{figure}
    \centering
    \includegraphics[width=0.8\linewidth]{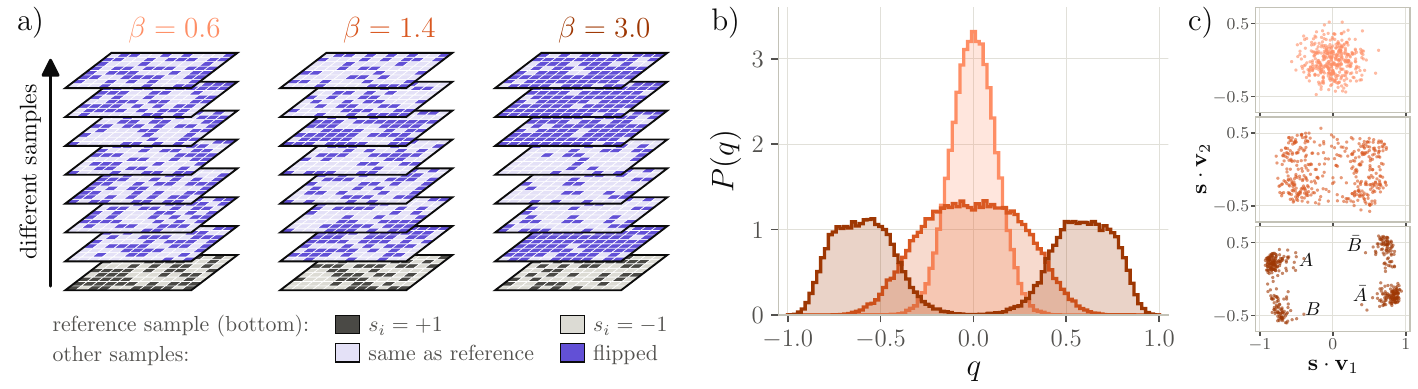}
    \caption{A reproduction of Fig.~\ref{fig:bitstrings} using $z$-basis samples drawn from 400 imaginary time slices of PT-QMC at $\beta=0.6,1.4,3.0$.}
    \label{fig:PT_QMC_samples}
\end{figure}

The main text reports the spin-glass susceptibility,
\begin{align}
    \chi_{\text{SG}} \ = \ \frac{1}{N} \,\mathbb{E} \left [  \sum_{i,j}\langle Z_i Z_j\rangle^2\right ] \ ,
\end{align}
where $\mathbb{E}$ represents an average over disorder instances, and we have used that $\langle Z_i\rangle=0$ in the Gibbs state by the $Z_2$ symmetry of the Hamiltonian.
The configuration on each imaginary-time slice is a sample of the Gibbs state in the computational basis, up to Trotter error, and thus $z$-basis samples can be easily generated.
To emphasize this, Fig.~\ref{fig:PT_QMC_samples} repeats the analysis of Fig.~\ref{fig:bitstrings} using 400 $z$-basis samples generated from PT-QMC.
Compared to the Helios-1 data, the Gibbs state in Fig.~\ref{fig:PT_QMC_samples}b) has no separate peak near $|q|\approx0.8$.
Nevertheless, the same four clusters emerge in the PCA analysis of Fig.~\ref{fig:PT_QMC_samples}c).
Sampling in another basis, such as the $x$ basis, is not possible in PT-QMC and is one area where a quantum computer could potentially add utility.
Note that sampling in the glassy phase using either a classical or quantum computer is expected to be hard in the asymptotic limit for any stable algorithm~\cite{alaoui2022sampling, alaoui_2025_sampling, huang2024hardness,naghdi2026almost}.

Efficient $z$-basis sampling allows $\langle Z_iZ_j\rangle$ to be estimated by averaging over the $M$ slices of a configuration $s$, via $\hat{C}_{ij}=\frac{1}{M}\sum_{m}s_i^m s_j^m$.
Squaring this estimate would bias $\chi_{\text{SG}}$ upwards, because the statistical error of $\hat{C}_{ij}$ does not average to zero when it is squared.
To circumvent this we simulate four independent copies (replicas) of every instance, each with its own temperature ladder.
A bias-free estimate of $\langle Z_iZ_j\rangle^2$ is obtained by averaging the products $\hat{C}_{ij}\widetilde{C}_{ij}$ over all pairs of distinct replicas, where the tilde denotes a different replica.

As discussed in Sec.~\ref{sec:qsim}, it is expected that $\chi_{\text{SG}}\propto N^{1/3}$~\cite{Takahashi2010,Aspelmeier2016} at the critical inverse temperature $\beta_c$.
We define a finite-difference version of the scaling exponent in Eq.~\eqref{eq:size_exponent}, $x(\beta)$, using two system sizes $N_1<N_2$
\begin{align}
    x(\beta) \ = \ \frac{\log\big[\chi_{\text{SG}}(N_2,\beta)/\chi_{\text{SG}}(N_1,\beta)\big]}{\log(N_2/N_1)} \ .
\label{eq:exponent}
\end{align}
The exponent increases from $0$ in a high temperature paramagnet towards $1$ in a low temperature QSG.
The critical inverse temperature is estimated as the value of $\beta$ at which $x=1/3$, interpolating $x$ linearly in $\beta$ between the two closest temperatures.
Its uncertainty is the central $68\%$ range of the values obtained by repeating this analysis on bootstrap resamples of the disorder instances.
The experimental comparison in Sec.~\ref{sec:qsim} instead uses five system sizes and $x$ is determined by extracting the slope of $\log{\chi_{\text{SG}}}$ against $\log{N}$, see the inset of Fig.~\ref{fig:spin_glass_expt}b).
For $N=8$, $16$, $32$ and $48$ there are six disorder instances each, which are resampled with replacement.
For $N=96$ there is a single instance, and we assume that the relative fluctuations of $\chi_{\text{SG}}$ between instances are the same as for $N=48$.
The QSG boundary in Fig.~\ref{fig:negativity} uses $N_1=48$ and $N_2=96$ with $48$ instances each.
Its error bars come from $4{,}000$ bootstrap resamples.

In Sec.~\ref{sec:csim}, we benchmark the quality of our ansatz by comparing its free energy to the free energy computed from PT-QMC.
The free energy is $F=-\tfrac{1}{\beta}\log Z_\beta$, and the derivative of $\log Z_\beta$ with respect to $\beta$ is
\[
\frac{\partial \log Z_\beta}{\partial \beta} \ = \ \frac{1}{Z_{\beta}}\frac{\partial}{\partial \beta}\,\text{Tr}\big(e^{-\beta H}\big) \ = \ -E(\beta) \ ,
\]
where $E(\beta)=\text{Tr}(\rho_{\beta}H)$.
The free energy can thus be computed by integrating the energy over $\beta$,
\[
F \ = \ -\frac{1}{\beta}\bigg[N\log{2}\ - \ \int_0^{\beta}d\beta'\,E(\beta')\bigg] \ ,
\]
where we used the  $\beta=0$ boundary condition $Z_{\beta=0}=2^N$.
The energy is obtained as the Monte Carlo average, $E(\beta)=\langle\mathcal{E}\rangle$, of the following function of the spin configuration,
\begin{align}
    \mathcal{E}(s) \ = \ \frac{1}{M}\sum_{m=1}^{M}\sum_{\langle ij\rangle}J_{ij}\,s_i^m s_j^m
    \ - \ h\sum_{i=1}^{N}\bigg[\tanh(\Delta\tau h)+\frac{2\,n_i}{M\sinh(2\Delta\tau h)}\bigg] \ .
\label{eq:energy_estimator}
\end{align}
The first term is the contribution of the Ising couplings and the second that of the transverse field, where $n_i$ is the number of time slices at which the worldline of spin $i$ flips.

All PT-QMC computations in this work use four replicas, temperature ladders with spacing $\Delta\beta=0.1$ or $0.2$, and a number of time slices chosen such that $\Delta\tau\le0.05$ at the lowest temperature.
Each run consists of $10^4$ to $7\times10^4$ sweeps, of which the first $10$--$20\%$ are discarded for equilibration, and observables are measured every fourth sweep.
The QSG boundary of the bimodal $k=3$ model in Fig.~\ref{fig:negativity} uses a temperature ladder with $\beta\le6$, while the comparison with the quantum computer uses a temperature ladder with $\beta\le3.6$.

\section{Computing negativity in the IQP+1q ansatz}
\label{app:negativity}
\noindent
The negativity of a mixed state across a bipartition is the sum of the magnitudes of the negative eigenvalues of its partial transpose.
As described in Sec.~\ref{sec:csim}, we consider the negativity ${\cal N}_i$ between spin $i$ and the other $N-1$ spins, for which the partial transpose $\rho^{\Gamma_i}$ acts on spin $i$ only.
In general, computing ${\cal N}_i$ requires diagonalizing the $2^N\times2^N$ matrix $\rho^{\Gamma_i}$, which is infeasible beyond small system sizes.
The structure of the IQP+1q ansatz lets us circumvent this and compute ${\cal N}_i$ for large systems.

\begin{figure}
    \centering
    \includegraphics[width=0.5\linewidth]{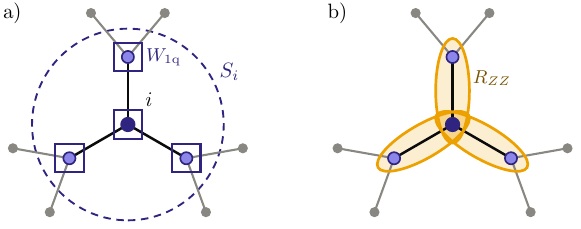}
    \caption{The star geometry for $k=3$.
    a) Spin $i$ (dark purple) and its $k$ neighbors (light purple) form the star $S_i$ (dashed circle).
    After the reduction of Eq.~\eqref{eq:rho_tilde}, only the input rotations $W_{1q}$ on the sites within the star (boxes) remain.
    b) The $k$ gates $R_{ZZ}(\phi_{ij})$ that act on spin $i$ (orange ovals), which make up $U_{\text{IQP}}^{(i)}$.}
    \label{fig:local_star}
\end{figure}
The ansatz state is
\begin{align}
    \rho \ = \ \sum_z p(z)\, V_{1q}U_{\text{IQP}}W_{1q}|z\rangle\langle z| W_{1q}^{\dagger}U_{\text{IQP}}^{\dagger}V_{1q}^{\dagger} \ ,
\end{align}
where $W_{1q}$ and $V_{1q}$ are layers of single-qubit rotations and $U_{\text{IQP}}$ is a product of commuting $R_{ZZ}$ gates on the edges of the graph.
We first transform $\rho$ into a simpler state $\tilde\rho$ with the same negativity.
The negativity is invariant under unitaries of the form $u_i\otimes u_{\bar i}$, which act on spin $i$ and on the other $N-1$ spins separately. 
The output rotations $V_{1q}$ have this form and can be dropped.
Because all $R_{ZZ}$ gates commute, we can write $U_{\text{IQP}}=U_{\text{IQP}}^{(\rm rest)}U_{\text{IQP}}^{(i)}$, where $U_{\text{IQP}}^{(i)}$ contains the $k$ gates acting on spin $i$ and $U_{\text{IQP}}^{(\rm rest)}$ contains all other gates.
$U_{\text{IQP}}^{(\rm rest)}$ can be dropped as well since it is applied last and acts only on the other $N-1$ spins.
It is convenient to define $S_i=\{i,\text{n.n.}(i)\}$ as the star formed by spin $i$ and its $k$ neighbors.
The single-qubit rotations $W_{1q}$ acting on spins outside $S_i$ commute with $U_{\text{IQP}}^{(i)}$, and can be moved to the end of the circuit and removed.
Denoting the input rotations supported on the star qubits by $W_{1q}^{(S_i)}$, we obtain
\begin{align}
    \tilde{\rho} \ = \ \sum_z p(z)\, U_{\text{IQP}}^{(i)}W_{1q}^{(S_i)}|z\rangle\langle z| W_{1q}^{(S_i)\dagger}U_{\text{IQP}}^{(i)\dagger} \ .
    \label{eq:rho_tilde}
\end{align}
By construction, ${\cal N}_i(\rho) = {\cal N}_i(\tilde{\rho})$.
The region $S_i$ and the relevant gates for computing the negativity are illustrated in Fig.~\ref{fig:local_star} for $k=3$.

Next, we split each bitstring as $|z\rangle=|z_{S}\rangle|y\rangle$, where $z_{S}$ are the $k+1$ bits on the star and $y$ are the remaining $N-k-1$ bits.
Writing $p(z_{S},y)=p(y)\,p(z_{S}|y)$, Eq.~\eqref{eq:rho_tilde} becomes
\begin{align}
    \tilde{\rho} \ &= \ \sum_{y}p(y)\underbrace{\left( \sum_{z_{S}} p(z_{S}|y)\, U_{\text{IQP}}^{(i)}W_{1q}^{(S_i)}|z_{S}\rangle\langle z_{S}| W_{1q}^{(S_i)\dagger}U_{\text{IQP}}^{(i)\dagger} \right)}_{\sigma(y)}\otimes|y\rangle \langle y| \ ,
    \label{eq:blocks}
\end{align}
where each $\sigma(y)$ is a density matrix on the star conditioned on the external bitstring $|y\rangle$.
It is clear from Eq.~\eqref{eq:blocks} that $\tilde{\rho}$ is block diagonal in the computational basis where the bits of $y$ are ordered first, i.e.,
\begin{align}
    \tilde{\rho} \ = \
    \begin{pmatrix}
    p(0\cdots00)\,\sigma(0\cdots00) & & & & \\
    & p(0\cdots01)\,\sigma(0\cdots01) & & & \\
    & & p(0\cdots10)\,\sigma(0\cdots10) & & \\
    & & & p(0\cdots11)\,\sigma(0\cdots11) & \\
    & & & & \ddots
    \end{pmatrix} \ .
\end{align}
Each block contains the $2^{k+1}$-dimensional $\sigma(y)$.
The partial transpose acts on spin $i$ and therefore only acts within each block.
It follows that $\tilde\rho^{\Gamma_i}$ has the same eigenvalues as $p(y)\,\sigma(y)^{\Gamma_i}$, and
\begin{align}
    {\cal N}_i \ = \ \sum_{y} p(y)\,{\cal N}[\sigma(y)] \ ,
    \qquad
    {\cal N}[\sigma] \ = \ -\sum_{\lambda<0}\lambda \ ,
    \label{eq:red_neg}
\end{align}
where $\lambda$ runs over the eigenvalues of $\sigma(y)^{\Gamma_i}$.

Equation~\eqref{eq:red_neg} is exact, but it contains $2^{N-k-1}$ terms. 
We get an unbiased estimator by sampling the FVSBN using the following procedure:
\begin{enumerate}
    \item Draw a bitstring $z$ from the FVSBN and only keep $y$. This is a sample from $p(y)$.
    \item Evaluate the FVSBN probability $p(z_{S},y)$ for each of the $2^{k+1}$ states $z_S$, and then normalize to obtain $p(z_{S}|y)$.
    \item Construct the exact $\sigma(y)$, take its partial transpose on spin $i$, and sum the magnitudes of its negative eigenvalues to obtain ${\cal N}[\sigma(y)]$.
    \item Repeat steps 1--3 for $M$ samples giving the estimator ${\cal N}_i\approx M^{-1}\sum_{m=1}^{M}{\cal N}[\sigma(y_m)]$ where $y_m$ is the $m$th sampled bitstring on $y$.
\end{enumerate}

In Sec.~\ref{sec:csim}, we reported that no negativity is detected if, for every spin and every sample, all eigenvalues of $\sigma(y)^{\Gamma_i}$ are greater than $-10^{-12}$.
The finite sample statistics place a limit on our ability to detect negativity.
In the next paragraph we show that no detected negativity gives the bound,
\begin{align}
  E_{{\cal N}_1} \ &= \ \frac{1}{NS}\sum_{s=1}^S\sum_{i=1}^N \log_2\left(1+2{\cal N}_{s,i}\right) \ < \  \ \log_2\left(1+\frac{\log 20}{SM}\right)
  \label{eq:neg_bound}
\end{align}
with $95\%$ confidence, where $S$ is the number of disorder instances and ${\cal N}_{s,i}$ is the negativity of spin $i$ in instance $s$.
Putting in the $S=6$ and $M=16{,}384$ used throughout Fig.~\ref{fig:negativity}a) gives $E_{{\cal N}_1}<4.4\times 10^{-5}$ bits.
At $h=0.3$, we increased the number of samples to $M=262{,}144$ at the three temperatures just above the boundary in Fig.~\ref{fig:negativity}b).
This increased our sensitivity to $E_{{\cal N}_1}<2.7\times10^{-6}$.
These bounds are likely loose, since they assume that every block $\sigma(y)$ with a negative eigenvalue has the largest possible single-spin negativity of $1/2$.
Nevertheless, a small negativity could be present in the region of Fig.~\ref{fig:negativity} labelled ``No negativity''.
The sudden death of negativity at finite temperature has been observed numerically in quantum spin models in Ref.~\cite{Cavalcanti:2008kzj,Sherman:2015bjw,Wang:2024fbt}, see also Refs.~\cite{Yu:2009gdl,Klco:2021biu}.

We now derive Eq.~\eqref{eq:neg_bound}.
Define $Q_s$ as the probability that a single sample from disorder instance $s$ gives an eigenvalue below $-10^{-12}$ for at least one spin.
The samples are independent, so the probability that no such eigenvalue is found is
\begin{align}
    P_0 \ = \ \prod_{s=1}^S\left(1-Q_s\right)^{M} \ \le \ e^{-SM\bar Q} \ ,
    \label{eq:p_miss}
\end{align}
where $\bar Q=\sum_s Q_s/S$ and we used $1-x\le e^{-x}$.
Any $\bar Q\ge\log(20)/(SM)$ gives $P_0\le0.05$, so detecting no negativity gives
\begin{align}
    \bar Q \ < \ \frac{\log 20}{SM} \quad \text{with $95\%$ confidence.}
    \label{eq:qbarbound}
\end{align}
The negativity of a single spin is at most $1/2$ and Eq.~\eqref{eq:red_neg} gives ${\cal N}_{s,i}\le Q_s/2$.
The negativity averaged over spins and disorder instances $\bar{\cal N}=\sum_{s,i}{\cal N}_{s,i}/(SN)$ therefore satisfies $\bar{\cal N}\le\bar Q/2$.
Since the logarithm is concave, this bounds the log-negativity,
\begin{align}
    E_{{\cal N}_1} \ \le \ \log_2\left(1+2\bar{\cal N}\right) \ \le \ \log_2\left(1+\bar Q\right) \ ,
\end{align}
and inserting Eq.~\eqref{eq:qbarbound} gives Eq.~\eqref{eq:neg_bound}.

\section{Entanglement regions at low temperatures and weak transverse fields}
\label{app:perturbative_negativity}
\noindent
Here, we compute an approximate boundary $h_*(\beta)$ in the $(h,1/\beta)$ plane, that separates thermal states possessing single-spin negativity from those that possibly do not. 
There is a competition between the transverse field, which induces quantum fluctuations and negativity, and thermal fluctuations which destroy the negativity. 
To make analytical progress we focus on the regime where $h$ is small, so perturbation theory applies. 
The quantum fluctuations and the threshold temperature where negativity vanishes are also small, so we focus on the regime where both $h$ and $1/\beta$ are small.
Obtaining an analytic expression for this boundary requires making additional assumptions and approximations. The precise statement is given in Lemma \ref{lemma: NPT boundary} below.

To understand the motivation behind this, recall that for a given subsystem $A$ (in our case defined by a subset of qubit indices), the negativity of a state $\rho$ with respect to the implied bipartition is defined as $\mathcal{N}_{A}(\rho) = (\|\rho^{\Gamma_{A}}\|_1-1)/2$,
where $\rho^{\Gamma_{A}}$ is the partial transpose with respect to subsystem $A$ and $\|\cdot\|_1$ is the trace norm. For every separable state the negativity is zero. If it is strictly positive, or equivalently, if the partial transpose has negative eigenvalues, the state is entangled \cite{Vidal:2002zz}: 
\[
    \text{partial transpose }\rho^{\Gamma_A} \text{ has a negative eigenvalue} \Longrightarrow \rho \text{ is entangled}.
\]
Ideally we would like to know the parameter regimes of $h$ and $\beta$ where the thermal state becomes separable. As this is hard to do in general, we use the negativity of the thermal state to gain some information. The boundary $h_*(\beta)$ in the $(h,1/\beta)$ plane where the partial transpose with respect to a single qubit gains a negative eigenvalue separates thermal states possessing single-spin negativity from those that possibly do not and therefore yields a way of bounding separable regions.
\begin{lemma}
    Let $H = H_0 + h V$ be a Hamiltonian as in Eq.~\eqref{eq:Hamiltonian}, where the couplings $J_{ij}\in \{-\frac{1}{\sqrt{k}}, \frac{1}{\sqrt{k}}\}$ form a finite $k$-regular connected graph with $k\geq3$.
    Fix some qubit $a$. Let the couplings $J_{ij}$ be locally unfrustrated around it, i.e., there exists a ground state spin configuration $g$ that satisfies $J_{ij}(-1)^{g_i+g_j} = -\frac{1}{\sqrt{k}}$ for all couplings $J_{ij}\neq 0$ that touch $a$ or any of its nearest neighbors. 
    Here, $g_i$ is the $i$th bit of $g$.
    Let $\rho_{[2]}$ be the second-order expansion of the thermal state in $h$ (see Appendix \ref{app:perturbation}). Let $h$ and $\beta$ respect $\beta\sqrt{k}\gg1$ and $h\, e^{\beta \sqrt{k}} = \mathcal{O}(1)$. Then the partial transpose of $\rho_{[2]}$ with respect to qubit $a$ has negative eigenvalues, if $h>h_*(\beta)$ with
    \begin{align}
        h_*(\beta) \, = \, 2 k^{1/4}\sqrt{k-1} \; e^{-\beta \sqrt{k}} \; + \mathcal{O}(e^{-2\beta\sqrt{k}})\ .
    \end{align}
\label{lemma: NPT boundary}
\end{lemma}
Before we continue with the proof note that, for fixed $k$, random $k$-regular graphs are locally tree-like in the limit $N\to\infty$ \cite{mckay2004short}. 
Consequently, with probability approaching one, there exists a spin configuration that satisfies the Lemma requirement, $J_{ij}(-1)^{g_i+g_j} = -\frac{1}{\sqrt{k}}$. 
However, our assumption additionally requires that such a configuration can be chosen to be a ground state of $H_0$ which would hold for a graph that is globally a tree but does not follow from local tree-likeness alone.
Throughout this appendix, we take $h\to-h$ in Eq.~\eqref{eq:Hamiltonian} which can be achieved by the unitary transformation $H\to Z^{\otimes N}HZ^{\otimes N}$, and leaves the negativity unchanged.

\begin{proof}
    We want to find negative eigenvalues of the partial transpose $\rho_{[2]}^{\Gamma_a}$ with respect to a single spin $a$. $\rho_{[2]}$ is $\rho_\beta(h)$ expanded to second order in $h$ of the Hamiltonian Eq.~\eqref{eq:Hamiltonian} around $h=0$, i.e., $\rho_\beta(h) = \rho_{[2]} + \mathcal{O}(h^3)$. 
    As we show in Appendix~\ref{app:perturbation}, $\rho_{[2]}$ is given by 
    \begin{align}
        \rho_{[2]} \ = \  &\rho_\beta(0) - h \beta \, \sum_{z\in\{0,1\}^N}\sum_{i=1}^N \mathcal{L}(p_z, p_{z^{(i)}}) \; \ketbra{z}{z^{(i)}} 
        \label{eq: first order pertubation}
        \\
        &+\  h^2 \beta^2 \Bigl[\sum_{z\in\{0,1\}^N} \sum_{i,j=1}^N \; \mathcal{K}\bigl(p_z, p_{z^{(i)}}, p_{z^{(ij)}}\bigr) \; \ketbra{z}{z^{(ij)}} - \rho_\beta( 0)\, \sum_{z\in\{0,1\}^N} \sum_{i=1}^N \mathcal{K}\bigl(p_z, p_{z^{(i)}}, p_z\bigr)\Bigr].
        \label{eq: second order pertubation}
    \end{align} 
    Here $\ket{z}$ is a computational basis state and $p_z = e^{-\beta E_z}/Z_0$ are the Boltzmann weights of the thermal state at $h=0$, such that $\rho_\beta(0) = \sum_z p_z\ketbra{z}{z}$, where $E_z = \sum_{\langle ij \rangle} J_{ij}(-1)^{z_i+z_j}$ and $Z_0 = \sum_z e^{-\beta E_z}$. By $z^{(i)}$ (or $z^{(ij)}$) we denote that the $i^{th}$ (or the $i^{th}$ and $j^{th}$) bit of $z$ are flipped. We have defined,
    \begin{align}
        \mathcal{L}(a, b) &=
        \begin{cases}
            a &\text{if } a=b
            \\
            \frac{b-a}{\log b - \log a} &\text{else}
        \end{cases}
        \\
        \mathcal{K}(a, b, c) &= \int_0^1 du \int_0^u dv \; a^{1-u}\, b^{u-v} \, c^{v}.
    \end{align}
    Since $\rho_\beta(0)$ is diagonal, it does not change under partial transpose. 
    For the first order of the expansion, note that $\mathcal{L}(b, c) = \mathcal{L}(c, b)$. Let the partial transpose act on qubit $i=a$. 
    Then for all $z$, the sum $\mathcal{L}(p_z, p_{z^{(i)}}) \; \ketbra{z}{z^{(i)}} + \mathcal{L}(p_{z^{(i)}}, p_z) \; \ketbra{z^{(i)}}{z}$ is invariant under the partial transpose with respect to $a$. For $i\neq a$, the partial transpose does not affect the terms. Therefore, the first order of the perturbed state is invariant under the partial transpose as well. Hence, the difference between the second order expansion and its partial transpose, $D_a := \rho_{[2]}^{\Gamma_a} - \rho_{[2]}$, only depends on the second order terms with two bitflips:
    \begin{align}
        D_a = \beta^2 h^2 \Bigl[\sum_{z} \sum_{ij} \; \mathcal{K}\bigl(p_z, p_{z^{(i)}}, p_{z^{(ij)}}\bigr) \; \ketbra{z}{z^{(ij)}}^{\Gamma_a} - \sum_{z} \sum_{ij} \; \mathcal{K}\bigl(p_z, p_{z^{(i)}}, p_{z^{(ij)}}\bigr) \; \ketbra{z}{z^{(ij)}}\Bigl]\ .
        \label{eq: D_a intermediate}
    \end{align}
    In this sum all terms stay unchanged under partial transpose except for those with bitflips on qubits $a$ and $j\neq a$. So the only non-zero matrix elements in Eq.~\eqref{eq: D_a intermediate} are $(D_a)_{z,z^{(aj)}} = \bra{z}(D_a)\ket{z^{(aj)}}$ for $j\neq a$. The partial transpose of qubit $a$ maps $\ketbra{z}{z^{(aj)}} = \ketbra{z}{z^{(ja)}}$ to $\ketbra{z^{(a)}}{z^{(j)}} = \ketbra{z^{(a)}}{(z^{(a)})^{(aj)}}$ and vice versa, so we obtain
    \begin{align}
    (D_a)_{z, z^{(aj)}}
    &= h^2 \beta^2\bigl[ \mathcal{K}\bigl(p_{z^{(a)}}, p_{z}, p_{z^{(j)}}\bigr) + \mathcal{K}\bigl(p_{z^{(a)}}, p_{z^{(aj)}}, p_{z^{(j)}}\bigr) - \mathcal{K}\bigl(p_{z}, p_{z^{(a)}}, p_{z^{(aj)}}\bigr) - \mathcal{K}\bigl(p_{z}, p_{z^{(j)}}, p_{z^{(aj)}}\bigr)\bigr]\ .
    \label{eq: D_a matrix elements}
\end{align}
These matrix elements are zero whenever $J_{aj}=0$, in other words, only the interacting sites contribute which are the nearest neighbors $\text{n.n.}(a)$ of $a$. To see this, recall that $E_z = \sum_{\langle il \rangle} J_{il} (-1)^{z_i + z_l}$. A small calculation shows that $E_z + E_{z^{(aj)}} - E_{z^{(a)}} - E_{z^{(j)}} = 4 J_{aj} (-1)^{z_a+z_j}$. Therefore, if $J_{aj}=0$, we have $E_z + E_{z^{(aj)}} = E_{z^{(a)}} + E_{z^{(j)}}$ and equivalently $p_z p_{z^{(aj)}} = p_{z^{(a)}} p_{z^{(j)}}$. Now, by substituting $p_{z^{(aj)}} = p_{z^{(a)}} p_{z^{(j)}}/p_z$ in the sum of Eq.~\eqref{eq: D_a matrix elements} and using the integral expression of $\mathcal{K}$ one finds that $(D_a)_{z, z^{(aj)}} = 0$. To summarize, we have 
\begin{align}
    \rho_{[2]}^{\Gamma_a} = \rho_{[2]} + D_a
    \label{eq: partial_transpose} \;\;\;\;\;\; \text{ with } \;\;\;\;\;\; D_a = \sum_z \sum_{j\in \text{n.n.}(a)} (D_a)_{z, z^{(aj)}} \ketbra{z}{z^{(aj)}}.   
\end{align}
Next, we will restrict the partial transpose to a subspace $\mathcal{H}_a$. This is justified, because if the restricted operator has a negative eigenvalue, then also the full operator's eigenvalue is negative. Therefore, the resulting threshold $h_*(\beta)$ holds as stated, but might give a more conservative boundary than we would obtain considering the whole space. 

We want to choose a subspace spanned by relevant states with high probabilities. For low temperatures and small $h$, the ground states of $H_0$ carry most of the probability in the Gibbs state. Recall that due to the assumption of local unfrustration there exists a ground state $\ket{g}$ that satisfies all the couplings in the neighborhood of $a$, i.e., $J_{ij}(-1)^{g_i+g_j} = -\frac{1}{\sqrt{k}}$ holds whenever $i\in\{a\}\cup \text{n.n.}(a)$ or $j\in\{a\}\cup \text{n.n.}(a)$.
We saw that the relevant matrix elements that change under partial transpose are those connecting a bit flip of qubit $a$ and one of its neighboring bits. Therefore, we will consider the subspace spanned by these states and $\ket{g}$. Since we assume a $k$-regular graph, this forms the $(k+2)$-dimensional subspace
\begin{align}
     \mathcal{H}_a = \text{span}\Bigl\{\ket{g}, \ket{g^{(a)}}, \ket{g^{(j_1)}}, ..., \ket{g^{(j_k)}}\Bigr\}\ .
\end{align}
To derive the restriction of the partial transpose, we first derive the matrix elements of $D_a$ on this subspace. From Eq.~\eqref{eq: partial_transpose}, we know that the only non-zero contributions are those connecting $g^{(a)}$ and the neighboring bitflips $g^{(j_l)}$. We first derive the relevant probabilities for these matrix elements:
In the considered region around $a$ each qubit is connected to $k$ other qubits with satisfied couplings contributing $-1/\sqrt{k}$. Therefore, flipping one qubit, changes each connected coupling's contribution from $-1/\sqrt{k}$ to $+ 1/\sqrt{k}$ which yields a total energy difference of $2k/\sqrt{k}$. Flipping two spins that are not connected doubles the contributing sites to $2k$, while flipping two neighbors results in $2(k-1)$ contributions. Hence, for all spin-flips $i,j$ in the unfrustrated region we have
\begin{align}
    \Delta &:= E_{g^{(i)}} \:- E_{g} = \;\;\;\, 2\sqrt{k}
    \\
    \Delta_{ij} &:= E_{g^{(ij)}} - E_g =
    \begin{cases}
        4(k-1)/\sqrt{k}, &\text{ if } J_{ij}\neq0
        \\
        4\sqrt{k}, &\text{ if } J_{ij}=0
    \end{cases}
    \ .
\end{align}
Define $\delta = 4(k-1)/\sqrt{k}$. For two nearest neighbor qubits $i$ and $j$, we then obtain the probabilities
    \begin{align}
        p_{g^{(i)}} &= \frac{e^{-\beta E_{g^{(i)}}}}{Z_0} \;\, = e^{-\beta \Delta} \, p_g =: s \, p_g
        \\
        p_{g^{(ij)}} &= \frac{e^{-\beta E_{g^{(ij)}}}}{Z_0} = e^{- \beta \delta}\, p_g \;=: r\,p_g,
    \end{align}
where $p_g=e^{-\beta E_g}/Z_0$ is the probability of the ground state, $s = e^{-\beta\Delta}$ and $r = e^{-\beta\delta}$.
Inserting these probabilities and $z:= g^{(a)}$ into the expressions Eq.~\eqref{eq: D_a matrix elements} and Eq.~\eqref{eq: partial_transpose}, the non-zero matrix elements of the restriction $\left.D_a\right|_{\mathcal{H}_a}$ are
\begin{align}
    \bra{g^{(a)}} D_a\ket{g^{(j_l)}} &= (D_a)_{z, z^{(aj)}}
    = h^2 p_g \; \underbrace{\beta^2\bigl[2 \, \mathcal{K}(1, s, r) - \mathcal{K}(s, 1, s) - \mathcal{K}(s, r, s)\bigr]}_{\gamma_k(\beta)}\ .
    \label{eq: restricted D_a matrix elements}
\end{align}
Therefore, 
\begin{align}
    \left.D_a\right|_{\mathcal{H}_a} = 
    h^2\, p_g \, \gamma_k(\beta)\begin{pmatrix}
        0 & 0 & 0 \\
        0 & 0 & \textbf{1}_k^\top\\
        0 & \textbf{1}_k & 0_{k\times k}
    \end{pmatrix},
\end{align}
where $\textbf{1}_k$ is the $k$ dimensional vector filled with ones.
The restriction of $\rho_{[2]}$ onto that subspace is of the general form
\begin{align}
\left.\rho_{[2]}\right|_{\mathcal{H}_a}\ =\ 
    p_g
    \begin{pmatrix}
        \alpha & \vec v^\top\\
        \vec v & B        
    \end{pmatrix},
\end{align}
where $\alpha = \bra{g}\rho_{[2]}\ket{g}/p_g$, $v_i = \bra{g} \rho_{[2]} \ket{g^{(i)}}/p_g$ and $(B)_{ij} = \bra{g^{(i)}}\rho_{[2]}\ket{g^{(j)}}/p_g$
for $i,j\in\{a, j_1, ..., j_k\}$. $\alpha$ is positive for sufficiently small $h$, because $\rho_\beta(0)$ is strictly positive. Together, this gives
\begin{align}                
    \left.\rho_{[2]}^{\Gamma_a}\right|_{\mathcal{H}_a} = \left.\rho_{[2]}\right|_{\mathcal{H}_a} + \left.D_a\right|_{\mathcal{H}_a} = p_g
    \begin{pmatrix}
        \alpha & \vec v^\top\\
        \vec v & B + h^2 \gamma_k(\beta) \, C 
    \end{pmatrix}
    \;\;\text{ with }\;\; C = 
    \begin{pmatrix}
        0 & \textbf{1}_k^\top\\
        \textbf{1}_k & 0_{k\times k} 
    \end{pmatrix}
    .
\end{align}
Because $\alpha$ is strictly positive (invertible), the Schur complement of $\left.\rho_{[2]}^{\Gamma_a}\right|_{\mathcal{H}_a}$ exists.
This matrix has a negative eigenvalue if and only if its Schur complement also has one~\cite{vandenberghe2004convex}. 
The Schur complement is given by
\begin{align}
    S\bigl(\left.\rho_{[2]}^{\Gamma_{a}}\right|_{\mathcal{H}_a}\bigr) = p_g h^2  \gamma_k(\beta ) C + p_g \Bigl[B - \frac{\vec v \vec v^\top}{\alpha} \Bigr]\ .
    \label{eq: schur complements}
\end{align}
Assuming $\beta\sqrt{k} \gg 1$ and $h / e^{- \beta\sqrt{k}} = \mathcal{O}(1)$, we only consider terms of first and second order in $e^{- \beta \sqrt{k}}$. In particular, we neglect all terms with $he^{-2\beta\sqrt{k}} = \mathcal{O}(e^{-3\beta\sqrt{k}})$. In the following `$\approx$' means it holds up to $+\mathcal{O}(e^{-3\beta\sqrt{k}})$. Then
\begin{align}
    h^2\gamma_k(\beta) &\overset{\eqref{eq: restricted D_a matrix elements}}{=} h^2\beta^2\bigl[2 \, \mathcal{K}(1, s, r) - \mathcal{K}(s, 1, s) - \mathcal{K}(s, r, s)\bigr]
    \approx h^2\bigl[\frac{2}{\delta\Delta} - \frac{1}{\Delta^2} - 0\bigr] = \frac{h^2}{4k(k-1)}
    \\
    \frac{\bra{g^{(i)}}\rho_{[2]}\ket{g^{(j)}}}{p_g} &\overset{\eqref{eq: second order pertubation}}{=}
    h^2 \beta^2 \bigl[\mathcal{K}(s,1,s) + \mathcal{K}(s,e^{-\beta \Delta_{ij}},s)\bigr]
    \approx h^2 \frac{1}{\Delta^2}
    \\
    \frac{\bra{g^{(i)}}\rho_{[2]}\ket{g^{(i)}}}{p_g}   
    &\overset{\eqref{eq: second order pertubation}}{=} e^{-2\beta \sqrt{k}} \Bigl(1 - h^2 \beta^2 \sum_{z,i} \mathcal{K}\bigl(p_z, p_{z^{(i)}}, p_z\bigr) \Bigr)
    + h^2 \beta^2\sum_l 
    \begin{cases}
        \mathcal{K}(s, e^{-\beta \Delta_{il}},s) &\text{ if  } i\neq l
        \\
        \mathcal{K}(s, 1, s) &\text{ if  } i = l
    \end{cases}
    \label{eq: g^i,g^i matrix element}
    \\
    & \;\; \approx e^{-2\beta\sqrt{k}} +  h^2 \frac{1}{\Delta^2}
    \\
    \frac{\bra{g} \rho_{[2]} \ket{g^{(i)}}}{p_g} & \overset{\eqref{eq: first order pertubation}}{=} -h  \; \frac{\beta\mathcal{L}(p_{g}, p_{g^{(i)}})}{p_g} = -h \; \frac{1 - e^{-2\beta\sqrt{k}}}{\Delta} \approx - \frac{h}{\Delta}
    \\
    \frac{\bra{g}\rho_{[2]}\ket{g}}{p_g} &\overset{\eqref{eq: second order pertubation}}{=} 1 + h^2 \beta^2 \Bigl[\sum_{l=1}^N \mathcal{K}(1, e^{-\beta\Delta_l}, 1) - \sum_{z,i} \mathcal{K}\bigl(p_z, p_{z^{(i)}}, p_z\bigr)\Bigr] = 1 + \mathcal{O}(\beta^2 e^{-2\beta\sqrt{k}}),
    \label{eq: g,g maitrix element}
\end{align}
For Eq.~\eqref{eq: g^i,g^i matrix element} we used that $\bra{g^{(i)}}\rho_\beta( 0)\ket{g^{(i)}} = p_{g^{(i)}} = p_g e^{-2\beta \sqrt{k}}$ and for Eq.~\eqref{eq: g,g maitrix element} we used that $\bra{g}\rho_\beta( 0)\ket{g} = p_{g}$. In Eq.~ \eqref{eq: g,g maitrix element} $\Delta_l$ is the energy change when flipping any bit in the ground state and we use that $\mathcal{K}(1, e^{-\beta\Delta_l}, 1)\leq1/2$. Then, by the definitions of $\alpha$, $\vec v$ and $B$, 
\begin{align}
    \frac{\vec v  \vec v^\top}{\alpha} &= \frac{\bra{g} \rho_{[2]} \ket{g^{(i)}}^2}{p_g\bra{g} \rho_{[2]} \ket{g}} \mathbf{1}_{k+1} \mathbf{1}^\top_{k+1}\approx \frac{h^2}{\Delta^2} \mathbf{1}_{k+1} \mathbf{1}^\top_{k+1}
    \\
    B &\approx e^{-2\beta\sqrt{k}} \1 + \frac{h^2}{\Delta^2} \mathbf{1}_{k+1} \mathbf{1}^\top_{k+1} \ .
\end{align}
Thus, the Schur complement is
\begin{align}
S\bigl(\left.\rho_{[2]}^{\Gamma_{a}}\right|_{\mathcal{H}_a}\bigr) \overset{\eqref{eq: schur complements}}{\approx} p_g \Bigl[ \frac{h^2}{4k(k-1)} C +  e^{-2\beta\sqrt{k}} \1\Bigr]\ .
\end{align}
The eigenvalues of $C$ are $\pm\sqrt{k}$ and $0$. Therefore, the minimal eigenvalue of $S\bigl(\left.\rho_{[2]}^{\Gamma_{a}}\right|_{\mathcal{H}_a}\bigr)$, and therefore of $\left.\rho_{[2]}^{\Gamma_{a}}\right|_{\mathcal{H}_a}$, becomes negative, if
\begin{align}
    \lambda_\text{min} = p_g \bigl[e^{-2\beta\sqrt{k}} - \frac{h^2}{4\sqrt{k}(k-1)} \bigr] + \mathcal{O}(e^{-3\beta\sqrt{k}})< 0, \;\;\;
    \text{ so } \;\;\;
    h_*(\beta) = e^{- \beta \sqrt{k}} \sqrt{4 \sqrt{k}(k-1) + \mathcal{O}(e^{-\beta\sqrt{k}})}\ . 
\end{align}
Using that $\sqrt{a + \mathcal{O}(\varepsilon)} = \sqrt{a} + \mathcal{O}(\varepsilon)$ for any $a>0$, we obtain the $h_*(\beta)$ from the assertion. Since the minimal eigenvalue on the full Hilbert space is negative, whenever it is negative for the restricted operator, we are done. 
\end{proof}
\subsection{Perturbative expansion of the thermal state}
\label{app:perturbation}
\noindent
We derive the second order expansion of the (ideal) thermal state for the Hamiltonian $H(h) = H_0 + h V$ as in Eq.~\eqref{eq:Hamiltonian}:
\begin{align}
    \rho_\beta(h) = \rho_\beta( 0) + h \; \left.\frac{\partial \rho_\beta(h)}{\partial h}\right|_{h=0} + \frac{h^2}{2} \; \left.\frac{\partial^2 \rho_\beta( h)}{\partial h^2}\right|_{h=0} + \mathcal{O}(h^3)
\end{align}
The thermal state is defined as $e^{-\beta H(h)}/ Z_\beta$, where $Z_\beta = \text{Tr}(e^{-\beta H(h)})$. At $h=0$, it is diagonal in the computational basis: $\rho_\beta( 0) = \sum_z p_z \ketbra{z}{z}$, where $p_z = e^{-\beta E_z}/Z_0$, $E_z = \sum_{\langle ij\rangle} J_{ij} (-1)^{z_i + z_j}$ and $Z_0 = \sum_z e^{-\beta E_z}$. Note that $\rho_\beta( 0)^a = \sum_z p_z^a \ketbra{z}{z}$. We begin by deriving the first and second derivatives of the numerator of $\rho_\beta( h)$:
\begin{align}
    \left.\frac{\partial }{\partial h}e^{-\beta (H_0 + h V)}\right|_{h=0} & = \left.-\int_0^\beta \; e^{-(\beta-t)(H_0 + h V)} \; V \; e^{-t(H_0 + h V)} \; dt \; \right|_{h=0}
    \\
    &= - Z_0 \int_0^\beta \rho_\beta( 0)^{1-t/\beta} \; V \; \rho_\beta( 0)^{t/\beta} \; dt
    \\
    &= -Z_0 \sum_{z, w} \int_0^\beta p_z^{1-t/\beta} p_w^{t/\beta} \bra{z} \Bigl[ \sum_i X_i \Bigr] \ket{w} \; dt \; \ketbra{z}{\,w} 
    \\
    &= - \beta \, Z_0 \sum_{z,i} \mathcal{L}(p_z, p_{z^{(i)}}) \; \ketbra{z}{z^{(i)}}
    \label{eq: first deriv of numerator}
\end{align}
\begin{align}
    \left.\frac{\partial^2 }{\partial h^2}e^{-\beta (H_0 + h V)}\right|_{h=0} & = \; \int_0^\beta \biggl[\int_0^{\beta-t}e^{-(\beta-t-u)(H_0 + h V)} \; V\,  e^{-u(H_0 + hV)} V e^{-t(H_0 + h V)} \; du 
    \\
    & \left.\hspace{0.68cm} + \hspace{0.2cm}\int_0^t \;\;\; e^{-(\beta-t)(H_0 + h V)} V e^{-(t-u)(H_0+hV)} V e^{-u(H_0+hV)}\; du \biggr]dt\right|_{h=0}
    \\
    & = 2\int_0^\beta d\mu \int_0^\mu d\lambda \; e^{-(\beta-\mu)H_0} \; V \; e^{-(\mu-\lambda)H_0} \; V \; e^{-\lambda H_0}
    \label{eq: substitution in expansion}
    \\
    & = 2 \, Z_0 \int_0^\beta d\mu \int_0^\mu d\lambda \; \rho_\beta(0)^{1 - \mu/\beta} \; V \; \rho_\beta( 0)^{(\mu-\lambda)/\beta} \; V \; \rho_\beta( 0)^{\lambda / \beta} 
    \\
    & = 2 \, Z_0 \sum_{z,v,w} \int_0^\beta d\mu \int_0^\mu d\lambda \; p_z^{1 - \mu/\beta} p_v^{(\mu-\lambda)/\beta} p_w^{\lambda / \beta} \bra{z} \Bigl[\sum_i X_i\Bigr] \ketbra{\,v}{\,v} \Bigl[\sum_{j}X_j\Bigr] \ket{w} \; \ketbra{z}{w}
    \\
    & = 2 \, Z_0 \sum_{z} \sum_{i,j} \int_0^\beta d\mu \int_0^\mu d\lambda \; p_z^{1 - \mu/\beta} p_{z^{(i)}}^{(\mu-\lambda)/\beta} p_{z^{(ij)}}^{\lambda / \beta} \ketbra{z}{z^{(ij)}}
    \\
    & = 2 \beta^2 \, Z_0 \sum_{z} \sum_{i,j} \; \mathcal{K}\bigl(p_z, p_{z^{(i)}}, p_{z^{(ij)}}\bigr) \; \ketbra{z}{z^{(ij)}},
\label{eq:second_derivative_numerator}
\end{align}
where $z^{(i)}$ and $z^{(ij)}$ are the bitstrings with bits $i$ (and $j$) flipped. To get to Eq.~\eqref{eq: substitution in expansion}, substitute $\mu = t+u, \; \lambda = t$ in the first summand resulting in an integral region of $0 \leq \lambda \leq \mu \leq \beta$. In the second summand substitute $\mu=t, \; \lambda=u$. Furthermore, we used 
\begin{align}
    \mathcal{L}(a, b) &=
    \begin{cases}
        a &\text{if } a=b
        \\
        \frac{b-a}{\log b - \log a} &\text{else}
    \end{cases}
    \\
    \mathcal{K}(a, b, c) &= \int_0^1 du \int_0^u dv \; a^{1-u}\, b^{u-v} \, c^{v}.
\end{align}
Note that $\mathcal{K}(a,b,c)$ is symmetric in all three arguments and $\mathcal{K}(qa,qb,qc) = q \mathcal{K}(a,b,c)$.
Now we can consider $Z_\beta$:
\begin{align}
    \left.\frac{\partial }{\partial h} \text{Tr} \Bigl(e^{-\beta(H_0 + h V)}\Bigr)\right|_{h=0} 
    & \, \overset{\eqref{eq: first deriv of numerator}}{=} -\beta Z_0 \sum_w \bra{w}\Bigl[ \sum_{z,i} \mathcal{L}(p_z, p_{z^{(i)}}) \; \ketbra{z}{z^{(i)}} \Bigr] \ket{w} = 0
    \label{eq:trace_of_firstderiv}
    \\
    \left.\frac{\partial^2 }{\partial h^2} \text{Tr} \Bigl(e^{-\beta(H_0 + h V)}\Bigr)\right|_{h=0} 
    & \overset{\eqref{eq:second_derivative_numerator}}{=} 2\,\beta^2 \, Z_0 \sum_w \bra{w} \Bigl[ \sum_z \sum_{i,j} \mathcal{K}(p_z, p_{z^{(i)}}, p_{z^{(ij)}}) \; \ketbra{z}{z^{(ij)}} \Bigr] \ket{w}
    \\
    & \;\; = \;\; 2\,\beta^2 \, Z_0 \sum_w \bra{w} \Bigl[ \sum_z \sum_{i} \mathcal{K}(p_z, p_{z^{(i)}}, p_z) \; \ketbra{z}{z} \Bigr] \ket{w}
    \\
    & \;\; = \;\; 2\,\beta^2 \, Z_0 \sum_z \sum_{i} \mathcal{K}(p_z, p_{z^{(i)}}, p_z) \ .
    \label{eq:trace_of_secderiv}
\end{align}
Combining all this, in particular, using that $\left.\frac{\partial }{\partial h} \text{Tr} [e^{-\beta(H_0 + h V)}]\right|_{h=0}=0$, we find the desired terms of the expansion:
\begin{align}
    \left.\frac{\partial \rho_\beta( h)}{\partial h}\right|_{h=0} 
    &\overset{\eqref{eq: first deriv of numerator},\eqref{eq:trace_of_firstderiv}}{=} - \beta \, \sum_{z,i} \mathcal{L}(p_z, p_{z^{(i)}}) \; \ketbra{z}{z^{(i)}}
    \label{eq: first order expansion}
    \\
    \left.\frac{\partial^2 \rho_\beta( h)}{\partial h^2}\right|_{h=0} 
    & \overset{\eqref{eq: first deriv of numerator},\eqref{eq:trace_of_firstderiv}}{=}  \frac{\left.\frac{\partial^2 }{\partial h^2}e^{-\beta (H_0 + h V)}\right|_{h=0}}{Z_0} - \frac{\left.e^{-\beta (H_0 + h V)}\; \frac{\partial^2 }{\partial h^2}\text{Tr}\Bigl(e^{-\beta (H_0 + h V)}\Bigr)\right|_{h=0}}{Z_0^2}
    \\ 
    & \;\;\;\, \overset{\eqref{eq:trace_of_secderiv}}{=} \;\;\;\,
    2 \beta^2 \Bigl[\sum_{z} \sum_{ij} \; \mathcal{K}\bigl(p_z, p_{z^{(i)}}, p_{z^{(ij)}}\bigr) \; \ketbra{z}{z^{(ij)}} - \rho_\beta( 0)\, \sum_z \sum_{i} \mathcal{K}\bigl(p_z, p_{z^{(i)}}, p_z\bigr)\Bigr].
    \label{eq: second order coefficient}
\end{align}

\section{Experimental implementation}
\label{app:exp}
\noindent
Our experiments are performed using the Helios-1 trapped-ion quantum computer that uses 98 $^{137}$Ba$^+$ ions as qubits and features all-to-all connectivity~\cite{ransford2026helios}. The average reported infidelities are $2.5(1)\times10^{-5}$ for single-qubit gates, $7.9(2)\times10^{-4}$ for two-qubit gates, and $3.3(5)\times10^{-4}$ for state preparation and measurement. The programs are written in Guppy~\cite{koch2025guppy}, compiled in HUGR and sent to the device via Nexus~\cite{quantinuum_nexus}.

The data set is comprised of six disordered instances for $N = 8, 16, 32$ and $48$, and a single instance at $N = 96$. For each disorder instance, six inverse temperatures $\beta \in \{0.6, 1.0, 1.4, 1.8, 2.2, 3.0\}$ are probed. 
Each circuit is measured in the $z$-basis with $200$ shots, except for $N=96$ which had $400$ shots. 
At $\beta = 1.0$ and $\beta=3.0$ for $N = 96$, we additionally performed 200 shots in the $x$-basis. 
Each latent configuration from $p_z$ is classically drawn offline and loaded into the circuit at runtime via on-device modification of the angle of a $\mathrm{PhasedX}$ gate per qubit. 
Each shot uses a fresh configuration from the generated data. The total cost of the deployment on the quantum device is $9310$ Hardware Quantum Credits.

The circuits are compiled into the native gate set of the device. A circuit consists of $2N$ single qubits gates, $3N$ arbitrary-angle $R_{ZZ}$ gates, one at each edge of the interaction graph, and $N$ measurements. 
The preparation of initial bitstrings is absorbed into the initial gate layer. 

To turn coherent errors in the entangling two-qubit block into stochastic Pauli noise, we use randomized compiling (Pauli twirling)~\cite{wallman2016rcomp, haghshenas2026mitigation}. 
We achieve this by on-device Pauli twirling. 
Each shot, the on-device random-number generator draws Pauli gates $X^{a_i}Z^{c_i}$ for each qubit $i$, to be applied before each $R_{ZZ}$ block, and undone after. 
For each qubit, we precompute each input and output angle pairs, and the program is able to select them at runtime. This allows Pauli twirling to be incorporated into the existing gate layers at no extra cost. 
This achieves twirling on the non-Clifford, arbitrary angle,  $R_{ZZ}$ gates.
We do not perform any further error mitigation techniques. 

\section{Spin flip symmetry of the trained ansatz}
\label{app:spin_flip_sym}
\noindent 
The Hamiltonian $H$ as in Eq.~\eqref{eq:Hamiltonian} commutes with the global spin flip operator $X^{\otimes N}$. Hence, the Gibbs state is invariant under spin flips, i.e., $X^{\otimes N} \rho_{\beta} X^{\otimes N}=\rho_{\beta} $. Looking at the two parts of the IQP+1q ansatz, as given in Eq.~\eqref{eq:ansatz}, with the classical probability distribution $p(z)$ given by the FVSBN as in~\eqref{eq: FVSBN} and the unitary quantum circuit described in~\eqref{eq:unitary}, there are no built-in spin flip symmetries. 
However, the optimized parameters in our ansatz exhibit various regularities, and a $Z_2$ symmetry that emerges during training. In this Appendix we will describe these observations in detail.
At $N=96$, the trained FVSBN is approximately spin flip symmetric, the $X$-rotations before the IQP circuit are close to trivial, $R_X(w_i)\approx \1$, 
while every output $Z$-rotation is approximately a phase gate, i.e., $R_{Z}(\gamma_i)$ with
$\gamma_i \approx \pm \pi /2$. 
We use the following definition of the layers of rotational single qubit gates in Eq.~\eqref{eq:unitary}:
\begin{align}
    &W_{1q} = \bigotimes_{i=1}^{N} \left( {\rm H} \, R_X(w_i)\,R_Y(\zeta_i)  \right) \, , \nonumber \\
    &V_{1q} = \bigotimes_{i=1}^{N} \left( R_Z(\gamma_i)\,R_Y(\psi_i)\,{\rm H}  \right) \, .\label{eqn:single_q_layers}
\end{align}
In the notation of Eq.~\eqref{eq:unitary}, $\vec\theta_W=\{w_i,\zeta_i\}$ and $\vec\theta_V=\{\gamma_i,\psi_i\}$, and all $4N$ angles are independent components of $\vec\theta$.
First, we investigate when the FVSBN is exactly spin flip symmetric:
\begin{lemma}\label{lem:fvsbn_z2}
    Let $c_i := 2b_i + \sum_{j <i} W_{ij}$ and denote the complement of the bitstrings as $\bar z = 1-z$ with individual bits $z_j \in \{0,1\}$ for all $j$. Then the FVSBN as defined in Eqs.~\eqref{eq: FVSBN} and~\eqref{eq: FVSBN paramteres} satisfies $p (\bar z) = p(z)$ for every bitstring $z$ if and only if $c_i = 0 $ for all $i$.
\end{lemma}
\begin{proof}
    Define $ \lambda_i (z):= b_i + \sum_{j <i} W_{ij} z_j$ as the argument of the sigmoid function $\sigma(x) = \frac{1}{1+e^{-x}}$ in the FVSBN which satisfies $\sigma(-x) = 1- \sigma(x)$. Substituting $z_j \rightarrow (1-z_j)$, we obtain  
    \begin{align}
    \lambda_i (\bar z)= b_i + \sum_{j <i} W_{ij}(1- z_j)= c_i - \lambda_i(z) 
    \end{align}
    and it holds that $2\bar z_i -1 = -(2z_i -1)$. Thus, we have that $p(z) = \prod_i \sigma ((2z_i -1)\lambda_i(z))$ and $p(\bar z) = \prod_i \sigma ((2z_i -1)(\lambda_i(z)-c_i))$. We can see that if $c_i =0 \, \forall i$, each of the factors agree and it holds that $p(z) = p(\bar z)$. On the other hand, assuming that $p(z) = p(\bar z) \, \forall z$ and noting each factor in~\eqref{eq: FVSBN} is a conditional of $p$, i.e., $p(z_i | z_1, \dots, z_{i-1}) = p(z_1, \dots, z_{i})/p(z_1, \dots, z_{i-1})$, we can consider what happens to the probability for the bitstring under spin flip up to bit $i$ respectively: 
    \begin{align}
        p(\bar z_1, \dots \bar z_i) = \sum_{\bar z_{i+1}, \dots, \bar z_N} p(\bar z_1, \dots \bar z_N) = \sum_{ z_{i+1}, \dots,  z_N} p( z_1, \dots  z_N) = p( z_1, \dots  z_i) \, .
    \end{align}
    Based on this, we can conclude that each conditional is symmetric under spin flip, and thus it holds that the following $i$-th factors must agree: 
    \begin{align}
    \sigma ((2z_i -1)(\lambda_i(z) - c_i)) = \sigma ((2z_i -1)\lambda_i(z))\, .
    \end{align}
    As the sigmoid function $\sigma (\cdot)$ is strictly increasing and it holds that $(2z_i -1) = \pm 1$, it follows that $c_i =0 \, \forall i$.
\end{proof}
Note that Lemma~\ref{lem:fvsbn_z2} states an exact condition, but in practice we measure the potential asymmetry not by $c_i$ but by the total variation distance between $p$ and the flipped version:
\begin{align}
    \delta_p := \frac{1}{2} \sum_z \left| p(z) - p(\bar z) \right| \, , \label{eqn:delta_p}
\end{align}
where Eq.~\eqref{eqn:delta_p} is $0$ for an exactly spin flip symmetric distribution and it has a maximal value of $1$. For the trained FVSBN at $N=96$ we estimate from $2\times10^5$ samples that $0.014 \leq \delta_p \leq 0.040 $ at all trained inverse temperatures $0.6 \leq \beta \leq 3.0$, while the maximal value $\max_i |c_i|$ increases from $0.028$ at $\beta = 0.6$, where it nearly fulfills the condition of Lemma~\ref{lem:fvsbn_z2}, to $6.695$ at $\beta = 3.0$.
\\
\newline
\noindent
Besides the FVSBN, the ansatz contains the unitary part as in Eq.~\eqref{eq:unitary} with the single qubit layers as described in Eq.~\eqref{eqn:single_q_layers}.
\begin{lemma}\label{lemma:unitary_sym}
    Consider the unitary given in Eq.~\eqref{eq:unitary} with Eqs.~\eqref{eqn:single_q_layers} and~\eqref{eqn:u_iqp}, as well as the case that $w_i =0$ and $\gamma_i \in \{ \pi/2, - \pi/2\} \,\forall i$ with all remaining angles being arbitrarily assigned. Then it holds up to a phase that $X^{\otimes N} U |z \rangle = U | \bar z \rangle  \, \forall z$. Consequently, the state $\rho$ in Eq.~\eqref{eq:ansatz} is spin flip symmetric, i.e., $X^{\otimes N} \rho X^{\otimes N} = \rho$, if and only if $p(z) = p(\bar z) \, \forall z$ meaning that $p(\cdot)$ is symmetric under spin flip.
\end{lemma}
\begin{proof}
    Let us define $V_i :=R_Z(\gamma_i)\,R_Y(\psi_i)\,{\rm H} $ and $W_i := {\rm H} \, R_X(w_i)\,R_Y(\zeta_i)$ as the factors indexed by $i$ of $V_{1q}$ and $W_{1q}$ as in Eq.~\eqref{eqn:single_q_layers}, with the whole unitary given in Eq.~\eqref{eq:unitary}. Moving $X$ through $V_i$:
    \begin{align}
        X V_i = V_i \left( \sin(\gamma_i) Y + \cos(\gamma_i) \left( \sin(\psi_i) X + \cos(\psi_i)Z \right)\right) \, ,
    \end{align}
    and for $\gamma_i \in \{ \pi/2, - \pi/2\} $ this becomes $XV_i = \pm V_i Y$. In a similar manner, we can move $Y$ through $W_i$ and get 
    \begin{align}
        Y W_i = - W_i \left( \cos(w_i) Y + \sin(w_i) \left( \sin(\zeta_i) X -  \cos(\zeta_i)Z \right) \right)
    \end{align}
    and if $w_i =0$ it holds that $YW_i = - W_iY$. The IQP circuit commutes with $Y^{\otimes N}$, i.e., 
    \begin{align}
      [e^{-\frac{i}{2}\sum_{\langle ij \rangle} \phi_{ij} Z_i Z_j}, Y^{\otimes N}]=0 \, ,
    \end{align}
    as it holds that $YZY = -Z$ and each term contains two $Z$.
    All those three relations together give $X^{\otimes N} U = \pm U Y^{\otimes N}$ and applying $Y^{\otimes N}$ to the computational basis state $\ket{z}$ results in a spin flip $\ket{\bar z}$ up to a phase ($Y|0\rangle = i |1 \rangle$ and $Y|1\rangle = -i |0 \rangle$). Hence, it follows that $X^{\otimes N} U |z\rangle = \eta_z U | \bar z \rangle$ for all $z$ and it holds that $|\eta_z|=1$ for the phase. For one component of the classical mixture, we then obtain:
    \begin{align}
        X^{\otimes N} \left[ p(z) U |z \rangle \langle z| U^\dagger \right]X^{\otimes N} = p(z) \, \eta_z \eta_z^* \, U | \bar z \rangle \langle \bar z| U^\dagger \, .
    \end{align}
    From this we get the following for the whole state (relabeling $z$ and $\bar z$):
    \begin{align}
        X^{\otimes N} \rho X^{\otimes N} = \sum_z p(z) \, U | \bar z \rangle \langle \bar z| U^\dagger  = \sum_z p(\bar z) \, U | z \rangle \langle z| U^\dagger\, . \label{eqn:xrhox}
    \end{align}
    If it holds that $p(z) = p(\bar z)$ then Eq.~\eqref{eqn:xrhox} becomes $\rho$. On the other hand, note that due to $U$ being unitary, $U|z\rangle$ forms an orthonormal basis. Assuming that $ X^{\otimes N} \rho X^{\otimes N} = \rho$, we can take the expectation value from both sides, so we obtain $p(z) = p(\bar z)$.
\end{proof}
Based on our numerical training results at $N=96$ and our examined inverse temperatures $0.6 \leq \beta \leq 3.0$, we see that $|w_i | < 0.08$ and $\gamma_i$ is within $0.08$ of $\pm \pi/2$ for all $i$. Together with the result on $\delta_p \leq 0.040$ mentioned before, we find that our trained ansatz is close to the spin flip symmetric case described in Lemma~\ref{lemma:unitary_sym}.

\section{Principal component analysis of the paramagnet-to-glass transition at $N=96$}
\label{app:pca}
\begin{figure}[!htb]
    \centering
    \includegraphics[width=\linewidth]{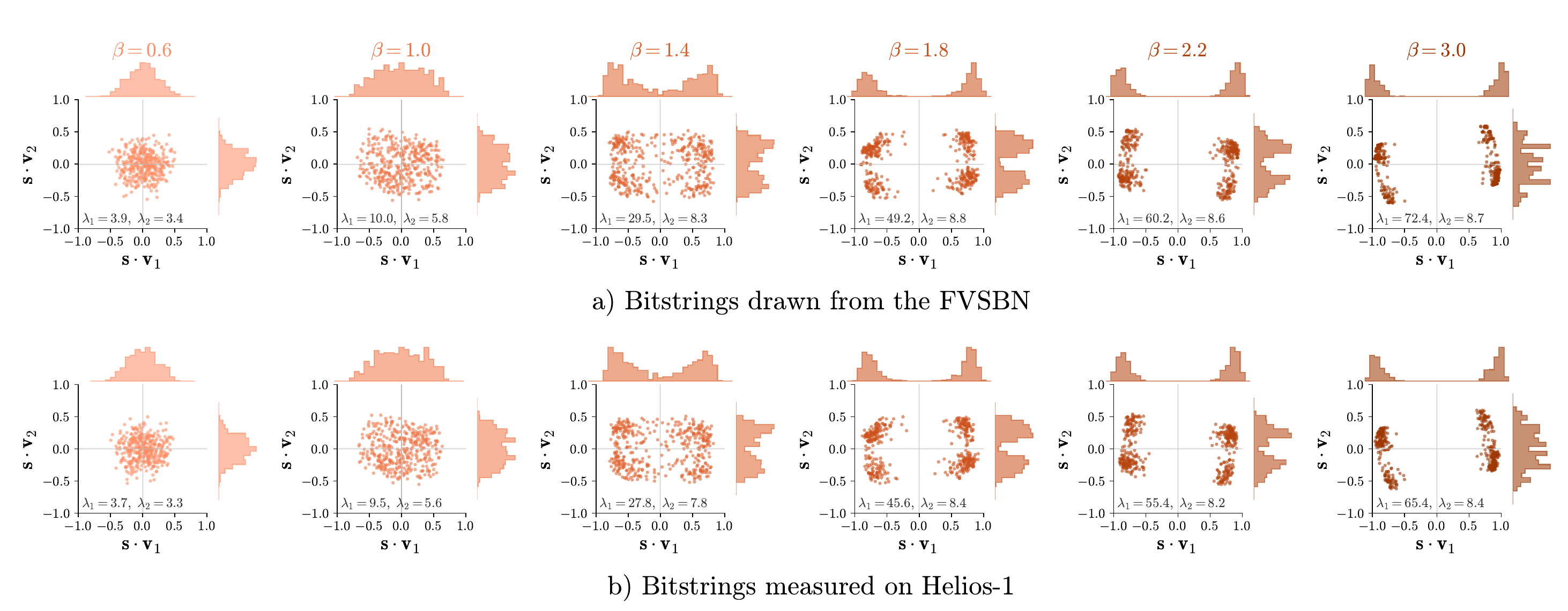}
    \caption{The 400 spin configurations at $N=96,k=6,h=0.3$ and several values of $\beta$ projected onto the two leading eigenvectors $\mathbf{v}_1$, $\mathbf{v}_2$ of their sample covariance matrix $C_{ij}=\langle Z_iZ_j\rangle_c$. 
    The respective marginal distributions are shown as histograms. In a), the bitstrings drawn from the FVSBN, $z\sim p_z$, are displayed, and b) shows the $z$-basis measurements from the Helios-1 quantum device for the same input bitstrings $z$. 
    At each temperature, the two leading eigenvalues $\lambda_1, \lambda_2$ of the sample covariance matrix are given. The overall signs of the eigenvectors are chosen such that those of b) are aligned with those of a).}
    \label{fig:pca_fvsbn_helios}
\end{figure}

\noindent
To investigate the extent to which the observed clustering of the measured bitstrings is contained in the classical distribution of the trained FVSBN, we compare the distribution over the two leading principal components of the spin-spin covariance matrix for different~$\beta$. Specifically, we show the distribution of the trained FVSBN in Fig.~\ref{fig:pca_fvsbn_helios}a) and the bitstrings measured in the $z$-basis on Helios-1 in Fig.~\ref{fig:pca_fvsbn_helios}b), both at $h=0.3$. 
We observe that the distributions of the trained FVSBN and of the measured bitstrings are similar, so the general clustering is already contained in the trained FVSBN and is inherited by the measured bitstrings on Helios-1. 

\begin{figure}[!htb]
    \centering
    \includegraphics[width=0.6\linewidth]{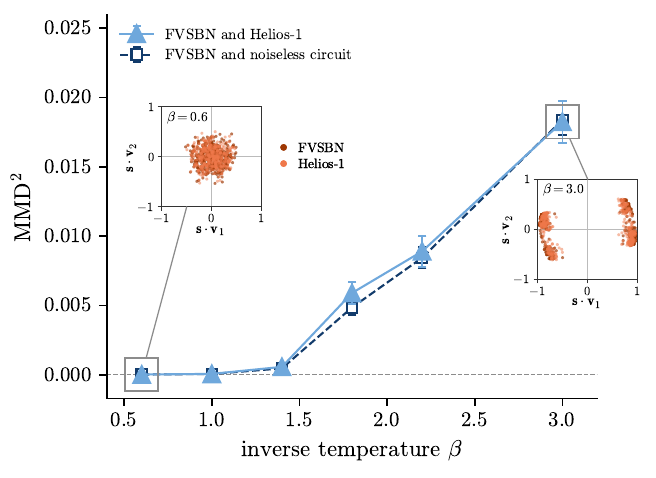}
\caption{Using the Maximum Mean Discrepancy (MMD)~\cite{gretton2012kernel}, we investigate the similarity between the probability distribution from which the FVSBN samples and the distribution from which the samples measured in the $z$-basis on the Helios-1 device are drawn. We utilize a quadratic kernel, namely $\kappa(a,b)= q^2$, where $q$ is the overlap between bitstrings $a$ and $b$ as in Eq.~\eqref{eq:bitstring_overlap}. For the noiseless circuit, we utilize~\eqref{eqn:mmd_quad} to compute the squared MMD (see e.g.~\cite{rudolph2024trainability, Recio-Armengol:2025dpz}). We compare 400 samples from the trained FVSBN per temperature and 400 samples of Helios-1 results. The error bars depict the standard error and the two inserted plots at $\beta = 0.6$ and $\beta=3.0$ are the projection on the leading two principal components for both sets of bitstrings.
}
    \label{fig:mmd_helios}
\end{figure}

To evaluate the similarity of the samples more quantitatively, Fig.~\ref{fig:mmd_helios} displays the (squared) Maximum Mean Discrepancy (MMD)~\cite{gretton2012kernel} between the FVSBN and the measured $z$-basis samples of the Helios-1 device as a function of the inverse temperature~$\beta$. Utilizing the quadratic kernel $\kappa(a,b)=q^2$, where we denote the overlap between bitstrings $a$ and $b$ by $q$, the squared MMD reads as follows:
\begin{align}
    \text{MMD}^2 = \frac{1}{N^2} \sum_{i,j} \left( \sum_z p(z)\langle z | Z_i Z_j - U(\vec{\theta})^{\dagger} Z_i Z_j U (\vec{\theta}) | z \rangle\right)^2 \, , \label{eqn:mmd_quad}
\end{align}
with the unitary $U(\vec{\theta})$ defined as in Eq.~\eqref{eq:unitary} and $p(z)$ as in Eq.~\eqref{eq: FVSBN}.
The MMD with a quadratic kernel measures the distance between two probability distributions by computing the difference of their two-point correlations and vanishes if both distributions are equal. 
For the case of a quadratic kernel, the squared MMD is bounded by $0 \leq \mathrm{MMD}^2 \leq 2$. 
The expectation values in~\eqref{eqn:mmd_quad} can be evaluated exactly classically~\cite{rudolph2024trainability, Recio-Armengol:2025dpz} for the IQP+1q ansatz using Appendix~\ref{app:IQP_V_formula}. 
For the FVSBN, the sum over $z$ is evaluated from 400 samples. 
For the Helios-1 results, the second term in~\eqref{eqn:mmd_quad} is replaced by the two-point correlations estimated from 400 shots. 
We observe that at lower values of $\beta$, both distributions are very similar with a MMD close to zero, and become more different approaching the critical temperature and beyond, which is visible by an increase in the squared MMD with increasing $\beta$. 
This is illustrated by the two inset scatter plots in Fig.~\ref{fig:mmd_helios} at $\beta=0.6$ and $3.0$. At $\beta=0.6$ the samples of the FVSBN and the measured bitstrings each form a single cloud, and both clouds lie on top of each other. At $\beta=3.0$, both distributions form the same clusters in the two leading principal components, while the Helios-1 measured bitstrings are slightly closer to the origin than the FVSBN samples.  

\begin{figure}[!htb]
    \centering
    \includegraphics[width=1.039\linewidth]{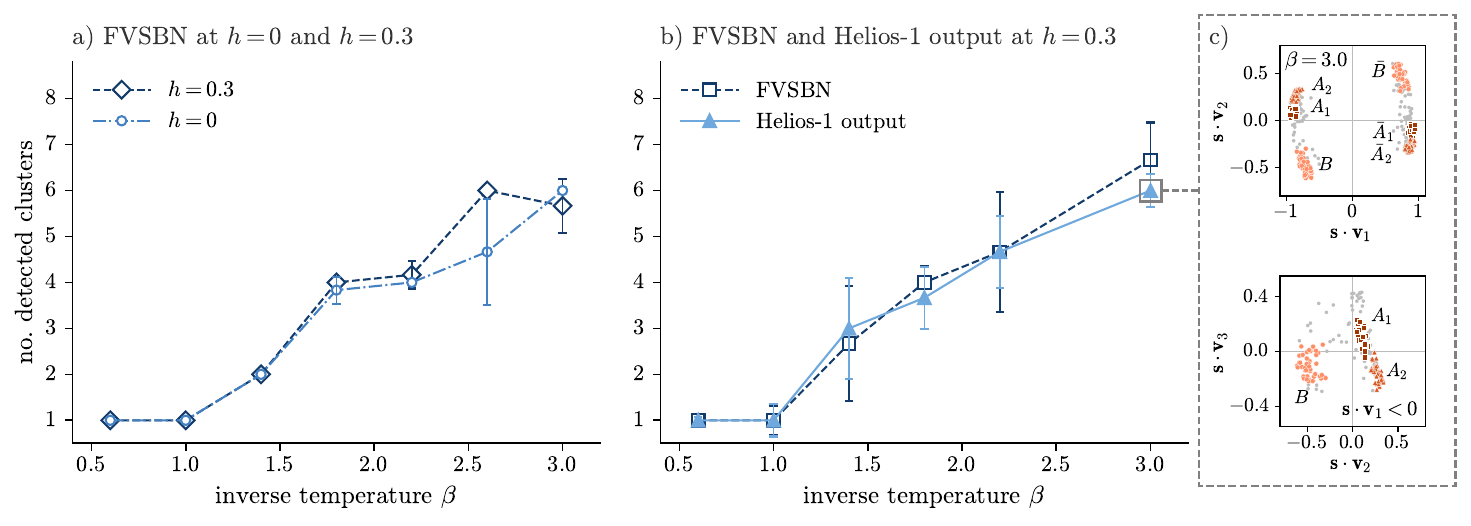}
    \caption{The number of detected clusters using HDBSCAN~\cite{mcinnes2017hdbscan} in a four-dimensional space spanned by the four leading principal components as a function of the inverse temperature~$\beta$. 
    The markers depict the detected cluster number that is averaged over three minimal cluster size thresholds in HDBSCAN, namely $4$, $5$ and $6\%$ of the number of samples per batch.
    The number of samples per batch is 32,000 in a) and 400 in b). In a), we compare the results for the trained FVSBN at two different transverse field strengths, $h=0$ and $h=0.3$. Additionally, the markers are averaged over 10 batches of 32,000 samples each, that are independently drawn from the trained FVSBN. In b), we compare the detected cluster number from the 400 samples in Helios-1 and the corresponding FVSBN. The error bars get contributions from the standard deviation over the three minimal cluster sizes and from the standard error over the 10 batches for a) and the standard deviation over 1000 bootstrap resamples in b). In c), we project the $\beta=3.0$ samples from Helios-1 onto a two-dimensional plane of the four-dimensional space.
    Each shot that corresponds to a cluster is colored, with a minimal cluster size threshold of $5\%$ chosen for HDBSCAN. The upper plot depicts the projection on the leading two principal components and the detected clusters. 
    The lower plot shows the samples with $\mathbf{s}\cdot\mathbf{v}_1<0$ in the space spanned by the second and third principal components.}
    \label{fig:db_clustering_beta}
\end{figure}

In addition to the evaluation based on the MMD, we further investigate how the clustering arises with increasing~$\beta$, which is already visible in Fig.~\ref{fig:bitstrings}c). 
We first project onto the four-dimensional space spanned by the four leading principal components, and then identify the number of clusters in the data samples at different inverse temperatures~$\beta$.
For this, we leverage the density-based clustering algorithm HDBSCAN~\cite{mcinnes2017hdbscan}, which identifies the number of clusters, taking the minimal cluster size as input.
We select this threshold in an intermediate regime that avoids being too coarse- or fine-grained, where the number of clusters does not change in the majority of the cases upon varying the cluster size threshold between $4$, $5$ and $6\%$ of the total number of shots. 
In Fig.~\ref{fig:db_clustering_beta}, we show how the number of clusters depends on the inverse temperature~$\beta$.
These plots show that the number of clusters only starts growing when crossing the critical temperature $\beta_c\approx 1.3$ as expected for a spin glass.

In accordance with the approximate $Z_2$ symmetry of the trained ansatz (see Appendix~\ref{app:spin_flip_sym}), it is expected that the number of clusters can only be 1 or an even number, as the clusters appear in spin-flipped pairs. 
However, the spin-spin covariance matrix with a finite number of bitstring samples may not be exactly spin flip symmetric, leading to the number of clusters being an odd number greater than one.
This happens for clusters near the minimal cluster size if a cluster is detected but not its spin-flipped counterpart. 
Furthermore, our results average over the minimal cluster size, so non-integer values may appear when the detected cluster number changes as the minimal cluster size threshold changes.
In our analysis, this variance also leads to a large error bar.
In Fig.~\ref{fig:db_clustering_beta}a), we compare the trained FVSBN at $h=0.3$ to an FVSBN that is trained at $h=0$ for the classical spin glass on the same instance. 
For both, initially, at low $\beta$, there is a single cluster detected, and the cluster number increases to two, four and six as $\beta$ increases. 
This is expected to change for larger $h$ where, for example, the Gibbs state is paramagnetic for all $\beta$ and would exhibit only a single cluster.
In Fig.~\ref{fig:db_clustering_beta}b), the 400 deployed samples are analyzed for the trained FVSBN and the measured bitstrings at $h=0.3$. The number of clusters detected in both agrees within error bars.
This reinforces the findings of Fig.~\ref{fig:mmd_helios} which show that the MMD remains small between the FVSBN and the Helios-1 output.

In the main text, the shots were projected onto the two leading principal components and the number of clusters was identified from visual inspection, with a maximum of four detected at $\beta=3.0$.
However, HDBSCAN finds six clusters at $\beta=3.0$, as shown in Fig.~\ref{fig:db_clustering_beta}b).
These clusters can be visualized by projecting the four-dimensional space spanned by the leading principal components onto two-dimensional slices.
This is shown in Fig.~\ref{fig:db_clustering_beta}c), where shots that fall into each of the clusters are colored and labeled. 
The four clusters $A,B,\bar{A}, \bar{B}$ identified in the main text are clearly visible when projected onto the ${\bf v}_1-{\bf v}_2$ plane (upper plot).
HDBSCAN detects that $A$ splits into two clusters $A\to A_1, A_2$ (analogously for $\bar{A}$).
The two-dimensional cross-section in the ${\bf v}_2-{\bf v}_3$ plane (lower plot) shows this splitting more clearly.
We have not determined the type of low-energy excitation this splitting corresponds to.

\section{Hardness of sampling from the IQP+1q ansatz}
\label{app:IQP_hardness}
\noindent
In this appendix, we discuss the classical hardness of sampling from our IQP+1q ansatz.
While our ansatz contains subfamilies whose output distributions can be sampled efficiently by classical algorithms -- in particular in certain noisy regimes -- it also contains subfamilies for which efficient classical sampling is provably hard under standard complexity-theoretic assumptions. Note that in this appendix we only refer to sampling in the context of sampling over output bitstrings. Furthermore, we will use the term \textit{family} of states for the set of states generated by all variational ansatz parameters, while a \textit{sub-family} is generated by a subset thereof.

Previous work on sampling hardness of IQP circuits mainly focused on pure state IQP families. Under standard complexity-theoretic assumptions, it is proven that there are families of IQP circuits that are hard to sample from classically, even when allowing for weak noise of different kinds~\cite{bremner2011classical, Bremner2017achievingquantum,  bremner2016average, RajakumarPolytime2024, fujii2016computational}. 
In the setting of~\cite{RajakumarPolytime2024}, the results suggest a phase transition in which distributions that are classically hard to sample from become classically easy to sample from as the circuit depth, and thereby the accumulated noise, increases.

Our ansatz realizes a family of states by choosing different variational parameters. Each density matrix in this family is a classical mixture (ensemble) of pure state outputs generated by an IQP circuit dressed by single qubit rotations. Therefore, ensembles of pure state IQP families are part of our ansatz when choosing the ansatz parameters such that $V_{1q}, W_{1q} = {\rm H}^{\otimes N}$ in Eq.~\eqref{eq:unitary}, where ${\rm H}$ is the Hadamard gate. 
Recent work explored a related class of dressed IQP circuits and showed that single-qubit rotations can render otherwise classically simulable circuit families hard to sample from in the worst case~\cite{bako2026power}.
Even if worst-case sampling hardness for a family of pure IQP states holds, this does not necessarily mean that sampling from classical mixtures of these states remains hard.
Such a classical mixture of pure states can be interpreted as noise: For some choices of parameters in the FVSBN Eq.~\eqref{eq: FVSBN} the ensemble effectively mimics the noise models used in prior works. 
For example, it was shown in~\cite{RajakumarPolytime2024} that IQP circuits undergoing independent single-qubit Pauli-$Z$ noise of constant strength in each layer can be exactly sampled by classical algorithms in expected polynomial runtime, if the circuit depth is above a constant threshold. Since Pauli-$Z$ errors commute with all diagonal gates, independent single-qubit Pauli-$Z$ noise applied after each of the circuit layers is equivalent to a single layer of independent Pauli-$Z$ noise. Hence, by choosing $W_{ij} = 0,\; b_i = b,\; V_{1q}={\rm H}^{\otimes N}$ and $W_{1q} = {\rm H}^{\otimes N}$, our ansatz ensemble becomes:
\begin{align}
        \rho(\vec\theta) &= \sum_z p_z \; {\rm H}^{\otimes N} U_{\text{IQP}}(\vec\phi) \ {\rm H}^{\otimes N} \ketbra{z}{z} \bigl({\rm H}^{\otimes N} U_{\text{IQP}}(\vec\phi) \ {\rm H}^{\otimes N} \bigr)^\dagger
        \\
        &= \sum_z p_z {\rm H}^{\otimes N} U_{\text{IQP}}(\vec\phi) \ {\rm H}^{\otimes N} X^z \ketbra{0^N}{0^N} \bigl({\rm H}^{\otimes N} U_{\text{IQP}}(\vec\phi) \ {\rm H}^{\otimes N} X^z \bigr)^\dagger
        \\
        &= {\rm H}^{\otimes N} \Bigl[\sum_z \sigma(b)^{|z|} \bigl(1-\sigma(b)\bigr)^{N-|z|} Z^z U_{\text{IQP}}(\vec\phi) \ketbra{+^N}{+^N} U_{\text{IQP}}(\vec\phi)^\dagger (Z^z)^\dagger\Bigr] {\rm H}^{\otimes N}.
\end{align}
Here, $X^z|0^N\rangle = |z\rangle$ and $Z^z = {\rm H} X^z {\rm H}$.
This shows that this particular ensemble is equivalent to an IQP circuit subject to independent single-qubit Pauli-$Z$ errors, occurring with probability $\sigma(b)$. Thus, the results of \cite{RajakumarPolytime2024} tell us that for some choices of $\sigma(b)$ in Eq.~\eqref{eq: FVSBN paramteres} this subfamily can be efficiently classically sampled. However, this does not generally rule out classical hardness for the whole ansatz: For example, by allowing $W_{ij}\neq0$ in the FVSBN Eq.~\eqref{eq: FVSBN paramteres}, the mimicked noise is not independent anymore, so the results of \cite{RajakumarPolytime2024} do not apply.

Indeed, using the results of \cite{fujii2016computational}, we can show that for any $k\geq4$ there exists a subfamily of states in our ansatz whose output distributions are classically hard to sample from, assuming that the polynomial hierarchy does not collapse. The proof and details are given in the following Lemma.
\begin{lemma}
For every fixed $k\geq4$, our ansatz contains a subfamily for which there cannot exist a polynomial-time classical algorithm that samples exactly from the output distributions of all members of the family, unless the polynomial hierarchy collapses. 

Let $\mathcal{E} = \mathcal{E}_N\circ \cdots \circ \mathcal{E}_1$ be an $l$-spatially local Pauli noise channel on the whole set of qubits, where $\mathcal{E}_i(\rho) = \sum_{P} p_P P\rho P^\dagger$ and $P$ are Pauli strings acting on qubit $i$ and at most $l-1$ of its neighbors.
Then the above also holds when this noise channel is applied, if $\|\mathcal{E}_i-\mathcal{I}\|_\diamond < \epsilon_{l+4}/(2k)$. Here, $\epsilon_{l+4}$ is the threshold given in \cite{fujii2016computational}, $\mathcal{I}$ denotes the identity channel and $\|\cdot\|_{\diamond}$ denotes the diamond norm \cite{aharonov1998quantum}. 
\label{lemma: hard family}
\end{lemma}
\begin{proof}
    Consider the family of states given by ${\rm H}^{\otimes N}U\ket{\psi}$, where
    \begin{align}
    U = e^{i \frac{\pi}{4}\sum_{(ij)\in E}Z_iZ_j}, 
        \;\;\;\;\; \ket{\psi} = \bigotimes_i\ket{\psi_i} \;\;\;\; \text{ and } \;\;\;\; \ket{\psi_i} \in \{\ket{0}, \ket{+}, e^{i\pi/8 \, Z}\ket{+}\}.
    \end{align}
    $E$ are the edges of a Raussendorf-Harrington-Goyal (RHG) lattice (a special case of a degree-four graph). In \cite{fujii2016computational} it was shown that for $l$-spatially local noise channels (CPTP maps) $\mathcal{C}_i$ acting on qubit $i$ and at most $l-1$ of its nearest neighbors, there is a constant $\epsilon_l$ such that if $\|\mathcal{C}_i - \mathcal{I}\|_{\diamond}\leq\epsilon_l$ for all $i$, then the existence of an efficient classical algorithm sampling the output distribution of 
    \begin{align}
        {\rm H}^{\otimes N} \mathcal{C}_N\circ \cdots \circ \mathcal{C}_1 \bigl(U \ketbra{\psi}{\psi}U^\dagger \bigl){\rm H}^{\otimes N}
    \end{align} for all $\ket{\psi}$ would imply that the polynomial hierarchy collapses.

    We will now show that this circuit family is contained in our ansatz, for any $k\geq4$, which proves the assertion.   
    Given an RHG lattice $G_\text{RHG} = (V, E)$ on $\tilde N$ qubits, there exists a $k$-regular supergraph $G_k$ on $N = 2(k+1)\tilde N$ qubits that includes its edges: Construct such a supergraph by copying the RHG graph $2(k+1)$ times and connecting the $2(k+1)$ copies of each vertex $v\in V$ with degree $d_v$ according to a $(k-d_v)$-regular graph. By setting 
    \begin{align}
        \phi_{ij} = 
        \begin{cases}
            -\pi/2, & \text{ if }(ij)\in E
            \\
            0, & \text{ if } (ij)\notin E
        \end{cases}
    \end{align}
    we obtain $U_\text{IQP} = e^{i\sum_{(ij)\in E}\frac{\pi}{4}Z_iZ_j}$. In our construction, we can consider the qubits of the RHG lattice as the active subsystem and the rest as an auxiliary subsystem. The two-qubit gates only act on the active subsystem. Hence, for $W_{ij}=0$, the output distribution of the two subsystems factorizes and any classical sampler for the full system's output distribution yields a sampler for the RHG output distribution by ignoring the additional $N- \tilde N$ qubits. In the following, we restrict to the active RHG subsystem and relabel $\tilde N$ as $N$.
    
    Let $W_{1q}=\bigotimes_i W_i$, where $W_i \in \{\1, {\rm H}, e^{i \pi/8 Z} {\rm H}\}$, so we obtain the same input states from above as $\ket{\psi} = W_{1q}\ket{0^N}$. Choosing the FVSBN parameters in Eq.~\eqref{eq: FVSBN paramteres} to be $W_{ij} = 0,\; b_i = b \, \forall i,  \, V_{1q}={\rm H}^{\otimes N}$. Then
    \begin{align}
        p_z = \prod_{i=1}^{N} \sigma(b)^{z_i} \bigl(1-\sigma(b)\bigr)^{1-z_i} = \sigma(b)^{|z|} \bigl(1-\sigma(b)\bigr)^{N-|z|},
    \end{align}
    and our ansatz state becomes
    \begin{align}
        \rho &= \sum_z p_z \; \bigl[V_{1q}U_\text{IQP} W_{1q}\bigr]\ketbra{z}{z} \bigl[V_{1q} U_\text{IQP} W_{1q}\bigr]^\dagger
        \\
        & = \sum_z p_z \; \bigl[{\rm H}^{\otimes N}U_\text{IQP} W_{1q} X^z\bigr]\ketbra{0^N}{0^N} \bigl[{\rm H}^{\otimes N}U_\text{IQP} W_{1q} X^z\bigr]^\dagger
        \\
        & = {\rm H}^{\otimes N} \Bigl(\sum_z p_z \; \bigl[A(z) \;  U_\text{IQP} W_{1q}\bigr] \ketbra{0^N}{0^N} \bigl[A(z) \;  U_\text{IQP} W_{1q}\bigr]^\dagger\Bigr) {\rm H}^{\otimes N},
        \\
        & = {\rm H}^{\otimes N} \Bigl(\sum_z p_z \; \bigl[A(z) \;  U_\text{IQP} \bigr] \ketbra{\psi}{\psi} \bigl[A(z) \;  U_\text{IQP}\bigr]^\dagger\Bigr) {\rm H}^{\otimes N},
    \end{align}
    where $A(z) = \prod_i A_i^{z_i}$ and $A_i = (U_\text{IQP}W_{1q})X_i (U_\text{IQP}W_{1q})^\dagger$ is a Pauli string supported on qubit $i$ and its neighboring qubits on the RHG-lattice. Here, we suppressed the variational parameters $\vec{\theta}_V, \vec{\theta}_W$ and $\vec{\phi}$ in the notation for clarity.
    Thus, $A_i$ acts on qubit $i$ and at most four neighboring qubits and for every $i$ the map
    \begin{align}
        \mathcal{C}_i: \rho \; \mapsto \; \sigma(b)\, A_i \rho A_i^\dagger + \bigl(1-\sigma(b)\bigr)\rho
    \end{align}
    is a $5$-spatially local CPTP. Since all $A_i$ commute pairwise, $[A_i, A_j] = U_\text{IQP}W_{1q}[X_i,X_j](U_\text{IQP}W_{1q})^\dagger = 0$, we obtain
    \begin{align}
        \rho = {\rm H}^{\otimes N} \mathcal{C}_N\circ \cdots \circ \mathcal{C}_1\bigl( U_\text{IQP} \ketbra{\psi}{\psi} U_\text{IQP}^\dagger\bigr) \, {\rm H}^{\otimes N}.
    \end{align}
    Define $\mathcal{C}_i := \sigma(b)\,\mathcal{U}_{A_i} + (1 - \sigma(b))\mathcal{I}$ with $\mathcal{U}_{A_i}: \rho \mapsto A_i \rho A_i^\dagger$. Then the diamond norm becomes 
    \begin{align}
        \|\mathcal{C}_i - \mathcal{I}\|_\diamond &= \sigma(b) \, \|\mathcal{U}_{A_i} -  \mathcal{I}\|_\diamond 
        \\
        &\leq \sigma(b) \bigl(\|\mathcal{U}_{A_i}\|_\diamond + \|\mathcal{I}\|_\diamond \bigr) 
        \\
        &\leq 2\sigma(b),
    \end{align}
    where we used that $\|\mathcal{A}\|_\diamond = 1$ holds for any CPTP map $\mathcal{A}$ \cite{aharonov1998quantum}. Finally, choosing $b$ such that $2\sigma(b) = 2/(1 + e^{-b})\leq \epsilon_{5}/2$, we can apply the result of \cite{fujii2016computational} and we have proven the first assertion: For the stated choices of $k\geq 4$, $W_{ij}$, $b_i$, $W_{1q}$, $V_{1q}$ and $\phi_{ij}$ we obtain a subfamily of states in our ansatz, for which a classically polynomial-time algorithm sampling the output distributions exactly for all members would imply the collapse of the polynomial hierarchy.
    
    Lastly, assume we have an $l$-spatially local Pauli noise channel $\mathcal{E} = \mathcal{E}_{N_\text{full}}\circ\cdots\circ\mathcal{E}_1$ on the full $k$-regular graph applied after $U_\text{IQP}$ and before the final layer of ${\rm H}^{\otimes N}$ (before the measurement). With our construction of the graph, the reduction of $\mathcal{E}_j$ to the active subsystem either acts on at most $l-1$ more of the active qubits (if $j\in V$), or it only acts on its active copy (if $j\notin V$). Thus, the reduction $\mathcal{F}_j$ is an $l$-spatially local Pauli channel with $\|\mathcal{F}_j - \mathcal{I}\|_\diamond \leq \|\mathcal{E}_j - \mathcal{I}\|_\diamond$. Conjugations with Pauli strings commute, because Pauli strings commute up to a phase. Therefore, we can reorder the reduced channels to group those associated with the same active RHG qubit. Thereby, we get effective noise channels $\{\tilde{\mathcal{E}}_i = \mathcal{F}_{j_m} \circ \cdots \circ \mathcal{F}_{j_1} \, | \, i=1, ..., N\}$. Each $\tilde{\mathcal{E}}_i$ combines at most $k$ of the reduced channels $\mathcal{F}_j$, so assuming that $ \|\mathcal{E}_j - \mathcal{I}\|_\diamond \leq \delta$ for all $j$, we have 
    \begin{align}
        \|\tilde{\mathcal{E}}_i - \mathcal{I}\|_\diamond \leq \sum_{r=1}^m \|\mathcal{F}_{j_r} - \mathcal{I}\|_\diamond\leq k \delta.
    \end{align}    
    Since Pauli conjugations commute, we have $[\tilde{\mathcal{E}}_i, \mathcal{C}_j]=0$ for all $i,j$. Thus, combining the two channels, we effectively have an $(l+4)$-spatially local noise channel $\tilde{\mathcal{E}}\circ \mathcal{C}=(\tilde{\mathcal{E}}_N\circ\mathcal{C}_N) \circ\cdots\circ (\tilde{\mathcal{E}}_1\circ\mathcal{C}_1)$. Assume that $\delta < \epsilon_{l+4}/(2k)$ and $b$ such that $2\sigma(b) \leq \min\{\epsilon_5, \epsilon_{l+4}\}/2$. Then 
    \begin{align}
        \|(\tilde{\mathcal{E}}_i\circ \mathcal{C}_i) - \mathcal{I}\|_\diamond 
        &= \|(\tilde{\mathcal{E}}_i\circ \mathcal{C}_i) - \mathcal{C}_i + \mathcal{C}_i - \mathcal{I}\|_\diamond
        \\
        &\leq \|\tilde{\mathcal{E}}_i - \mathcal{I}\|_\diamond \; \, \|\mathcal{C}_i\|_\diamond+ \|\mathcal{C}_i - \mathcal{I}\|_\diamond 
        \\
        &\leq 2\sigma(b) + \|\tilde{\mathcal{E}}_i - \mathcal{I}\|_\diamond 
        \\
        &\leq \epsilon_{l+4}.
    \end{align}
    Hence, if $\|\mathcal{E}_j - \mathcal{I}\|_\diamond < \epsilon_{l+4}/(2k)$ and we consider the subfamily defined by the parameter choices above, the combined channels satisfy the assumptions for the theorem of \cite{fujii2016computational}. Therefore, an efficient classical algorithm that exactly samples all output distributions of this additionally noisy subfamily would again imply a collapse of the polynomial hierarchy.
\end{proof}

\end{document}